\documentclass[
a4paper,UKenglish, cleveref, autoref, thm-restate]{lipics-v2021}
\nolinenumbers

\title{Time-optimal dynamic exact size counting in population protocols}

\author{David Doty}{Department of Computer Science, University of California, Davis, USA \and \url{https://web.cs.ucdavis.edu/~doty/}}
{doty@ucdavis.edu}{https://orcid.org/0000-0002-3922-172X}{}%

\author{Zachary Graeber}{Department of Computer Science, University of California, Davis, USA}
{}{}{}

\authorrunning{D. Doty and Z. Graeber} %

\Copyright{David Doty and Zachary Graeber} %



\category{} %

\relatedversion{} %

\funding{Supported by NSF awards 2329909 and 2211793 and DoE award DE-SC0024467.}

\hideLIPIcs  %

\EventEditors{Keren Censor-Hillel}
\EventNoEds{2}
\EventLongTitle{40th International Symposium on Distributed Computing}
\EventShortTitle{DISC 2026}
\EventAcronym{DISC}
\EventYear{2026}
\EventDate{}
\EventLocation{}
\EventLogo{}
\SeriesVolume{}
\ArticleNo{}
\usepackage{cite}
\usepackage{amsmath}
\usepackage{amssymb}

\usepackage[inline]{optional}

\opt{strip}{\usepackage[appendix=strip]{apxproof}} %
\opt{append}{\usepackage[appendix=append]{apxproof}} %
\opt{inline}{\usepackage[appendix=inline]{apxproof}} %

\usepackage{physics}

\newcommand{\au}{\ensuremath{\mathrm{u}}}
\newcommand{\av}{\ensuremath{\mathrm{v}}}
\newcommand{\aw}{\ensuremath{\mathrm{w}}}

\newcommand{\ceilpowtwo}[1]{\ensuremath{\lceil #1\rceil_2}}
\newcommand{\ceiltwo}[1]{\ceilpowtwo{#1}}

\newcommand{\phase}{\ensuremath{\mathtt{phase}}}

\newcommand{\RG}{\ensuremath{\mathtt{GRV}_2}}

\newcommand{\estr}{\ensuremath{\mathtt{est_r}}}

\usepackage{xparse} %
\NewDocumentCommand{\id}{s O{\threshold}}{\ensuremath{\mathtt{id}\IfBooleanF{#1}{[#2]}}}
\newcommand{\ids}{\ensuremath{\mathtt{ids}}}
\newcommand{\idlow}{\ensuremath{\mathit{low}}}
\NewDocumentCommand{\matches}{s O{\threshold}}{\ensuremath{\mathtt{matches}\IfBooleanF{#1}{[#2]}}}
\NewDocumentCommand{\strength}{s O{\threshold}}{\ensuremath{\mathtt{strength_{id}}\IfBooleanF{#1}{[#2]}}}
\newcommand{\type}{\ensuremath{\mathtt{type}}}

\newcommand{\threshold}{\ensuremath{\tau}}

\NewDocumentCommand{\maxstrength}{s O{\threshold}}{\ensuremath{\mathtt{patience}\IfBooleanF{#1}{[#2]}}}
\NewDocumentCommand{\maxstrengthEst}{s O{\threshold}}{\ensuremath{\mathtt{est_{patience}}\IfBooleanF{#1}{[#2]}}}
\NewDocumentCommand{\estlag}{s O{\threshold}}{\ensuremath{\mathtt{est_{lag}}\IfBooleanF{#1}{[#2]}}}
\newcommand{\esthist}{\ensuremath{\mathtt{est_{hist}}}}
\NewDocumentCommand{\estnext}{s O{\threshold}}{\ensuremath{\mathtt{est_{next}}\IfBooleanF{#1}{[#2]}}}
\NewDocumentCommand{\lagtimer}{s O{\threshold}}{\ensuremath{\mathtt{lagTimer}\IfBooleanF{#1}{[#2]}}}

\newcommand{\buffer}{\ensuremath{\mathtt{buffer}}}

\newcommand{\leader}{\ensuremath{\mathtt{leader}}}

\newcommand{\myleaderid}{\ensuremath{\mathtt{myLeaderID}}}
\newcommand{\leaderid}{\ensuremath{\mathtt{leaderID}}}
\newcommand{\leaderStrength}{\ensuremath{\mathtt{leaderStrength}}}
\newcommand{\leaderPatience}{\ensuremath{\mathtt{leaderPatience}}}
\newcommand{\quietTimer}{\ensuremath{\mathtt{quietTimer}}}

\newcommand{\tokens}{\ensuremath{\mathtt{tokens}}}
\newcommand{\exact}{\ensuremath{\mathtt{exact}}}
\newcommand{\out}{\ensuremath{\mathtt{out}}}
\newcommand{\M}{\ensuremath{\mathtt{M}}}

\newcommand{\exacttimer}{\ensuremath{\mathtt{exactTimer}}}
\newcommand{\exactstrength}{\ensuremath{\mathtt{exactStrength}}}

\newcommand{\signal}{\ensuremath{\mathtt{signal}}}
\newcommand{\sig}{\ensuremath{\mathtt{sig}}}
\newcommand{\sigM}{\ensuremath{\mathtt{M}}}

\newcommand{\none}{\ensuremath{\mathsf{none}}}
\newcommand{\calc}{\ensuremath{\mathsf{calc}}}
\newcommand{\setsig}{\ensuremath{\mathsf{set}}}

\newcommand{\UpdateEstR}{\ensuremath{\mathrm{UpdateEstR}}}
\newcommand{\LeaderElection}{\ensuremath{\mathrm{LeaderElection}}}
\newcommand{\ExactCounting}{\ensuremath{\mathrm{ExactCounting}}}
\newcommand{\AttemptGenerateID}{\ensuremath{\mathrm{AttemptGenerateID}}}
\newcommand{\UpdateMatches}{\ensuremath{\mathrm{UpdateMatches}}}
\newcommand{\AdjustEstR}{\ensuremath{\mathrm{AdjustEstR}}}
\newcommand{\SpreadSignals}{\ensuremath{\mathrm{SpreadSignals}}}
\newcommand{\ManageTokens}{\ensuremath{\mathrm{ManageTokens}}}
\newcommand{\UpdateIDs}{\ensuremath{\mathrm{UpdateIDs}}}
\newcommand{\UpdatePatience}{\ensuremath{\mathrm{UpdatePatience}}}
\newcommand{\UpdateHistory}{\ensuremath{\mathrm{UpdateHistory}}}
\newcommand{\LaggedEstimate}{\ensuremath{\mathrm{LaggedEstimate}}}
\newcommand{\UpdateLeaderSignals}{\ensuremath{\mathrm{UpdateLeaderSignals}}}
\newcommand{\PromoteAndDemote}{\ensuremath{\mathrm{PromoteAndDemote}}}
\newcommand{\AttemptGenerateLeaderID}{\ensuremath{\mathrm{AttemptGenerateLeaderID}}}
\newcommand{\ExactCountingLeader}{\ensuremath{\mathrm{ExactCountingLeader}}}

\newcommand{\SendSig}{\ensuremath{\mathrm{SendSig}}}

\newcommand{\call}[2]{\hyperref[protocol:#1]{#2}}

\usepackage[textsize=scriptsize]{todonotes} 
\setuptodonotes{fancyline}

\usepackage{algorithm}
\usepackage{booktabs}

\usepackage{caption}
\usepackage[noend]{algpseudocode}
\algnewcommand{\LeftComment}[1]{\Statex $\triangleright$ #1}

\usepackage{mathtools}

\usepackage{amsfonts}

\newcommand{\N}{\mathbb{N}}
\newcommand{\vc}{\vec{c}}
\newcommand{\reach}{\Rightarrow}
\renewcommand{\Pr}[1]{\mathrm{Pr}\left[#1\right]}
\newcommand{\E}[1]{\mathbb{E}\left[#1\right]}
\newcommand{\hitT}{\boldsymbol{\tau}}
\newcommand{\leaveT}{\boldsymbol{\eta}}
\newcommand{\smax}{\mathcal{S}}
\newcommand{\smaxout}{\ensuremath{m}}
\renewcommand{\exp}[1]{\mathrm{exp}\left(#1\right)}

\newtheoremrep{theorem}{Theorem}[section]
\newtheoremrep{lemma}[theorem]{Lemma}
\newtheoremrep{corollary}[theorem]{Corollary}
\newtheoremrep{observation}[theorem]{Observation}
\usepackage{etoolbox}
\AfterEndEnvironment{proof}{\addvspace{\bigskipamount}}
\makeatletter
\newcommand{\NumberWithinSubsection}{%
  \counterwithin{theorem}{subsection}%
  \@for\@tmpenv:=theorem,lemma,corollary,observation,definition\do{%
    \expandafter\def\csname the\@tmpenv\endcsname{\thesubsection.\arabic{theorem}}%
    \expandafter\def\csname theH\@tmpenv\endcsname{\theHsubsection.\arabic{theorem}}}}
\makeatother

\crefname{algorithm}{Protocol}{Protocols}
\crefname{observation}{Observation}{Observations}
\Crefname{observation}{Observation}{Observations}
\Crefname{algorithm}{Protocol}{Protocols}

\makeatletter

\hypersetup{
  colorlinks=true,
  linkcolor=blue,
  citecolor=blue,
  urlcolor=blue
}

\begin{document}

\maketitle

\noindent

\begin{abstract}
    The population protocol model describes a network of anonymous agents that interact
    asynchronously in pairs chosen at random.
    We show an algorithm for the \emph{dynamic exact size counting} problem:
    counting the exact number of agents in the presence of an adversary who at any time can remove
    any number of agents or add any number of new agents.
    A valid solution requires that after each addition/removal event,
    resulting in population size $n$,
    with high probability (WHP) each agent ``quickly'' computes $n$
    (how quickly is called the \emph{convergence} time),
    which remains the output of every agent for as long as possible
    (the \emph{holding} time).

    Our protocol has expected convergence time $O(\log n)$, no matter what the
    population size was before the change, and expected holding time polynomial
    in $n$.
    WHP, it uses $O(\log n+\log\smaxout)$ bits of memory per
    agent, where $\smaxout$ is the largest population size that any agent's output
    claims at the time of the change (for example, the previous population
    size, if the agents had already computed it).

    We also show that its holding time and memory usage are optimal, even for
    protocols that only
    approximate the population size within a polynomial factor~\cite{doty2022dynamic,kaaser2024dynamic}. If $T$ is an upper
    bound on a protocol's expected convergence time on a population of some
    fixed size $k$,
    we show that its expected holding time on a population of
    size $n$ is at most $n^{2kT+1}$, and that it needs
    $\Omega\!\left(\log n/2^{O(kT)}\right)$ bits of memory per agent. Since our
    protocol's expected convergence time depends only on the current population size,
    $T$ is a constant for it, so its polynomial holding time is optimal up to the
    constant in the exponent, and its memory usage is asymptotically optimal.

    Finally, we point out two drawbacks of the definition of space complexity
    used in previous work, which measures memory in terms of the largest integer
    stored in the initial configuration: it lets a protocol keep using that much
    memory even after it has converged, and it can reward a less compact encoding of the agents' fields. We propose a definition based instead on the population sizes
    that the agents' outputs claim. Our protocol is asymptotically optimal under
    both definitions.
\end{abstract}

\section{Introduction}
A population protocol~\cite{AADFP06} is a distributed computation carried out
by a population of anonymous agents. Each agent has a finite state, and a
scheduler repeatedly selects two agents uniformly at random to interact. The
two selected agents see each other's states and update their own states
according to a fixed transition rule. Time is measured in \emph{parallel time},
the number of interactions divided by the current population size, so that one
unit of time corresponds to each agent participating in a constant number of
interactions in expectation.

Counting the number $n$ of agents is one of the most basic tasks in this model.
It is also a useful primitive: many fast population protocols are nonuniform,
meaning that their transition rules are designed with a parameter depending on
$n$, or require the agents to begin with an estimate of $\log n$. A uniform
counting protocol supplies this information internally. In the classical,
fixed-size, initialized setting, all agents start in the same state and the
target is eventual stabilization to the correct value.

This paper studies the more demanding \emph{dynamic exact size counting}
problem. The population size may change at arbitrary times: an adversary can
remove any agents and can add new agents in the distinguished initial state. If
the resulting population size is $n$, then the agents should quickly compute
the exact value $n$. If the adversary then stops changing the population, the
computed value should remain correct for as long as possible. The first
quantity is the \emph{convergence time}; the second is the \emph{holding time}.
Because agents may be removed, infinite holding time is impossible in this
model: a protocol that had stabilized forever after computing a larger
population size could be left, after removals, in a subpopulation unable to
change its output~\cite{doty2022dynamic}.

As in earlier work on dynamic counting~\cite{doty2022dynamic}, we use the
equivalent
\emph{loosely-stabilizing}~\cite{sudo2010looselystabilizing,izumi16,sudo2020,Sudo2021TimeoptimalLL}
viewpoint. Instead of allowing the population size to change, one fixes the
population size $n$ but allows the adversary to choose an arbitrary initial
configuration; Doty and Eftekhari showed that a protocol solves this problem if
and only if it solves the dynamic size counting problem (with the same
convergence and holding times)~\cite[Lemma~3.6]{doty2022dynamic}.

Convergence time and memory may depend on the initial configuration. We measure
this dependence by \(\smaxout\), the largest population size claimed by any
agent's output in the initial configuration. In the dynamic view, the initial
configuration is the one just after the final change. If the agents had correctly
computed the previous population size \(n_\mathrm{prev}\) before the change,
then \(\smaxout=n_\mathrm{prev}\) (within the approximation factor, for
approximate counting); this is how~\cite{doty2022dynamic} translates its bounds
between the two views~\cite[Section~1 and Lemma~3.6]{doty2022dynamic}. In
general the agents' outputs need not reflect \(n_\mathrm{prev}\), so we state
all bounds in terms of \(\smaxout\).

Previous work on dynamic size counting~\cite{doty2022dynamic,kaaser2024dynamic}
studied the \emph{approximate} version of this problem, in which each agent only
needs to output an estimate of $n$ within a polynomial factor (equivalently, an
estimate of $\log n$ within a constant factor). The definitions of convergence
and holding time, and the equivalence with the loosely-stabilizing formulation,
apply to the approximate version in the same way. Our protocol solves the exact
version, and our lower bounds
(\cref{lem:holding-upper-bound,lem:space-impossibility}) hold even for the
approximate version.

\subsection{Related work}

\begin{table}[t]
\caption{Dynamic size counting in the population protocol model, in parallel
time.
[*] denotes this paper; the table compares it to previous size approximation protocols~\cite{doty2022dynamic,kaaser2024dynamic}.
All three claim polynomial expected holding time.
Here $n$ is the current population size, $\smaxout$ the largest
population size that any agent's output claims in the initial configuration
(in the dynamic view, the previous population size, assuming the agents'
estimate of it was then correct), $\smax$ the largest integer
initially stored in any agent's memory, and $c>1$ a constant for a given algorithm. Our definition of
space complexity (\cref{sec:space-definition}) expresses dependence on $n$ and
$\smaxout$;
previous definitions~\cite{doty2022dynamic,kaaser2024dynamic}
expressed dependence on $n$ and $\smax$.
The table gives the bits per agent under both definitions for all three algorithms.
}
\label{tab:comparison}
\centering
\setlength{\tabcolsep}{2.5pt}
{\footnotesize
\begin{tabular}{@{}lllll@{}}
\toprule
 & Expected & \multicolumn{2}{c}{Bits per agent} & \\
\cmidrule(lr){3-4}
 & convergence time & by $\smax$ & by $\smaxout$ & Output \\
\midrule
\cite{doty2022dynamic}$^{\S}$
  & $O(\log n+\log\log \smaxout)$
  & $O(\log^2\smax+(\log\log n)^2)$
  & $O((\log\log\smaxout)^2+(\log\log n)^2)^{\dagger}$
  & $\hat n\in[n^{1/c},n^{c}]$ \\
\cite{kaaser2024dynamic}
  & $O(\log n+\log \smaxout)$
  & $O(\log\smax+\log\log n)$
  & $O(\log\log\smaxout+\log\log n)^{\dagger}$
  & $\hat n\in[n^{1/c},n^{c}]$ \\
{[*]}
  & $O(\log n)$
  & $O(\log\smax+\log n)$
  & $O(\log\smaxout+\log n)$
  & exactly $n$ \\
\bottomrule
\end{tabular}}
\smallskip
{\footnotesize\raggedright
$^{\S}$Convergence time as claimed in the abstract of~\cite{doty2022dynamic}. Their main theorem leaves a gap for moderately close estimates, for which neither fast convergence nor polynomial holding is guaranteed; see below.\par
$^{\dagger}$With minor conversions (adding an output field, and for~\cite{doty2022dynamic} also resetting a timer); see
\hyperref[par:space-previous]{\emph{Previous protocols under this definition}} in
\cref{sec:space-definition}.\par}
\end{table}

\Cref{tab:comparison} summarizes how our protocol compares with the two most
closely related results.

The closest predecessor to this work is the dynamic size counting protocol of
Doty and Eftekhari~\cite{doty2022dynamic}. That paper introduced essentially
the dynamic-counting formulation used here and proved the equivalence with
loosely-stabilizing size counting. Its protocol maintains a constant-factor
estimate of $\log n$ by keeping track of dynamically changing geometric
``groups'' and using a detection protocol to notice when the first missing
group has moved. The claimed expected convergence time is
$O(\log n + \log\log\smaxout)$, with polynomial holding time; in the dynamic
view, after a change from $n_\mathrm{prev}$ agents whose estimate was then
correct, this is $O(\log n + \log\log n_\mathrm{prev})$. In terms of the
largest integer $\smax$ in any agent's initial fields, the time is
$O(\log n + \log\smax)$.

However, the broad claim in the abstract of~\cite{doty2022dynamic} is subtly
false as stated. The main theorem actually proved, Theorem 5.20
of~\cite{doty2022dynamic}, gives the needed behavior in two regimes: if the
current estimate is already ``very'' close to $\log n$, then it is held for the
desired holding time; if the estimate is ``very'' far from $\log n$, then the
agents quickly recompute. The theorem leaves a gap for estimates that are
``moderately'' close (in~\cite{doty2022dynamic}, between $2.25\log n$ and
$7.5\log n$). In this range there is no guarantee that the estimate is held for
the intended polynomial time, and also no guarantee that the protocol quickly
converges to a better estimate. An execution may wait, say, $\sqrt n$ time
before correcting, too long to count as logarithmic convergence but too short
to provide the claimed holding guarantee.

This gap is hard to close, for the following informal reason. Fix an estimate
\(e\). For population sizes for which \(e\) is a good estimate, some
configurations in which every agent outputs \(e\) must keep that output for a
long time. For much larger population sizes, \(e\) is a bad estimate, so
configurations in which every agent outputs \(e\) must quickly move away from
it, including configurations that consist of a long-holding configuration plus
more agents. Now add agents one at a time to a long-holding configuration until
\(e\) becomes a bad estimate. By a discrete version of the intermediate value
theorem, either a single added agent switches the behavior from holding \(e\)
for a long time to quickly leaving it, or along the way there are
configurations whose expected time to leave \(e\) is in between. In the latter
case, avoiding the middle ground requires that executions from these
configurations either quickly move to a new estimate or hold \(e\) for a long
time, and rarely do anything in between. So a protocol must either be extremely
sensitive to a single agent or have this all-or-nothing behavior. One purpose of
the present paper is to remove this gap.

Kaaser and Lohmann~\cite{kaaser2024dynamic} study the same dynamic-size setting
as~\cite{doty2022dynamic}. Like~\cite{doty2022dynamic}, their goal is
approximate dynamic size counting: all agents compute a constant-factor
approximation of $\log n$, and the analysis is naturally phrased as
loosely-stabilizing size estimation from arbitrary initial configurations. They
prove fast convergence from an arbitrary configuration, polynomial holding time
once a valid configuration is reached, and show how the resulting size estimate
can be used to obtain a uniform loosely-stabilizing phase clock. The main
asymptotic improvement over~\cite{doty2022dynamic} is space. If $\smax$ is the
largest integer initially stored in an agent's memory, the space-optimized
protocol of~\cite{doty2022dynamic} uses $O(\log^2\smax+(\log\log n)^2)$ bits per
agent, whereas Kaaser and Lohmann use $O(\log\smax+\log\log n)$ bits per agent and
show this is asymptotically optimal for their problem. This comes with a
running-time tradeoff: their convergence bound is $O(\log n+\log\smaxout)$,
compared with the $O(\log n+\log\log\smaxout)$ claimed
in~\cite{doty2022dynamic}. Their work is closest to the rough-size estimation
layer of our protocol; in this paper, that rough estimate is then used as a
primitive for an additional exact-counting layer.

We also use techniques from the uniform exact size-counting protocol of
Doty, Eftekhari, Michail, Spirakis, and Theofilatos~\cite{doty2018exact}. That work
gave a nearly logarithmic-time exact counting protocol from a leaderless
initialized configuration, converging in $O(\log n\log\log n)$ time, but we
employ its subroutine that, after an initial leader election, computes the exact
size $n$ in $O(\log n)$ time, using the token-averaging technique of Alistarh,
Gelashvili, and Vojnovi\'c~\cite{alistarh2015majority}. Our exact-counting stage uses
the same broad token-balancing idea: once a leader and a sufficiently good
rough estimate are available, the leader can initiate a calculation whose token
scale is large enough that agents can recover $n$ by rounding. This has two
advantages over the size estimation described above. First, it gives exact
counting rather than a constant-factor estimate. Second, it cleanly resolves
the ``middle ground'' problem described above: if the rough estimate is
moderately close to $\log n$, and then after (say) $\sqrt n$ updates to a
closer estimate, both estimates are good enough that the exact-counting
subprotocol gives the same correct output of exactly $n$, so previous
convergence to $n$ is not disrupted when the rough estimate changes.

\subsection{Our algorithm}

The protocol has three conceptual layers.

The first layer maintains a rough estimate $\log\estr=\Theta(\log n)$ from an
arbitrary initial configuration. Similarly to~\cite{doty2022dynamic}, agents
repeatedly generate geometric random variables. The maximum such variable
generated across the population is likely to be close to $\log n$, and the
largest candidate estimates then spread by epidemic, which ensures $\log\estr$ is
at \emph{least} $\Omega(\log n)$.
We
replace the subprotocol of~\cite{doty2022dynamic} that detects when $\estr$ is
too large with a different subprotocol that removes the dependence on $\log
    \log \smaxout$. For a candidate threshold \(\threshold\), agents generate random
identifiers, which spread by epidemic with a \emph{strength} value proportional to
\(\log\threshold\) that decreases by one in each interaction, such that if \(n\gg\threshold\), no ID
can spread to the entire population before the strength dies out.
(For example an ID with strength 4 can spread to at most $2^4=16$ agents before decremented to 0 in all agents it reaches.)
If two IDs meet, the larger one wins. However, if \(n\leq\threshold\), then the largest ID
can spread to the entire population before the strength dies out. This is done in parallel for many candidate test thresholds --- all
$\threshold=2^{2^i}$ with $\threshold\leq\estr^{1/64}$, for integer $i$ ---
using
different strengths, and different ID lengths, for different candidate values. This removes the dependence of the time complexity of $\log\estr$ on
$\log\log\smaxout$, but the disadvantage is that our method of updating
$\log\estr$ may ``bounce'' around several values of $\log\estr$ that are all
``moderately'' close to $\log n$. So, like the protocol
of~\cite{doty2022dynamic}, the first layer does not guarantee how long any
particular value of $\log\estr$ is held. It does guarantee that, within
$O(\log n)$ time, every agent's $\log\estr$ is within a constant factor of
$\log n$ and stays in that range for polynomial time, and this is all that the
other two layers need.

The second layer elects a leader. As in~\cite{doty2022dynamic}, the rough
estimate is not fully stable: \(\log\estr\) may bounce among several values that
are all moderately close to \(\log n\). So the leader election must
tolerate estimates that differ between agents and change over time. The
protocol of~\cite{Sudo2021TimeoptimalLL} instead assumes that every agent holds
the same fixed estimate of \(\log n\). Our agents already use \(\Theta(\log n)\)
bits, so we can afford random leader IDs of \(\Theta(\log n)\) bits, which spread
as decaying signals like the IDs of the first layer. A leader that sees another
leader's ID steps down, and a follower that sees no sign of a leader for a long
time promotes itself. Using only each agent's own estimate, this elects a single
leader in \(O(\log n)\) time with high probability (WHP), and that leader remains the
only one for polynomial time.

The third layer computes the exact value of \(n\). The leader periodically
starts exact-counting rounds. In a round, a large token budget, chosen as a
function of the leader's own \(\log\estr\), is distributed and balanced through
pairwise interactions. Since \(\log\estr=\Theta(\log n)\), the budget is large
enough that the balanced token count per agent determines \(n\) after rounding.
The leader then signals every agent to compute \(n\) from its own token count.
If the population size changes, the resulting configuration is just another
initial configuration: \(\log\estr\) returns to within a constant factor of the
new \(\log n\), a single leader is elected (or kept), and the next round computes
the new population size.

Overall, the result is a uniform leaderless protocol for dynamic exact size
counting with $O(\log n)$ expected convergence time, polynomial expected
holding time, and $O(\log\smax+\log n)$ bits of memory per agent, where $\smax$ is the
largest integer initially stored in any field of any agent. (Note $\Omega(\log
    \smax)$ is a clear lower bound since the protocol must use at least the memory
assignment by the initial loosely-stabilizing adversary.) Under the definition
of space complexity that we propose (\cref{sec:space-definition}), it uses
$O(\log\smaxout+\log n)$ bits, where $\smaxout$ is the largest population size
claimed by any agent's output in the initial configuration.

In addition to our algorithm, we prove two impossibility results for any protocol whose
expected convergence time depends only on the current population size: an upper bound on
its expected holding time (\cref{lem:holding-upper-bound}) and a lower bound on its memory,
measured in bits (\cref{lem:space-impossibility}), both as functions of the expected
convergence time. In particular, a protocol whose expected convergence time is
\(O(\log n)\), as ours is, needs \(\Omega(\log n)\) bits (\cref{cor:space-constant-time}), so
both of our space bounds are asymptotically optimal (\cref{thm:space-upper-bound}). We also
point out shortcomings of the established definition of space
complexity and propose a replacement (\cref{sec:space-definition}).

\section{Preliminaries}
\label{sec:prelim}

\subsection{Population protocols}

For a positive real number $x$, let $\ceiltwo{x} = \min_{k \in \N} \{2^k \mid 2^k \ge x\}$ be the next power of two at least $x$.

A \emph{population protocol} consists of a set $\Lambda$ of agent states and a
(possibly randomized) transition function that maps an ordered pair of states
$(a,b)\in\Lambda^2$ to a distribution over ordered pairs of states. In this
paper we assume agents have access to unlimited randomness in generating a new
state; it is likely that such randomness can be reduced or eliminated using
synthetic coin techniques~\cite{alistarh2017time}, but this is not our concern
in this paper (\cref{sec:synthetic-coins} discusses how our protocol could use only a
constant number of coin flips per interaction). A \emph{configuration} is a finite multiset of states,
equivalently a vector $\vc\in\N^\Lambda$. The \emph{population size} of $\vc$
is
\[
    |\vc|=\sum_{q\in\Lambda}\vc(q).
\]
An interaction chooses two distinct agents uniformly at random and applies the
transition function to their states. If configuration $\vc$ can become
configuration $\vec{d}$ after one interaction with positive probability, we
write $\vc\reach\vec{d}$; we write $\vc\reach^*\vec{d}$ if $\vec{d}$ is
reachable from $\vc$ by a finite sequence of interactions.

Although the state space of a classical population protocol is finite, we use
the usual uniform-protocol shorthand in which a single transition rule may
manipulate integer fields. For any fixed bound on the integer fields, this
induces a finite-state protocol. For the sake of comparability
with~\cite{doty2022dynamic,kaaser2024dynamic}, we measure space complexity in
bits rather than in the number of states; space bounds count the number of bits
needed to encode the fields that can appear in the execution. For a configuration
$\vc$, let $\smax(\vc)$ be the maximum integer stored in any agent field, with
$\smax(\vc)\geq 2$ by convention, and let $\smaxout(\vc)$ be the largest population size
claimed by an agent's output in $\vc$, also at least $2$ by convention. We give space
bounds in terms of both; \cref{sec:space-definition} explains why we prefer
$\smaxout$.

Time is measured in \emph{parallel time}: $t$ units of parallel time in a
population of size $n$ means $tn$ pairwise interactions. In a dynamic
execution, parallel time is measured using the current population size during
each interval between adversarial size changes.
We say that an event holds \emph{WHP} if it holds with probability at
least \(1-1/n^{\gamma}\) for some constant \(\gamma>0\). We use this phrase only informally;
theorems and lemmas state explicit probabilities.

A protocol is \emph{uniform} if the same transition rules are used for every
population size $n$. It is \emph{leaderless} if every newly added or initially
present agent starts in the same initial state. Each agent state includes a
distinguished output field, denoted $\out$, whose value is a nonnegative
integer; an agent \emph{outputs} the value of its $\out$ field. The output of a
configuration is correct for size $n$ if every agent outputs $n$.

\subsection{Stabilization and holding}

For a protocol $P$, let $C(n)$ denote the set of \emph{correct configurations}
of population size $n$:
\[
    C(n)=\{\vc: |\vc|=n \text{ and every agent in } \vc \text{ outputs } n\}.
\]
\phantomsection\label{par:approx-counting}%
Our lower bounds (\cref{sec:lower-bounds}) also hold for \emph{approximate}
counting, as studied in~\cite{doty2022dynamic}. For a constant \(\epsilon\geq1\), an
output \(\hat n\) is \emph{correct up to a factor \(\epsilon\)} for population size
\(n\) if \(n^{1/\epsilon}\leq\hat n\leq n^{\epsilon}\), and \(C_\epsilon(n)\)
is the set of configurations of size \(n\) in which every agent's output is
correct up to a factor \(\epsilon\). A protocol that outputs an estimate \(e\) of
\(\log n\), as in~\cite{doty2022dynamic}, is read as outputting \(\hat n=2^{e}\);
the set \(C(n,\delta)\) of~\cite{doty2022dynamic}, which asks for
\((1-\delta)\log n<e<(1+\delta)\log n\), is a condition of the same kind. Exact
counting is the case \(\epsilon=1\), since \(C_1(n)=C(n)\), and the definitions below
apply with \(C_\epsilon\) in place of \(C\).

For a set of configurations $A$ and an initial configuration $\vc$, let
$\hitT_P(\vc,A)$ be the first parallel time at which an execution of $P$ started
from $\vc$ reaches a configuration in $A$. If $\vc\in C(n)$, let
$\leaveT_P(\vc,C(n))$ be the first parallel time at which the execution leaves
$C(n)$. We call \(\E{\leaveT_P(\vc,C(n))}\) the \emph{expected holding time} of
\(\vc\). As in~\cite{doty2022dynamic}, let
\[
    L_P(n,t_h)=\{\vc\in C(n): \E{\leaveT_P(\vc,C(n))}\geq t_h(n)\}
\]
be the set of correct configurations whose expected holding time is at least
\(t_h(n)\). When the protocol $P$ is clear from context, we write $L(n,t_h)$.%

A protocol is \emph{stabilizing} for exact size counting if, from the
initialized configuration of size $n$, it eventually reaches a configuration
from which every reachable configuration is in $C(n)$. A protocol is
\emph{self-stabilizing} if the same guarantee holds from every initial
configuration of size $n$. In this paper we use the weaker
\emph{loosely-stabilizing} guarantee: the protocol must reach a correct
configuration quickly from an arbitrary initial configuration, but correctness
is required to hold only for a long finite time.

\subsection{Dynamic and loosely-stabilizing exact size counting}

In the \emph{dynamic exact size counting} problem, an adversary may at any time
remove any subset of agents and may add any number of new agents in the
distinguished initial state. Suppose an adversarial change leaves the system in
a configuration $\vc$ of size $n$, and suppose the adversary makes no further
changes. A protocol has convergence time $t_c(n,\smax)$ and holding time $t_h(n)$
for dynamic exact size counting if, from every such $\vc$, the protocol reaches
$L(n,t_h)$ within $t_c(n,\smax(\vc))$ parallel time with probability at least
\(1-1/n^{\gamma}\). The expected-convergence version replaces this requirement by
$\E{\hitT_P(\vc,L(n,t_h))}\leq t_c(n,\smax(\vc))$.%

The corresponding \emph{loosely-stabilizing exact size counting} problem fixes
the population size $n$ but allows the initial configuration to be arbitrary. A
protocol has convergence time $t_c(n,\smax)$ and holding time $t_h(n)$ for
loosely-stabilizing exact size counting if, from every configuration $\vc$ of
size $n$, the protocol reaches $L(n,t_h)$ within $t_c(n,\smax(\vc))$ parallel time
with probability at least \(1-1/n^{\gamma}\). Again, the expected-convergence version requires
\[
    \E{\hitT_P(\vc,L(n,t_h))}\leq t_c(n,\smax(\vc))
\]
for every initial configuration $\vc$ of size $n$. We call
\(\E{\hitT_P(\vc,L(n,t_h))}\) the \emph{expected convergence time} from \(\vc\).
Following~\cite{doty2022dynamic}, whose Definition~2 is this expected version,
such a protocol is \emph{\((t_c,t_h)\)-loosely-stabilizing}. Kaaser and
Lohmann~\cite{kaaser2024dynamic} use a high-probability version instead: from
every configuration, the protocol reaches \(C(n)\) within \(t_c\) time and then stays
in \(C(n)\) for \(t_h\) time, with probability at least \(1-1/n^{\gamma}\). Our protocol satisfies all
these versions, with \(t_c=O(\log n)\) and \(t_h=\Omega(n^{10})\)
(\cref{lem:full-algorithm-converges,thm:full-algorithm-holds}; see also
\cref{cor:loosely-stabilizing}).

As in~\cite{doty2022dynamic}, the loosely-stabilizing formulation captures the
state of the system immediately after a dynamic size change: after removals,
the remaining agents may be in an arbitrary collection of states produced
during the earlier execution. For the same reason, we do not need to fix the
distinguished initial state of added agents: the loosely-stabilizing problem allows any
initial configuration, so it is at least as hard as the dynamic problem with any choice
of initial state, and restricting the initial state can only make a problem easier.

\section{Dynamic size counting protocol description}

This section describes the protocol at the level of its main mechanisms. The
protocol has three layers, and every interaction runs all three
(\cref{protocol:interact}):
\begin{enumerate}
    \item The agents maintain a ``raw'' logarithmic estimate \(\log\estr\)
    (\cref{sec:layer-estr}). Once it converges, it stays within a constant factor
    of \(\log n\) for polynomial time, but it is not stable: it can differ between
    agents, and it can change within a single agent.
    \item Using  \(\estr\), the agents run a leader election (\cref{sec:layer-leader}) algorithm to elect a single, stable leader.
    \item The leader uses its own \(\estr\) to coordinate exact counting with
    the token-averaging technique of~\cite{doty2018exact}
    (\cref{sec:layer-exact}).
\end{enumerate}
Although the three layers run simultaneously, we can analyze them one at a
time, as if each layer ``begins'' only once the layers before it have
converged. A layer reads only the outputs of the layers before it (\(\estr\),
and then the leader bit), and it converges from any values of its own fields.
So once the layers before it have converged, we can treat the current values
of its fields as an initial configuration chosen by the adversary.

\renewcommand{\thealgorithm}{0}
\begin{algorithm}[H]
    \caption{Main dynamic size counting protocol$(\au,\av)$}
    \label{protocol:interact}
    \begin{algorithmic}[100]
        \State{$\call{update-estr}{\UpdateEstR}(\au,\av)$}
        \State{$\call{leader-election}{\LeaderElection}(\au,\av)$}
        \State{$\call{exact-counting}{\ExactCounting}(\au,\av)$}
    \end{algorithmic}
\end{algorithm}

\subsection{The raw estimate \texorpdfstring{\(\log\estr\)}{log est\_r} (\texorpdfstring{\cref{protocol:update-estr}}{Protocol 1})}
\label{sec:layer-estr}
The \(\UpdateEstR\) layer keeps \(\log\estr\) within a constant factor of
\(\log n\). It has one mechanism that pushes estimates downward and another that
pushes estimates upward. For the downward correction, each agent runs a separate
test for each candidate threshold
\(\threshold\in\{2^{64},2^{128},2^{256},\ldots,\estr^{1/64}\}\). A threshold \(\threshold\)
should be thought of as a guess for an upper bound on \(n\); equivalently,
\(\log\threshold\) is a guess for the order of \(\log n\). The tests run in
parallel, and a test that succeeds lowers \(\estr\). The later layers only need
an estimate of \(n\) within a polynomial factor, that is,
\(\log\estr=\Theta(\log n)\), to keep their asymptotic time and space bounds. So
it suffices to test thresholds of the form \(\threshold=2^{2^k}\), which keeps the
number of tests, and with it the memory, small. An agent also keeps the fields of
the thresholds a few levels above the ones it tests, up to \(\estr^{2}\), so that an
agent whose estimate has dropped still takes part in the signals at those
thresholds (\cref{par:discard}).%

\phantomsection
\subparagraph*{Checking if IDs are all the same (\cref{protocol:update-matches})}
\label{par:checking-ids}
The match counters \(\matches\) turn the spreading of IDs (described under
\hyperref[par:id-spreading]{ID spreading} below) into an estimate update.  When an agent repeatedly meets other agents carrying the same nonempty
\(\id\), its match counter for \(\threshold\) increases; generating a fresh ID resets
this counter, so a saturated count always reflects an unbroken streak of
matches with the \emph{current} ID, never a leftover streak from a previous
one.  If the counter saturates, and the ID was chosen out of a sufficiently large pool (to ensure WHP that this wasn't due to coincidence), then the agent concludes that the population is at most \(\threshold^{64}\), and sets
\(\estr\) to \(\threshold^{64}\), the smallest estimate at which \(\threshold\) is still tested. A
saturated counter indicates that the population was small enough, relative to the
initial ID strength, for one ID to have spread everywhere; the analysis shows that this
cannot happen by chance when \(n>\threshold^{64}\).  Random IDs are chosen from a large enough space that two independently
generated IDs almost never collide often enough to create this evidence
falsely.

\phantomsection
\subparagraph*{ID generation distribution (\cref{protocol:attempt-generate-id})}
\label{par:id-generation-distribution}
IDs are generated to be unique enough that independently generated duplicate IDs do not create enough collisions to falsely drive $\matches$ to its limit when the true population exceeds $\threshold$. While allowing an infinite or very large pool of IDs would make this trivial, we restrict them for the sake of minimizing space complexity.
When generating IDs for a given threshold, the range of possible IDs depends on both the generating agent's estimate (its lagged estimate \(\estlag\), described under \hyperref[par:controlling-id-generation]{Controlling ID generation}) and $\threshold$. For a given estimate, the pool of IDs follows a ``U'' shape --- both very small $\threshold$ values and $\threshold$ values near the estimate must use a bigger range of IDs. For very small $\threshold$ values, $\matches$ does not need to increment as high, meaning our IDs must be unique enough to ensure that very few collisions occur, in order to prevent false positives. On the other hand, very large $\threshold$ values have very high initial strengths, so we need a bigger ID range because even a few independently generated duplicate IDs could infect the entire population. In \cref{lem:id-limited-sharing}, we show that our ID ranges are sufficiently large.

\phantomsection
\subparagraph*{ID spreading (\cref{protocol:update-ids})}
\label{par:id-spreading}
For each threshold \(\threshold\), agents occasionally generate random
\(\id\) values associated with their (lagged) estimate, and these IDs spread
by a decaying epidemic: when two agents interact, the higher ID can overwrite the smaller one,
but the accompanying \(\strength\) decreases as it spreads.  By letting larger IDs override smaller ones, we ensure that the largest ID spreads through the population uninhibited. Additionally, because the ID is tied to the generating agent's estimate at the time of generation, IDs picked from a larger interval are higher, minimizing the odds of collisions in a given interaction as the estimate increases. If
\(\log\threshold\) is at least on the order of \(\log n\), a sufficiently strong ID
has enough time to reach essentially the whole population and remain alive long
enough for agents to observe repeated matches.  If \(\log\threshold\) is much
smaller than \(\log n\), the same decay prevents the ID from reliably conquering
the whole population. An agent passes its ID on only while its \(\strength\) is above a
cutoff proportional to \(\log\threshold\). This limits how many agents a single ID can reach,
while every agent that receives an ID gets a strength above the cutoff, and so keeps the ID
long enough for its match counter to saturate and \(\estr\) to update.

\phantomsection
\subparagraph*{Controlling ID generation (\cref{protocol:update-patience,protocol:lagged-estimate})}
\label{par:controlling-id-generation}
When an agent generates an ID, it also sets its \emph{patience} \(\maxstrength\):
a decaying signal, stronger than the ID's, that spreads by taking the maximum and
blocks new ID generation at threshold \(\threshold\) until it fades. Without patience, if agents
generated a new ID whenever their \(\strength\) reached \(0\), it could be hard for
any single ID to take over. For example, suppose that the adversary places an ID
\(I_0\) in a few agents, with too little strength to reach every agent, and that
shortly afterward another agent generates a smaller ID \(I_1<I_0\). Then \(I_0\) can
keep \(I_1\) from reaching every agent, \(I_1\) can in turn block a later ID
\(I_2<I_1\), and so on. Patience prevents this cycle: it creates periodic
intervals in which no new IDs are generated and all old IDs fade out, so that
each new ID starts from a clean slate and has time to spread and be tested.

Patience is kept separately for each estimate: \(\maxstrength[\threshold][e]\) is the
patience created by agents whose estimate was \(e\) when they generated an ID, and
the values for different estimates spread independently, so patience recorded at
one estimate never overrides patience recorded at another
(\cref{protocol:update-patience}). Patience recorded at \(e\) blocks ID generation
only at agents whose own estimate is at most \(e\)
(\cref{protocol:attempt-generate-id}). So when an agent's estimate increases, for
example while the largest estimate is still spreading by epidemic, patience left
over from a smaller estimate does not stop the agent from generating a new ID,
while patience recorded at the largest estimate blocks every agent.

IDs generated with a larger estimate are drawn from a larger range and are
higher (\cref{lem:id-ranges}), so the new ID overrides IDs generated with
smaller estimates. Thus the ID that spreads comes from the range of the largest
estimate, where independently generated duplicates are least likely. This
prevents false positives, in which duplicate IDs saturate \(\matches\) and lower
\(\estr\) even though \(n>\threshold\).

For all of this, the ``estimate'' of an agent is its \emph{lagged estimate}
\(\estlag\): the largest value of \(\estr\) that the agent has had during its last
few interactions, a number proportional to \(\log\threshold\)
(\cref{protocol:lagged-estimate}). The lag matters when the largest estimate
decreases. Suppose that some agents have estimate \(e_1\) and the others a smaller
estimate \(e_0\), and that an agent with estimate \(e_0\) generates an ID, which loses to
the higher IDs of the agents with estimate \(e_1\). If these agents then lowered their
estimate to \(e_0\) and used \(\estr\) itself, the leftover patience at \(e_0\) would block
every agent, protecting an ID that has already lost. With the lag, they keep acting at
\(e_1\) for longer than any patience lasts, so this patience fades first. More generally,
the lagged estimate of an agent with the largest estimate stays at least every agent's
estimate for longer than any patience lasts, so any patience that blocks this agent comes
from a recent ID from the largest range (\cref{lem:estr-dominant}). Once the lag has
passed, the patience of the ID with the largest lagged estimate blocks every agent for a
while (\cref{lem:estr-quiet}). The proof of \cref{lem:estr-shrinks} uses this twice: first
so that every older ID fades, and then so that the largest ID generated afterward spreads
and is tested.

\phantomsection
\subparagraph*{Upward correction (\cref{protocol:propagate-estr})}
For upward correction, agents continually sample geometric random variables
\(\RG\), with tail probability \(\Pr{\RG\geq k}=2^{-k}\), and round
samples up to the next power of two.  In \(O(\log n)\) parallel time, it is likely
that some generated value is at least \(\log n\), and the maximum estimate then
spreads by epidemic. Over polynomial time, it is very unlikely that any
generated value is much larger than a constant multiple of \(\log n\), so this
rule raises estimates that are too small without usually creating estimates that
are too large. The estimates produced by the upward and downward rules are
analyzed in \cref{lem:estr-bounds}.

\phantomsection
\paragraph*{Discarding values left by the adversary.}
\label{par:discard}
The adversary can initialize every field, and values assigned while \(\estr\) was
too large can outlive that estimate. Each layer therefore discards values that
the protocol could not have assigned, replacing them with a default value (\(0\),
or \(-1\) for an ID). An agent checks each value in an interaction before the value is
used. So a value left by the adversary that is discarded never affects the execution,
and the analysis can treat it as if it had been replaced by its default before the
first interaction. A field whose assigned value depends only on the threshold
\(\threshold\), such as \(\strength\) and the patience values, is discarded when it
exceeds that value. A field whose assigned value depends on \(\estr\) is
discarded when it exceeds what an agent with estimate \(\estr^{64}\) would
assign; for a counter, that is \(64\) times what the agent's own estimate
assigns. The exceptions are the IDs of the \(\estr\) layer, the estimates at which
patience is recorded, and the history of earlier estimates. These are not
discarded; values left over from earlier fade or are replaced
(\cref{lem:estr-cleanup}), and recorded estimates are deleted once they are older
than every window (\cref{protocol:propagate-estr}). Since every estimate has the form \(2^{2^{k}}\), once every agent has
\(n\leq\estr<n^{128}\) (\cref{lem:estr-bounds}), the values of
\(\log\estr\) at any two agents differ by a factor of at most \(64\), so from then
on no agent discards a value that the protocol assigned. An agent's arrays
indexed by \(\threshold\) have entries only for \(\threshold\leq\estr^{2}\), and only those
with \(\threshold\leq\estr^{1/64}\) are tested: when \(\estr\) falls, the entries above
\(\estr^{2}\) are deleted, and an entry that is created again later starts at its
default. Keeping the entries a few levels above the tested range means that an agent
whose estimate is at least \(n\) has an entry at every threshold up to \(n^{2}\), which
the analysis uses (\cref{lem:estr-floor}). The leader election and the exact
counting layer apply the same rules to their own fields (\cref{sec:layer-leader,sec:layer-exact}).%

\subsection{Leader election (\texorpdfstring{\cref{protocol:leader-election}}{Protocol 2})}
\label{sec:layer-leader}
The exact-counting layer needs a single leader. The \(\LeaderElection\) layer
elects one using only each agent's own estimate \(\estr\). Once the \(\estr\)
layer has converged, these estimates are steady but not necessarily constant:
each is within a polynomial factor of \(n\), but they can differ between agents
and change over time. The leader election reuses the main ideas of the
\(\estr\) layer: random IDs that spread as decaying signals, and a patience
signal that controls when new IDs are generated. \Cref{sec:leader-election}
gives the full protocol and its analysis, and
\cref{lem:sufficient-leader-election} summarizes its guarantee.

\phantomsection
\subparagraph*{Spreading leader IDs and patience (\cref{protocol:update-leader-signals})}
\label{par:leader-signals}
Every agent is either a \emph{leader} or a \emph{follower}. As in the \(\estr\)
layer (\hyperref[par:id-spreading]{ID spreading}), leader IDs spread by a
decaying epidemic in which the higher ID takes precedence: when two agents
interact, both take the higher of their two values of \(\leaderid\), together
with its strength \(\leaderStrength\), and then each agent's \(\leaderStrength\)
decreases by one. An agent whose \(\leaderStrength\) reaches \(0\) forgets its
\(\leaderid\). Independently of which ID is higher, both agents also take the
larger of their two values of \(\leaderPatience\), which then decreases by one,
as each patience value does in the \(\estr\) layer
(\hyperref[par:controlling-id-generation]{Controlling ID generation}). Unlike
patience in the \(\estr\) layer, \(\leaderPatience\) is a single value with no
associated estimate: the leader election only needs to work after the \(\estr\) layer
has converged, and then the agents' values of \(\log\estr\) are within a constant
factor of each other (\cref{lem:estr-bounds}).

\phantomsection
\subparagraph*{Promoting and demoting leaders (\cref{protocol:promote-and-demote,protocol:generate-leader-id})}
\label{par:promote-demote}
A follower that sees no patience for a long time concludes that there is no
leader and promotes itself. It counts, in \(\quietTimer\), the consecutive
interactions in which it has had \(\leaderPatience=0\), and it becomes a leader
once \(\quietTimer\) reaches a limit proportional to \(\log\estr\). A leader whose \(\leaderPatience\)
is \(0\) generates a new random ID, which it stores in both \(\myleaderid\) and
\(\leaderid\), and it sets \(\leaderStrength\) and \(\leaderPatience\) to their full
values, both proportional to \(\log\estr\). In particular, a newly promoted leader has no patience, so it
generates an ID right away.

A leader that holds an ID other than its own steps down to a follower, since
that ID is evidence of another leader. If there are several leaders, each one
whose patience runs out generates an ID. IDs are drawn from a range whose size
is polynomial in \(\estr\), so WHP these IDs are distinct. Once the highest
of them has spread through the whole population, every leader except the one
that generated it has stepped down, leaving a single leader.

The remaining leader generates a new ID each time its patience runs out. WHP, the new patience spreads to every follower before any
follower's \(\quietTimer\) reaches its limit, so no follower is promoted. Patience lasts much longer than
the strength of an ID, so when the leader generates a new ID, all earlier IDs,
including its own previous one, have faded; otherwise, a larger old ID could
make the leader step down.

\phantomsection
\subparagraph*{Discarding stale values}
As in every layer (\hyperref[par:discard]{Discarding values left by the
adversary}), an agent discards a \(\leaderStrength\), \(\leaderPatience\), or
\(\leaderid\) that is larger than any value an agent with estimate \(\estr^{64}\)
would assign, before using it. Only leaders use \(\myleaderid\): every follower keeps
\(\myleaderid=-1\), so a newly promoted leader starts with this field initialized,
and a leader discards a \(\myleaderid\) that is too large in the same way.
Otherwise, values
left by the adversary, or assigned while \(\estr\) was too large, could take a
long time to fade and delay convergence. Once \(\estr\) has converged, no agent
discards a value that the protocol assigns from then on.

\subsection{Exact counting (\texorpdfstring{\cref{protocol:exact-counting}}{Protocol 3})}
\label{sec:layer-exact}
The \(\ExactCounting\) layer adapts the token-averaging method
of~\cite{doty2018exact}, using the elected leader and the leader's own estimate
\(\estr\) to compute \(n\) exactly. The leader introduces a known total number \(M\) of tokens, and agents average
their token counts with each other. Each agent then knows the total \(M\) and a
close approximation of the average number \(M/n\) of tokens per agent, so it can
``reverse engineer'' the population size \(n\) by dividing and rounding.

\phantomsection
\subparagraph*{Leader behavior (\cref{protocol:exact-counting-leader})}
\label{par:leader-behavior}
When there is a single leader (an agent whose leader bit is set by
\(\LeaderElection\), \cref{sec:layer-leader}), it alternates between two decaying
signals. A \(\calc\) signal starts a round of token
averaging, and a \(\setsig\) signal ends it: each agent writes the value it
recovers into \(\exact\) and clears its tokens. The leader decides which signal
to send from its own phase: when its timer runs out, it sends \(\setsig\) if it
is in the \(\calc\) phase, and \(\calc\) otherwise. Its timers and the token
mass are computed from its own raw estimate \(\log\estr\), which by
\cref{lem:estr-bounds} is within a constant factor of \(\log n\); no other agent's
estimate matters. The signals' decay also spaces them apart: the leader sends
a new signal only after the previous one has had time to reach everyone and
then disappear, so agents do not mix instructions from two different rounds.
Every non-leader keeps a full timer, so a newly elected leader starts by
waiting for any signals left over from before it took over to disappear.

\phantomsection
\subparagraph*{General agent behavior (\cref{protocol:spread-signals,protocol:manage-tokens})}
\label{par:general-agent-behavior}
The leader sends a \(\calc\) signal carrying a large total token mass \(M\),
chosen polynomial in \(\estr\), and at the same moment gives
itself all \(M\) tokens. Everyone else's token count is already \(0\), because the
previous \(\setsig\) signal cleared it. Since \(\log\estr=\Theta(\log n)\), this
\(M\) is polynomially large in \(n\), and large enough to tolerate the additive
error of the averaging process. While agents are in the \(\calc\) phase, every
interaction balances the two agents' token values as evenly as possible. After
another \(O(\log n)\) parallel time, all agents' token values are close to
\(M/n\), and each agent can recover \(n\) by rounding \(M/\tokens\). Finally, a
\(\setsig\) signal tells agents to write this recovered value into their \(\exact\)
field and to reset their token count to \(0\), ready for the next round. An agent's
output is a separate field \(\out\), which equals \(\exact\) unless some other field of the
agent is abnormally large (\cref{sec:space-ours}); this keeps the memory bounded in terms
of the size that the output claims.

\phantomsection
\subparagraph*{Discarding stale values}
As in every layer (\hyperref[par:discard]{Discarding values left by the
adversary}), an agent discards a signal strength, timer, or token count that is
larger than what an agent with estimate \(\estr^{64}\) would assign, before using it. Only the
leader counts down \(\exacttimer\): every follower keeps it full, so a newly
promoted leader starts with this field initialized (see
\hyperref[par:leader-behavior]{Leader behavior}). As in
the leader election, this makes the convergence time depend only on the current
population size, not on values left by the adversary or assigned while \(\estr\)
was too large.

\phantomsection
\subparagraph*{Putting the layers together}
The protocol converges (\cref{lem:full-algorithm-converges}) by combining three
facts: \(\log\estr\) reaches and holds
a constant-factor estimate of \(\log n\); the leader election gives the
exact-counting layer a single, stable coordinator; and token averaging recovers the
exact population size once the leader's signals are well spaced.  If the population size remains
fixed after convergence, the same mechanisms keep refreshing the correct exact
count for polynomial time WHP, as summarized in
\cref{thm:full-algorithm-holds}.

\section{Performance of our algorithm}
\label{subsec:overall-algorithm}

Our main result is our algorithm, which converges in $O(\log n)$ time, both in
expectation and WHP, and holds
its output for $\Omega(n^{10})$ time, all while using $O(\log n+\log\smax)$ bits per
agent. Our other major results, in \cref{sec:lower-bounds}, are an upper bound on holding time and a lower
bound on space complexity, both as a function of expected convergence time.

\subsection{Convergence Time}
The first theorem establishes that the algorithm has fast convergence time.

This and the next theorem chain together the layers analyzed in the appendix.
After \(O(\log n)\) parallel time, the \(\log\estr\) layer settles into a
constant-factor estimate of \(\log n\) (\cref{lem:estr-bounds}); this is the only
estimate that the leader election and the exact-counting layer use. The leader
election then settles on a single leader within \(O(\log n)\) parallel time
(\cref{lem:sufficient-leader-election}), and the exact-counting layer computes
\(n\) within \(O(\log n)\) more (\cref{lem:exact-size-counting}). Each step
succeeds WHP, whatever state its layer starts in, so a failed
attempt is simply followed by a fresh one; a geometric number of attempts
suffices, giving \(O(\log n)\) expected convergence time. Since a single attempt
already succeeds WHP, the algorithm also converges within
\(O(\log n)\) time WHP. Here we say that the algorithm
\emph{converges} once every agent outputs \(n\), that is, has \(\out=n\)
(\cref{sec:space-ours});
\cref{thm:full-algorithm-holds} turns this into the formal guarantee of
\cref{sec:prelim}.
Both proofs use the following consequence of \cref{lem:estr-bounds}. From any
configuration, it gives a time \(t_0=O(\log n)\) such that every agent has
\(n\leq\estr<n^{128}\) throughout \([t_0,t_0+n^{10}]\). Applied again
from time \(t_0+n^{10}/2\), it gives a time \(t_1\in[t_0+n^{10}/2,t_0+n^{10}]\)
such that the same holds throughout \([t_1,t_1+n^{10}]\). Hence, for all sufficiently
large \(n\), with probability at least \(1-4n^{-4/3}\), every agent has
\(n\leq\estr<n^{128}\)
throughout \([t_0,t_0+3n^{10}/2]\). In both proofs, we apply each lemma from a time that
depends only on the execution so far, and in the form: the probability that its
hypotheses hold but its conclusion fails is at most its failure probability.

\begin{theorem}\label{lem:full-algorithm-converges}
There exists a constant \(C_{\mathrm{conv}}>0\) such that the algorithm
converges within \(C_{\mathrm{conv}}\log n\) parallel time, both in expectation
and with probability at least \(1-5n^{-4/3}\). It uses \(O(\log\smax+\log n)\) bits
of memory per agent with probability at least \(1-1/n\)
(\cref{thm:space-upper-bound}).%
\end{theorem}

\begin{proof}
The space bound is \cref{thm:space-upper-bound}; the rest of this proof
establishes the convergence time.

We first show that, from any configuration, with probability at least
\(1-5n^{-4/3}\), the algorithm converges within \(A\log n\) parallel time, for a
constant \(A\). As noted above, with
probability at least \(1-4n^{-4/3}\), there is a time \(t_0=O(\log n)\) such that
every agent has \(n\leq\estr<n^{128}\) throughout
\([t_0,t_0+3n^{10}/2]\).

By \cref{lem:sufficient-leader-election}, applied to the interval
\([t_0,t_0+3n^{10}/2]\), with probability at least \(1-3/n^2\), some agent \(\aw\) is the
only leader from time \(T_s:=t_0+3.6\cdot10^9\log n\) until \(t_0+3n^{10}/2\); its proof shows
that the single leader is in place by this time.

An agent's \(\out\) equals \(\exact\) unless some other field of the agent is too large.
Within \(O(\log n)\) parallel time after \(t_0\), every field left by the adversary, or set
while \(\estr\) was too large, has faded; and since \(\estr\) stays in range, no field
becomes large enough again to affect \(\out\). Precisely, by \cref{lem:space-settles},
applied from time \(t_0\), with probability at least \(1-3/n^3\), from time
\(t_0+8.2\cdot10^5\log n\) until \(t_0+3n^{10}/2\), every agent with \(\exact=n\) has
\(2^{|q|/c_1}\leq n\) and \(F(q)^{1/128}<n\), so \(\out=\exact\).

On these events, throughout the \(n^{10}\) parallel time after \(T_s\), which lies in
\([t_0,t_0+3n^{10}/2]\), a single agent is the leader and every agent has
\(n\leq\estr<n^{128}\). So, by \cref{lem:exact-size-counting}, applied from time \(T_s\),
with probability at least \(1-2/n^2\), there is a time \(T_0=T_s+O(\log n)\), so that
\(T_0\geq t_0+8.2\cdot10^5\log n\), at which every agent has \(\exact=n\), and hence
\(\out=n\); this is when the algorithm has converged. Let \(A\) be a constant with
\(T_0\leq A\log n\) on these events.
By a union bound, this fails with probability at most
\(4n^{-4/3}+3/n^2+3/n^3+2/n^2\leq5n^{-4/3}\leq1/2\) for all sufficiently large \(n\).
This gives the high-probability bound, with \(C_{\mathrm{conv}}:=2A\).

Since this holds from any configuration, if an attempt of length \(A\log n\)
fails, the next one starts afresh from the configuration in which the previous
one ended. So the number of attempts until the algorithm converges is at most a
geometric random variable with success probability \(1/2\), whose expectation
is \(2\). Hence the expected convergence time is at most
\(2A\log n=C_{\mathrm{conv}}\log n\).
\end{proof}

This convergence time is optimal up to the constant: from a configuration in which every
agent outputs a wrong value, every agent must take part in at least one interaction
before all outputs are correct, and this takes \(\Omega(\log n)\) expected parallel time.

\subsection{Holding Time}
The next theorem establishes that the algorithm has polynomial holding time.

We observe that the layers, once converged, keep refreshing the correct
answer instead of computing it for the first time. \(\log\estr\) stays within
its valid range; it may still change, but the exact-counting layer only needs
each value the leader uses to be in range.
The leader election keeps a single leader throughout, and
\cref{lem:exact-well-spaced} guarantees that the leader's rounds
stay well-spaced for the entire \(n^{10}\) window, not just one round.
\cref{lem:exact-holds} then unions over the polynomially many counting
rounds that could occur in this window, each individually correct except
with tiny probability.

\begin{theorem}
\label{thm:full-algorithm-holds}
With probability at least \(1-4/n\), within \(O(\log n)\) parallel
time, every agent outputs \(n\), that is, has \(\out=n\), and every agent keeps outputting
\(n\) for the next \(n^{10}\) parallel time.
\end{theorem}

\begin{proof}
Let \(t_0\leq T_s\leq T_0\) be the times from the proof of
\cref{lem:full-algorithm-converges}: \(\log\estr\) settles by time \(t_0\), a single
agent \(\aw\) is the leader from time \(T_s\) on, and at time \(T_0\),
when the algorithm has converged, every agent has \(\exact=n\),
\(\signal=\none\), \(\tokens=0\), and \(\phase=\setsig\)
(\cref{lem:exact-size-counting}, which fails with probability at most \(2/n^2\)), and
\(T_0=O(\log n)\) and \(T_0\geq t_0+8.2\cdot10^5\log n\). We consider the following
high-probability events.

First, as noted before \cref{lem:full-algorithm-converges}, with probability at
least \(1-4n^{-4/3}\geq1-1/n\) (for all sufficiently large \(n\)), all agents have
\(n\leq\estr<n^{128}\) throughout \([t_0,t_0+3n^{10}/2]\). This
interval contains every interval considered below, since \(T_0-t_0=O(\log n)\).

By \cref{lem:sufficient-leader-election}, as in the proof of
\cref{lem:full-algorithm-converges}, with probability at least \(1-3/n^2\),
\(\aw\) is the only leader throughout \([T_s,t_0+3n^{10}/2]\), which contains
\([T_0,T_0+n^{10}]\).

On these events, a single agent is the leader and every agent has
\(n\leq\estr<n^{128}\) throughout \([T_0,T_0+n^{10}]\). So, by \cref{lem:exact-holds},
applied from time \(T_0\), except with probability at most \(2/n^2\), all agents maintain
\(\exact=n\) throughout \([T_0,T_0+n^{10}]\).

Finally, as in the proof of \cref{lem:full-algorithm-converges}, by
\cref{lem:space-settles}, with probability at least \(1-3/n^3\), every agent with
\(\exact=n\) has \(\out=\exact\) from time \(t_0+8.2\cdot10^5\log n\) until
\(t_0+3n^{10}/2\).

By a union bound, the probability that any of these events fails is at
most \(1/n+3/n^2+2/n^2+2/n^2+3/n^3\leq4/n\). On the complementary event, every agent has
\(\exact=n\) from \(T_0\) until \(T_0+n^{10}\), and since \(T_0\geq t_0+8.2\cdot10^5\log n\),
it has \(\out=n\) throughout this time.
\end{proof}

The formal guarantee of \cref{sec:prelim} follows from
\cref{lem:full-algorithm-converges,thm:full-algorithm-holds}: with \(\out\) as the output,
from every configuration \(\vc\) of \(n\) agents, \(\E{\hitT_P(\vc,L(n,n^{10}/4))}=O(\log n)\),
so our protocol is \((O(\log n),n^{10}/4)\)-loosely-stabilizing. This last step is mostly a
formality: \cref{thm:full-algorithm-holds} is about the execution, while the definition is
about the configurations that the execution reaches. We give it in
\cref{cor:loosely-stabilizing}.

\section{Lower Bounds}
\label{sec:lower-bounds}
\subsection{Upper bound on holding time as a function of expected convergence time}
\label{sec:holding-upper-bound}

Our two impossibility results hold even for approximate counting, which weakens
their hypotheses and so strengthens the results. Throughout this section, fix a
constant \(\epsilon\geq1\), read correctness up to the factor \(\epsilon\)
(\cref{sec:prelim}), and write \(C(\cdot)\) for \(C_\epsilon(\cdot)\). Both results assume
only that the protocol reaches a correct configuration from every configuration
\(\vc\) of \(k\) agents, \(\E{\hitT_P(\vc,C(k))}\leq T\);
this is implied by an expected convergence time of at most \(T\), since every
configuration in \(L(k,t_h)\) is correct.%

The first impossibility result bounds the expected holding time as a function of expected convergence time: if \(T\) is an upper bound on a
protocol's expected convergence time on a population of constant size \(k\), then
its expected holding time on a population of size \(n\) is at most
\(n^{2kT+1}\).

Since the population process is uniformly random, a small,
constant-size subset \(A\) of the true, large population has a
non-negligible chance of interacting only among itself for a while. To the agents, this is
exactly as if \(A\) were the entire population, with no other agents
ever involved. If this happens for long enough, \(A\)'s agents cannot tell
the difference: whatever the protocol would conclude about a
true population of size \(k=|A|\), it now (incorrectly) concludes here too, even though
the real population size is still \(n\). Repeating this experiment enough times
(with fresh random windows) makes such an isolated run increasingly likely
to occur; since this event gets exponentially rarer as the
window length \(T\) grows, this yields a holding-time upper bound of
\(n^{2kT+1}\), which is exponential in \(T\) but polynomial in \(n\).
\begin{theorem}
\label{lem:holding-upper-bound}
Let \(k\geq2\) be a constant, and let \(P\) be a uniform protocol for
loosely-stabilizing size counting up to the factor \(\epsilon\) that, from every
configuration \(\vc\) of \(k\) agents, reaches a correct configuration within
expected time \(T\geq1\) (\(\E{\hitT_P(\vc,C(k))}\leq T\)). Then, for all
sufficiently large \(n\), every correct configuration \(\vc\) of \(n\) agents has
expected holding time at most \(n^{2kT+1}\) (\(\E{\leaveT_P(\vc,C(n))}\leq n^{2kT+1}\)).
\end{theorem}

\begin{proof}
We prove the bound for every \(n\geq80T\cdot4^{kT}\) with \(n>k^{\epsilon^2}\).
We use a set \(A\) of \(k\) agents of the size-\(n\) population that, for a while,
interacts only among itself. During that time, \(A\) runs exactly as a population
of size \(k\) would, so it may converge to outputs that are correct for population
size \(k\), and hence incorrect for population size \(n\), since
\(n>k^{\epsilon^2}\).

Let \(R:=\lfloor2kT\rfloor\) be the number of interactions in \(2T\) parallel time on
a population of size \(k\). For every configuration \(\vc'\) of \(k\) agents,
Markov's inequality gives \(\Pr{\hitT_P(\vc',C(k))\leq2T}\geq1/2\), since
\(\E{\hitT_P(\vc',C(k))}\leq T\). That is, from any initial configuration, a
population of size \(k\) reaches a correct configuration within \(R\) interactions
with probability at least \(1/2\).

Fix \(A\) to be any set of \(k\) agents in the population of size \(n\);
this choice is made before any randomness is revealed, and by symmetry it
does not matter which \(k\) agents are chosen. Also fix \(\vc\in C(n)\), and
split the execution from \(\vc\) into consecutive \emph{attempts}, each a window
of \(M:=\lceil4Tn\rceil\) interactions in the size-\(n\) population --- that is,
\(M/n\leq4T+1/n\leq5T\) parallel time. An attempt \emph{succeeds} if, at some point
during it, the states of the agents of \(A\) form a configuration in \(C(k)\). Then
every agent of \(A\) outputs a value that is incorrect for population size \(n\), so
the execution has left \(C(n)\).

\textbf{Step 1: \(A\) is involved in enough interactions.} For each
interaction (a uniformly random unordered pair of the \(n\) agents), the
probability that it involves at least one agent from \(A\) is
\(p=(k(n-k)+\binom k2)/\binom n2\), and \(p\geq k/n\) since \(n\geq k\). Let
\(\mathbf N\) be the number of interactions of an attempt that involve an agent from
\(A\), so \(\E{\mathbf N}=Mp\geq4kT\). Since \(R\leq2kT\leq\E{\mathbf N}/2\), a
Chernoff bound gives
\[
    \Pr{\mathbf N<R}\leq\exp{-(1/2)^2\cdot4kT/2}=\exp{-kT/2}\leq e^{-1}<1/2,
\]
since \(kT\geq2\). Hence, with probability at least \(1/2\), at least \(R\) of the
\(M\) interactions in this attempt involve an agent from \(A\).

\textbf{Step 2: these interactions may be isolated to \(A\).} Condition on
\(\mathbf N\geq R\), and let \(\mathcal E'\) denote the subsequence of (at least
\(R\)) interactions in this attempt that involve an agent from \(A\). Conditioned
on an interaction involving an agent from \(A\), the probability that it involves
two agents from \(A\) (an \emph{internal} interaction) is
\(\binom k2/(k(n-k)+\binom k2)\geq(k-1)/(2n)\), independently of the other
interactions. Hence, the probability that the first \(R\) interactions of
\(\mathcal E'\) are all internal to \(A\) is at least
\(((k-1)/(2n))^R\geq((k-1)/(2n))^{2kT}\).

If this occurs, the \(k\) agents of \(A\) experience an execution
indistinguishable from running the protocol on an actual population of
size \(k\) for \(R\) interactions, starting from the configuration \(\vc'\) of
\(k\) agents that they are in when the attempt starts. By the argument above, with
probability at least \(1/2\), this execution reaches \(C(k)\), so the attempt
succeeds.

\textbf{Step 3: repeating attempts.} Combining Steps 1 and 2,
a single attempt succeeds --- producing an agent with an incorrect
output --- with probability at least
\(p_0:=(1/2)\cdot((k-1)/(2n))^{2kT}\cdot(1/2)=((k-1)/(2n))^{2kT}/4\).
This holds no matter what happened in earlier attempts: Steps~1 and~2 only
concern the interactions during the attempt, and the bound from Markov's
inequality above holds from whatever configuration \(\vc'\) the agents of \(A\)
are in when the attempt starts.

Group the attempts into consecutive \emph{intervals} of \(a_0:=\lceil1/p_0\rceil\)
attempts each. All attempts of an interval fail with probability at most
\((1-p_0)^{a_0}\leq e^{-p_0a_0}\leq e^{-1}<1/2\), so in each interval, no matter
what happened earlier, some agent's output becomes incorrect with probability
greater than \(1/2\). Since \(a_0\leq2/p_0\) (as \(1/p_0\geq1\)), \(M/n\leq5T\), and
\(k-1\geq1\), an interval lasts
\[
    t:=\frac{a_0M}{n}
    \leq\frac{2}{p_0}\cdot5T
    =40T\Bigl(\frac{2n}{k-1}\Bigr)^{2kT}
    \leq40T\cdot4^{kT}\cdot n^{2kT}
    \leq\frac{n^{2kT+1}}{2}
\]
parallel time, where the last step uses \(n\geq80T\cdot4^{kT}\). In particular,
with probability greater than \(1/2\), some agent's output is incorrect within
\(n^{2kT+1}/2\) parallel time.

From here, we turn a probabilistic holding time bound to an expected holding time bound.
Since each interval contains an incorrect output with probability greater than
\(1/2\), given that the earlier intervals do not, the number of intervals until
some agent's output is incorrect is stochastically dominated by a geometric random
variable with success probability \(1/2\), so its expectation is at most \(2\).
Hence \(\E{\leaveT_P(\vc,C(n))}\leq2t\leq n^{2kT+1}\).
Therefore, starting from any configuration, \(P\) cannot have a holding time larger than
\(n^{2kT+1}\).
\end{proof}

\Cref{lem:holding-upper-bound} needs a single bound \(T\) on the
expected convergence time from every configuration of \(k\) agents, so \(T\) does not
depend on \(n\). A protocol such as ours, whose expected convergence time depends only on the
current population size, has such a bound for every constant \(k\). This is unlike~\cite{doty2022dynamic,kaaser2024dynamic}, where the expected convergence time can also
depend on the old population size, or, in the loosely-stabilizing setting, on the
size of the initial values set by the adversary, so no single \(T\) bounds it on
every configuration of \(k\) agents. For protocols like ours,
\cref{lem:holding-upper-bound} gives the following.

\begin{corollary}
\label{cor:holding-constant-time}
Let \(P\), \(k\), and \(T\) be as in \cref{lem:holding-upper-bound}. Then the
expected holding time of \(P\) on a population of size \(n\) is at most a polynomial
in \(n\) whose degree does not depend on \(n\). In particular, the polynomial
holding time of our protocol (\cref{thm:full-algorithm-holds}) is optimal up to
the constant in the exponent.
\end{corollary}

\begin{proof}
By \cref{lem:holding-upper-bound}, for all sufficiently large \(n\), every
\(\vc\in C(n)\) has \(\E{\leaveT_P(\vc,C(n))}\leq n^{2kT+1}\), and the degree
\(2kT+1\) does not depend on \(n\), since \(k\) and \(T\) do not. Our protocol satisfies the hypothesis of \cref{lem:holding-upper-bound}
for every sufficiently large constant \(k\), with \(T:=\max\{1,C_{\mathrm{conv}}\log k\}\), by
\cref{lem:full-algorithm-converges}.
\end{proof}

\subsection{Lower bound on memory as a function of expected convergence time and population size}

Our final theorem is a time-memory tradeoff,
establishing that we use an asymptotically optimal number of bits of memory per agent.
It holds even for approximate counting, whose output alone needs only
\(O(\log\log n)\) bits, so it does not just reflect the space needed to store the
output.
(Note that it is not asymptotically tight with respect to the total number of states, but taking logs to convert to measuring number of bits means we are within a constant of the optimal number of bits.)

We observe that if the protocol uses too few states \(x\) on a population of size
\(n \gg k\), the pigeonhole principle guarantees many agents share the same state \(q_0\). The proof replays, inside the size-\(n\) population,
the same fixed script of interactions that (by hypothesis) drives a
size-\(k\) population from all-\(q_0\) to a converged, size-\(k\)-consistent
output. At each step of that script, it tracks, for each agent of the size-\(k\)
population, the set of size-\(n\) agents that could still be standing in for it;
because
there are only \(x^2\) possible outcomes for any interaction between two
such sets, pigeonhole again finds a large enough sub-population that lands
in one pair of states from which the size-\(k\) script can still succeed, so
the surviving sets shrink by only a polynomial (in \(x\)) factor at each step. If \(x\) is too small, these
surviving sets stay large enough that, WHP, some agent ends up
(falsely) mimicking the size-\(k\) script to completion and outputting an estimate
for population size \(k\) instead of \(n\). Since this works from any configuration with at most
\(x\) states, it happens again in every window of \(kT/2\) parallel time with
probability at least \(1/2\), so even the \emph{expected} time until some agent's
output is incorrect (or more than \(x\) states have appeared) is less than \(2kT\).

\begin{theorem}
\label{lem:space-impossibility}
Let \(k\geq2\) be a constant, and let \(P\) be a uniform protocol for
loosely-stabilizing size counting up to the factor \(\epsilon\) that, from every
configuration \(\vc\) of \(k\) agents, reaches a correct configuration within
expected time \(T\) ( \(\E{\hitT_P(\vc,C(k))}\leq T\)).
Suppose that, from some correct configuration of \(n\) agents, \(P\) keeps a
correct output, while at most \(x\) distinct states appear, for expected time at
least \(2kT\). If \(n\) is sufficiently large, then \(P\) needs more than
\(\log n/2^{2kT+5}-kT-9/2\) bits of memory per agent:
\[
    \log x>\frac{\log n}{2^{2kT+5}}-kT-\frac92.
\]
\end{theorem}

\begin{proof}
Formally, for a configuration \(\vc\in C(n)\), let \(\leaveT_x(\vc)\) be the
first parallel time at which the execution of \(P\) from \(\vc\) leaves \(C(n)\)
or more than \(x\) distinct states have appeared since the start. The hypothesis
says that \(\E{\leaveT_x(\vc)}\geq2kT\) for some \(\vc\in C(n)\).

\textbf{Step 1: a script for \(k\) agents.} Let \(R:=\lfloor2kT\rfloor\) be the number of interactions in \(2T\) parallel time
on a population of size \(k\). For a state \(q\), let \(\vc_q\) be the
configuration in which all \(k\) agents are in state \(q\). Since
\(\E{\hitT_P(\vc_q,C(k))}\leq T\), Markov's inequality gives
\(\Pr{\hitT_P(\vc_q,C(k))\leq2T}\geq1/2\): starting from \(\vc_q\), the
population reaches a correct configuration within \(R\) interactions with
probability at least \(1/2\). Number the agents of this size-\(k\) population
\(1,\ldots,k\), and write \(W_r=(i,j)\) to mean that the \(r\)-th interaction is
between agents \(i\) and \(j\). Averaging over the random choice of interactions,
there must be at least one sequence \(W=(W_1,\ldots,W_R)\) of interactions such
that, starting from \(\vc_q\) and following \(W\), the population is in \(C(k)\)
after some prefix \(W_1,\ldots,W_{r^*}\) with \(r^*\leq R\), with probability at least
\(1/2\) over the randomness of the transitions. That is, at some point during \(W\),
every one of the \(k\) agents has an output that is correct for population size
\(k\). We use this sequence for the state \(q_0\) chosen below. Because
the protocol is uniform, the same transition rules govern every population size,
which is what lets us replay \(W\) inside the size-\(n\) population.

\textbf{Step 2: the assumption and the parameters.} Fix \(\vc\in C(n)\) with \(\E{\leaveT_x(\vc)}\geq2kT\), as in the hypothesis, and
write \(\leaveT_x\) for \(\leaveT_x(\vc)\). Suppose, for contradiction, that
\[
    \log x\leq\frac{\log n}{2^{2kT+5}}-kT-\frac92 .
    \tag{$\star$}
\]
Define \(y:=384\cdot2^{R}x^2\), so that \(\log y\leq R+9+2\log x\), and let
\[
    f_r:=\frac{n}{y^{2^{r+1}-1}} .
\]
Since \(R\leq2kT\), \((\star)\) gives \(\log y\leq\log n/2^{R+4}\), hence
\(2^{R+1}\log y\leq\tfrac18\log n\), so \(y^{2^{R+1}}\leq n^{1/8}\) and
\begin{equation}
    f_R\;\geq\;\frac{n}{y^{2^{R+1}}}\;\geq\;n^{7/8} .
    \label{eq:space-mL}
\end{equation}
Since \(f_0\geq f_1\geq\cdots\geq f_R\), every \(f_r\) is at least \(n^{7/8}\).
Also, \((\star)\) forces \(2^{R+5}\leq\log n\), so \(R\leq\log\log n\) and
\(2^{-R}\geq1/\log n\). Each concentration bound below fails with probability at
most \(1/n^3\) for all sufficiently large \(n\), except the bound on the number of clean
interactions, which fails with probability at most \(100/n^{3/4}\).

\textbf{Step 3: replaying the script.} We replay \(W\) one interaction at a time, following a single run of the
size-\(k\) execution along \(W\). For each step \(r\leq R\) of the replay, we fix
states \(q^r_1,\ldots,q^r_k\), the states of agents \(1,\ldots,k\) after
\(W_1,\ldots,W_r\) in that run, and let \(s_r\) be the probability that, starting
from these states and following the remaining interactions
\(W_{r+1},\ldots,W_R\), the population of size \(k\) is in \(C(k)\) at some point
(possibly already at the start). We stop the replay at the first \(r\) for which
\(q^r_1,\ldots,q^r_k\) form a configuration in \(C(k)\), and we maintain
\(s_r\geq2^{-r-1}\). For each agent \(\ell\) of the size-\(k\) execution, we also
construct a set \(S_\ell^r\) of agents of the size-\(n\) population, all in state
\(q^r_\ell\), with \(|S_\ell^r|\geq f_r\). That is, \(S_\ell^r\) collects the agents that
can still stand in for agent \(\ell\) once \(r\) interactions of \(W\) have been
replayed. These sets only ever shrink: \(S_\ell^{r+1}\subseteq S_\ell^r\) for every
\(\ell\) and every \(r\), since each \(S_\ell^{r+1}\) below is carved out of
\(S_\ell^r\).

For \(r=0\): since \(n\) agents occupy at most \(x\) states, some state \(q_0\)
is held by at least \(n/x\geq n/y=f_0\) agents. Let every \(q^0_\ell\) be \(q_0\), let
every \(S_\ell^0\) be the set of these agents, and note that \(s_0\geq1/2\) by the
choice of \(W\).

\textbf{Step 4: one step of the replay.} Suppose that the replay has not stopped at step \(r\), so
\(q^r_1,\ldots,q^r_k\) do not form a configuration in \(C(k)\). Then \(r<R\), since
otherwise no interactions of \(W\) would remain and \(s_r\) would be \(0\),
contradicting \(s_r\geq2^{-r-1}\). Let
\(W_{r+1}=(i,j)\) and expose the next \(n/4\)
interactions of the size-\(n\) population. Call one of them \emph{clean} if its
first participant is in \(S_i^r\), its second participant is in \(S_j^r\), and
neither participant takes part in any other of these \(n/4\) interactions. A clean
interaction applies the transition function to the states \(q^r_i\) and
\(q^r_j\), its two participants keep the resulting states until the end of the
\(n/4\) interactions, and different clean interactions involve different agents.
Each of the \(n/4\) interactions is clean with probability at least
\((f_r^2/2n^2)(1-4/n)^{n/4}\geq f_r^2/6n^2\), so the number \(\mathbf Z\) of clean
interactions has \(\E{\mathbf Z}\geq f_r^2/24n\geq n^{3/4}/24\).
Whether an interaction is clean depends on the other interactions, so we bound the
variance of \(\mathbf Z\) and use Chebyshev's inequality. Let \(p\) be the probability
that a given one of the \(n/4\) interactions is clean, so \(\E{\mathbf Z}=pn/4\), and let
\(a=(n-2)(n-3)/(n(n-1))\) and \(b=(n-4)(n-5)/(n(n-1))\) be the probabilities that an
interaction avoids two given agents and four given agents, respectively; one checks
that \(b\leq a^2\). Then \(p=qa^{n/4-1}\), where \(q\) is the probability that an
interaction's first participant is in \(S_i^r\) and its second in \(S_j^r\). Two
different interactions are both clean only if their participants are four distinct
agents that take part in none of the other interactions, which has probability at
most \(q^2b^{n/4-2}\leq q^2a^{2(n/4-2)}=p^2/a^2\). So the covariance of the indicators
of two different interactions being clean is at most \(p^2(1/a^2-1)\leq9p^2/n\), and
\[
    \operatorname{Var}(\mathbf Z)
    \leq\E{\mathbf Z}+\Bigl(\frac n4\Bigr)^2\frac{9p^2}{n}
    =\E{\mathbf Z}+\frac{9\E{\mathbf Z}^2}{n}.
\]
By Chebyshev's inequality,
\(\Pr{\mathbf Z<\E{\mathbf Z}/2}\leq4\operatorname{Var}(\mathbf Z)/\E{\mathbf Z}^2\leq
4/\E{\mathbf Z}+36/n\leq100/n^{3/4}\). So there are at least \(f_r^2/48n\) clean
interactions.%

The outcomes of the clean interactions are independent draws from the
transition function at \((q^r_i,q^r_j)\). For a possible outcome \(o\), an ordered
pair of states, let \(s(o)\) be defined like \(s_r\), but with agents \(i\) and \(j\)
in the states given by \(o\) and starting from \(W_{r+2}\). Since
\(q^r_1,\ldots,q^r_k\) do not form a configuration in \(C(k)\), \(s_r\) is the
average of \(s(o)\) over the distribution of outcomes. Call \(o\) \emph{good} if
\(s(o)\geq s_r/2\). Since \(s(o)\leq1\) for every outcome,
\(s_r\leq\Pr{\text{good}}+s_r/2\), so each clean interaction has a good outcome
with probability at least \(s_r/2\geq2^{-r-2}\geq1/(4\log n)\). By a Chernoff
bound, the number \(\mathbf G\) of clean interactions with good outcomes is at
least \(s_r\mathbf Z/4\). At the end of the \(n/4\) interactions, all of these
outcomes are still present, so they are among the at most \(x\) distinct states
that have appeared (otherwise \(\leaveT_x\) has occurred), and they take at most
\(x^2\) values. By the pigeonhole principle, some good outcome \(o^*=(a,b)\) arises
in at least \(\mathbf G/x^2\geq s_r\mathbf Z/(4x^2)\) of the clean interactions. Let
\(q^{r+1}_i=a\) and \(q^{r+1}_j=b\), and let
\(S_i^{r+1}\) and \(S_j^{r+1}\) be the first and second participants of these
interactions; then \(s_{r+1}=s(o^*)\geq s_r/2\geq2^{-r-2}\), and
\[
    |S_i^{r+1}|,|S_j^{r+1}|
    \;\geq\;
    \frac{f_r^2}{48n}\cdot\frac{s_r}{4x^2}
    \;\geq\;
    \frac{f_r^2}{384\cdot2^{r}nx^2}
    \;\geq\;
    \frac{f_r^2}{ny}
    \;=\;
    f_{r+1} .
\]
For \(\ell\notin\{i,j\}\), let \(q^{r+1}_\ell=q^r_\ell\), and let \(S_\ell^{r+1}\) consist
of those agents of \(S_\ell^r\) that take part in none of these \(n/4\)
interactions. Let \(\mathbf X_\ell\) be the number of times an agent of \(S_\ell^r\) takes
part in one of these interactions. It is a sum of \(n/4\) independent random
variables with values in \(\{0,1,2\}\), one for each interaction, each with expectation
at most \(2|S_\ell^r|/n\), so \(\E{\mathbf X_\ell}\leq|S_\ell^r|/2\). By a Chernoff bound,
applied to \(\mathbf X_\ell/2\), \(\mathbf X_\ell\leq3|S_\ell^r|/4\), since
\(|S_\ell^r|\geq f_r\geq n^{7/8}\). So at least \(|S_\ell^r|/4\) agents of \(S_\ell^r\) take part
in none of these interactions, and
\(|S_\ell^{r+1}|\geq f_r/4\geq f_r^2/ny=f_{r+1}\), the last inequality because
\(f_r\leq n\) and \(y\geq4\).

\textbf{Step 5: some agent outputs a wrong value.} The induction applies at most \(k\) concentration bounds per step (one for the clean
interactions, one for the good outcomes, and one for each of the other \(k-2\) agents), so
by a union bound all of them hold with probability at least
\(1-R(100/n^{3/4}+(k-1)/n^3)\geq1/2\), since \(R\leq\log\log n\); in particular, how
large \(n\) must be does not depend on \(T\).

On that event, the replay stops at some step \(r^*\leq R\), so each of the states
\(q^{r^*}_1,\ldots,q^{r^*}_k\) has an output that is correct for population size
\(k\). By \eqref{eq:space-mL}, at least \(f_{r^*}\geq n^{7/8}\geq1\) agents of the
size-\(n\) population are in state \(q^{r^*}_1\) once step \(r^*\) has been
replayed, and so output a value that is correct for population size \(k\), and
hence incorrect for population size \(n\), since \(n>k^{\epsilon^2}\). The
replay exposes \(n/4\) interactions for each of at most \(R\) steps of \(W\), so it
takes at most \(R/4\leq kT/2\) parallel time.

\textbf{Step 6: the expected time.} This argument starts from an arbitrary configuration of \(n\) agents with at most
\(x\) distinct states present: it uses the configuration only to find a state
\(q_0\) held by at least \(n/x\) agents. Before \(\leaveT_x\), every configuration has
this property, since at most \(x\) distinct states have appeared. Moreover, if more
than \(x\) distinct states appear in total, then \(\leaveT_x\) has occurred. So, at any
time before \(\leaveT_x\), whatever happened earlier, \(\leaveT_x\) occurs within the next
\(R/4\) parallel time with probability at least \(1/2\).

Now divide the execution from \(\vc\) into consecutive windows of \(R/4\) parallel
time. By the above, given that \(\leaveT_x\) has not occurred before a window, it
occurs during that window with probability at least \(1/2\). So the number of
windows until \(\leaveT_x\) occurs is stochastically dominated by a geometric random
variable with success probability \(1/2\), whose expectation is \(2\). Hence
\(\E{\leaveT_x}\leq2\cdot R/4\leq kT<2kT\), contradicting the hypothesis. So \((\star)\) fails: that is,
\(\log x>\log n/2^{2kT+5}-kT-9/2\).
\end{proof}

The hypothesis \(\E{\leaveT_x(\vc)}\geq2kT\) holds, for example, if
\(\Pr{\leaveT_x(\vc)\geq4kT}\geq1/2\), that is, if with probability at least
\(1/2\) the protocol keeps a correct output for \(4kT\) parallel time while at most
\(x\) distinct states appear; in particular, it holds when the protocol's holding
time and space bounds hold WHP, as for our protocol.

The bound is trivial unless \(\log n>2^{2kT+5}(kT+9/2)\), that is, unless \(n\) is
doubly exponential in \(kT\). As discussed before
\cref{cor:holding-constant-time}, \(T\) does not depend on \(n\), and a protocol
such as ours, whose expected convergence time depends only on the current population size,
has such a bound \(T\) for every constant \(k\), unlike~\cite{doty2022dynamic,kaaser2024dynamic}, where the expected convergence time also
depends on \(\smaxout\) (\cref{tab:comparison}). For such protocols, the bound is
logarithmic in \(n\) for all sufficiently large \(n\).

\begin{corollary}
\label{cor:space-constant-time}
Let \(P\), \(k\), \(T\), \(n\), and \(x\) be as in \cref{lem:space-impossibility}.
Then \(\log x=\Omega(\log n)\): \(P\) needs \(\Omega(\log n)\) bits of memory per
agent. In particular, since our protocol uses \(O(\log\smax+\log n)\) bits
(\cref{thm:space-upper-bound}), its space is optimal.
\end{corollary}

\begin{proof}
Since \(k\) and \(T\) do not depend on \(n\), we have \(\log n\geq2^{2kT+6}(kT+9/2)\)
for all sufficiently large \(n\). Then \(kT+9/2\leq\log n/2^{2kT+6}\), so
\cref{lem:space-impossibility} gives
\(\log x>\log n/2^{2kT+5}-\log n/2^{2kT+6}=\log n/2^{2kT+6}\).
\end{proof}

\bibliography{references}

\clearpage
\appendix

\section{EstR calculation}
\label{app:estr}

\cref{protocol:update-estr} computes \(\estr\), a rough estimate of \( n\), correct up to a polynomial factor. The protocol first spreads the maximum of the $\estr$ values, and then  calls \cref{protocol:update-matches}, \cref{protocol:attempt-generate-id}, \cref{protocol:update-ids}, \cref{protocol:update-patience}, \cref{protocol:propagate-estr}, and \cref{protocol:lagged-estimate} as subroutines.%

\renewcommand{\thealgorithm}{1}
\begin{algorithm}[H]
    \caption{$\UpdateEstR(\au,\av)$}
    \label{protocol:update-estr}
    \begin{algorithmic}[100]
        \LeftComment{Described in \cref{sec:layer-estr}.}
        \State{$\au.\estr,\av.\estr \gets \max\{\au.\estr,\av.\estr\}$}
        \LeftComment{An agent keeps the fields indexed by \(\threshold\) (an \emph{entry}) for every \(\threshold\in\{2^{64},2^{128},2^{256},\dots\}\) with \(\threshold\leq\estr^{2}\); only those with \(\threshold\leq\estr^{1/64}\) are tested in \(\AdjustEstR\). A missing entry is created with its default values: \(\id=-1\), and \(\strength\), \(\matches\), and every \(\maxstrength[\threshold][e]\) equal to \(0\).}
        \For{$\aw \in \{\au,\av\}$}
        \State{create $\aw$'s missing entries at thresholds $\threshold\leq\aw.\estr^{2}$}
        \EndFor
        \For{$\threshold \in \{2^{64}, 2^{128}, 2^{256}, \dots, \au.\estr^{2} \}$}
        \LeftComment{Discard an ID whose strength is above the value \(\AttemptGenerateID\) assigns, before \(\UpdateMatches\) compares the IDs (\cref{par:discard}).}
        \For{$\aw \in \{\au,\av\}$}
        \If{$\aw.\strength > 114\log\threshold+24$}
        \State{$\aw.\strength \gets 0$}
        \State{$\aw.\id \gets -1$}
        \EndIf
        \EndFor
        \State{$\call{update-matches}{\UpdateMatches}(\au,\av,\threshold)$}
        \State{$\call{update-ids}{\UpdateIDs}(\au,\av,\threshold)$}
        \State{$\call{update-patience}{\UpdatePatience}(\au,\av,\threshold)$}
        \LeftComment{Generation comes last, so that an agent first receives its partner's patience.}
        \For{$\aw \in \{\au,\av\}$}
        \State{$\call{attempt-generate-id}{\AttemptGenerateID}(\aw,\threshold)$}
        \EndFor
        \EndFor
        \For{$\aw \in \{\au,\av\}$}
        \State{$\call{lagged-estimate}{\UpdateHistory}(\aw)$}
        \State{$\call{propagate-estr}{\AdjustEstR}(\aw)$}
        \EndFor
    \end{algorithmic}
\end{algorithm}

The subprotocols reference the fields in \cref{tab:definitions-id-estimates}.

\begin{table}[ht]
\centering
\caption{Core ID and estimate variables.}
\label{tab:definitions-id-estimates}
\begin{tabular}{p{0.22\linewidth} p{0.70\linewidth}}
\hline
\textbf{Variable / term} & \textbf{Meaning} \\
\hline

\(\id\) &
Random identifier for a decaying epidemic event. Larger IDs override smaller
IDs, allowing simultaneous ID events to compete. \\

\(\strength\) &
Remaining strength of an ID signal. It decreases as the signal spreads and
limits how many agents one ID event can reach. \\

\(\maxstrength[\threshold][e]\) &
Patience: one decaying signal for each estimate \(e\) (a value of the form
\(2^{2^k}\)), created by an agent
whose lagged estimate is \(e\) when it generates an ID. It temporarily blocks new
ID generation at agents whose lagged estimate is at most \(e\), giving existing
IDs time to spread and compete. Values for different estimates never override
each other. \\

\(\estlag\) &
Lagged estimate: the largest \(\estr\) the agent has now or had during its last
\(H_\threshold=3500\log\threshold+736\) interactions, computed by \(\LaggedEstimate\)
(\cref{protocol:lagged-estimate}) and not stored. It
is used, instead of \(\estr\), for generating IDs: it sets the ID's range, the
estimate at which the new patience is recorded, and which patience blocks the
agent. \\

\(\esthist\) &
History of earlier estimates, one list per agent: each estimate larger than every
estimate the agent has used since, with its age in interactions
(\cref{protocol:lagged-estimate}). \\

\(\matches\) &
Number of consecutive interactions in which an agent sees the same relevant
ID; reset to \(0\) whenever the agent generates a fresh ID. \\

\(\threshold\) &
Candidate population-size threshold, of the form \(2^{2^k}\), against which the
protocol tests whether \(n\) is at most \(\threshold\); a successful test shows that \(n\) is at
most \(\threshold^{64}\). The patience and strength
budgets at this scale are proportional to \(\log\threshold\). An agent keeps the
fields indexed by \(\threshold\) for every \(\threshold\leq\estr^{2}\), and tests those with
\(\threshold\leq\estr^{1/64}\). \\

\(\estr\) &
Fast estimate of the population size, maintained WHP in the
range \(n\leq \estr<n^{128}\). \\

\hline
\end{tabular}
\end{table}

Agents correct it upward by repeatedly sampling geometric random variables:
the largest sample generated across the population is, with reasonable
probability, close to \(\log n\), and this maximum spreads by epidemic.
Agents correct it downward by running a "checking" test in parallel for many
candidate thresholds \(\threshold\in\{2^{64},2^{128},2^{256},\ldots\}\), each a guess for
an upper bound on \(n\). At threshold \(\threshold\), an agent occasionally generates a random ID, which
then spreads as a decaying epidemic: the larger of two IDs a pair of agents
hold overwrites the smaller, but the associated strength decreases by one
with each such comparison. If \(\log\threshold\) is at least on the order of \(\log n\),
this decay budget is enough for one ID to reach essentially the whole
population before it can be replaced, so agents observe long runs of
repeated matches with the same ID and conclude \(n\leq\threshold\); if \(\log\threshold\) is
much smaller than \(\log n\), the decay prevents any one ID from conquering
the population, and no such run of matches occurs. The pseudocode follows,
and \cref{sec:estr-main} states the main lemmas of this layer.

In \cref{protocol:update-matches}, we check if all both agents have matching non-null (not -1) ID's for the given threshold. This is the mechanism that ultimately leads to $\estr$ changing. In the event of a match, we increment our $\matches$ counter; otherwise we reset it to 0. This means that only after many consecutive ID matches will the $\matches$ field increase to a significant number.

\renewcommand{\thealgorithm}{1.1}
\begin{algorithm}[H]
    \caption{$\UpdateMatches(\au,\av,\threshold)$}
    \label{protocol:update-matches}
    \begin{algorithmic}[100]
        \LeftComment{Described under \hyperref[par:checking-ids]{Checking if IDs are all the same} in \cref{sec:layer-estr}. The
        condition compares the pair; the result is written into \(\aw\).}
        \If{$\au.\id = \av.\id$ \textbf{and} $\au.\id \neq -1$}
        \For{$\aw \in \{\au,\av\}$}
        \State{$\aw.\matches \gets \min\{\aw.\matches+1, 15\log\threshold\}$}
        \EndFor

        \Else
        \For{$\aw \in \{\au,\av\}$}
        \State{$\aw.\matches \gets 0$}
        \EndFor
        \EndIf
    \end{algorithmic}
\end{algorithm}

In \cref{protocol:attempt-generate-id}, each agent checks whether any patience recorded at an estimate at least its lagged estimate \(\estlag\) is left. This check ensures, WHP, that after an ID from a sufficient pool is generated, there is a period in which no new ID is generated, so the highest existing ID has time to spread throughout the population.

If no such patience is left, the agent generates a random integer from an interval determined by \(\estlag\). The interval is long enough that independently generated duplicate IDs do not create enough collisions to falsely drive $\matches$ to its limit when the true population exceeds $\threshold$. In \cref{lem:id-limited-sharing}, we show that our ID intervals are sufficiently large for these purposes.

When an ID is generated, $\strength$ is set to $114\log\threshold+24$, and the patience value \(\maxstrength[\threshold][\estlag]\) at the agent's lagged estimate is set to \(700\log\threshold+160\). The $\strength$ value is high enough to ensure that the ID has the capability to reach a population of $\threshold$, but not $\threshold^{128}$. The patience value is large enough that the patience outlasts every ID generated before it (Step~2 in the proof of \cref{lem:estr-shrinks}).

Recording patience at the lagged estimate means that IDs picked from shorter intervals can be overridden by new IDs picked from a longer interval, rather than having these new IDs blocked by patience recorded at a smaller estimate.

When generating IDs for a given threshold, the range of possible IDs depends on both $\estlag$ and $\threshold$. For a given $\estlag$, the pool of IDs follows a ``U'' shape --- both very small $\threshold$ values and $\threshold$ values near $\estlag$ must use a bigger range of IDs. For very small $\threshold$ values, $\matches$ does not need to increment as high, meaning our IDs must be unique enough to ensure that very few collisions occur. On the other hand, very large $\threshold$ values have very high initial strengths, so we need a bigger ID range because even a few independently generated duplicate IDs could infect the entire population.

Additionally, the intervals that IDs are generated from are structured such that all possible IDs generated by agents with a lower $\estlag$ value are lower (\cref{lem:id-ranges}). This allows IDs picked from a greater interval (and are therefore less likely to have a collision) are prioritized when IDs are spread.

\renewcommand{\thealgorithm}{1.2}
\begin{algorithm}[H]
    \caption{$\AttemptGenerateID(\aw,\threshold)$}
    \label{protocol:attempt-generate-id}
    \begin{algorithmic}[100]
        \LeftComment{Described under \hyperref[par:id-generation-distribution]{ID generation distribution} and \hyperref[par:controlling-id-generation]{Controlling ID generation} in \cref{sec:layer-estr}.}
        \LeftComment{Here $\aw.\estlag$ is the lagged estimate $\call{lagged-estimate}{\LaggedEstimate}(\aw,\threshold)$. Generate a new ID only if no patience recorded at an estimate at least the agent's lagged estimate is left.}
        \If{$\threshold\leq\aw.\estlag^{1/64}$ \textbf{and} $\aw.\maxstrength[\threshold][e]=0$ for every estimate $e\geq\aw.\estlag$}
        \LeftComment{The ranges $[\idlow,2\idlow)$ for different values of $\aw.\estlag$ are disjoint and increase with $\aw.\estlag$, so the ID itself records the estimate it was generated with.}
        \State{$\idlow \gets 2^{25}\cdot2^{62\log\threshold}\cdot2^{\log\aw.\estlag/\log\threshold}\cdot243\log\aw.\estlag$}
        \State{$\aw.\id \gets$ uniformly random integer in $[\idlow,2\idlow)$}
        \State{$\aw.\strength \gets 114\log\threshold+24$}
        \State{$\aw.\maxstrength[\threshold][\aw.\estlag] \gets 700\log\threshold+160$}
        \State{$\aw.\matches \gets 0$}
        \EndIf
    \end{algorithmic}
\end{algorithm}

In each interaction, between the two agents, then the higher ID spreads, overwriting the lower ID. If both IDs match, then the agent with the higher $\strength$ value takes precedence. If $\strength$ is tied, then neither agent spreads its ID (Note that it wouldn't matter which ID took precedence). When an agent spreads its ID, it shares its $\id$ and $\strength$ field, overwriting the other agent's data for that value of $\threshold$.

After the ID fields are spread, both agents decrement their $\strength$ value, by one, stopping at zero. In the event that an agent ends up with $\strength=0$ and $\id=-1$, representing a ``missing'' or ``null'' ID. Such an ID is overridden by any other non-null ID and does not count towards matching.

\renewcommand{\thealgorithm}{1.3}
\begin{algorithm}[H]
    \caption{$\UpdateIDs(\au,\av,\threshold)$}
    \label{protocol:update-ids}
    \begin{algorithmic}[100]
        \LeftComment{Described under \hyperref[par:id-spreading]{ID spreading} in \cref{sec:layer-estr}.}
        \LeftComment{Propagate the highest ID. IDs generated with a larger estimate are higher
        (\cref{protocol:attempt-generate-id}), so they take precedence.}

        \If{$\au.\id < \av.\id$}
        \If{$\av.\strength > 52\log\threshold$}
        \State{$\au.\id \gets \av.\id$}
        \State{$\au.\strength \gets \av.\strength$}
        \EndIf
        \ElsIf{$\av.\id < \au.\id$}
        \If{$\au.\strength > 52\log\threshold$}
        \State{$\av.\id \gets \au.\id$}
        \State{$\av.\strength \gets \au.\strength$}
        \EndIf
        \Else
        \State{$\au.\strength,\av.\strength \gets \max(\au.\strength,\av.\strength)$}
        \EndIf

        \LeftComment{Fade ID signal. (A strength above the value \(\AttemptGenerateID\) assigns was discarded at the start of the threshold's step in \cref{protocol:update-estr}.)}
        \For{$\aw \in \{\au,\av\}$}
        \State{$\aw.\strength \gets \max\{0,\aw.\strength-1\}$}
        \If{$\aw.\strength = 0$}
        \State{$\aw.\id \gets -1$}
        \EndIf
        \EndFor
    \end{algorithmic}
\end{algorithm}

Next, we update the patience values. An agent has one patience value
\(\maxstrength[\threshold][e]\) for each estimate \(e\) (a value of the form \(2^{2^k}\)): it
is the patience left by agents that generated an \id*\ while their lagged estimate was
\(e\). For each estimate \(e\), both agents take the larger of their two values of \(\maxstrength[\threshold][e]\), and then decrement it by one, down to zero. The values for different estimates do not interact.
\renewcommand{\thealgorithm}{1.4}
\begin{algorithm}[H]
    \caption{$\UpdatePatience(\au,\av,\threshold)$}
    \label{protocol:update-patience}
    \begin{algorithmic}[100]
        \LeftComment{Described under \hyperref[par:controlling-id-generation]{Controlling ID generation} in \cref{sec:layer-estr}.}
        \LeftComment{Each estimate \(e\) has its own patience value \(\maxstrength[\threshold][e]\), set by agents that generate an ID while their lagged estimate is \(e\), so patience recorded at one estimate never overrides patience recorded at another. Only the values that are positive at one of the two agents need to be stored and updated.}
        \For{every estimate $e$}
        \LeftComment{Discard a value above the one \(\AttemptGenerateID\) assigns, before it is used (\cref{par:discard}).}
        \For{$\aw \in \{\au,\av\}$}
        \If{$\aw.\maxstrength[\threshold][e] > 700\log\threshold+160$}
        \State{$\aw.\maxstrength[\threshold][e] \gets 0$}
        \EndIf
        \EndFor
        \State{$\au.\maxstrength[\threshold][e],\av.\maxstrength[\threshold][e] \gets \max\{\au.\maxstrength[\threshold][e],\av.\maxstrength[\threshold][e]\}$}
        \LeftComment{Fade the patience signal.}
        \For{$\aw \in \{\au,\av\}$}
        \State{$\aw.\maxstrength[\threshold][e] \gets \max\{0,\aw.\maxstrength[\threshold][e]-1\}$}
        \EndFor
        \EndFor
    \end{algorithmic}
\end{algorithm}

When an agent's \(\estr\) increases, either by copying a larger estimate at the start of
\cref{protocol:update-estr} or by an upward correction in \cref{protocol:propagate-estr},
the range of thresholds \(\threshold\leq\estr^{2}\) at which it keeps an entry grows. Each
new threshold gets a fresh entry with its default values (\cref{protocol:update-estr}),
the same as an entry that is created again after \(\estr\) has fallen
(\cref{par:discard}). At every threshold, the increase also raises \(\estlag\), which is
never smaller than \(\estr\) (\cref{protocol:lagged-estimate}). If no patience is then
recorded at an estimate at least the new \(\estlag\), \(\AttemptGenerateID\) generates a
new ID for the agent, drawn from the larger range of its new estimate
(\cref{lem:id-ranges}).%

Lastly, we adjust the value of $\estr$ based on $\matches$. For each agent and each threshold, we check whether $\matches=15\log\threshold$ and whether the agent's $\id$ is at least $\idlow(\threshold,\estr)$, the lower end of the range that an agent with lagged estimate equal to the agent's current $\estr$ would use; that is, whether the ID was generated by an agent whose lagged estimate was at least the agent's current estimate (\cref{lem:id-ranges}). For the lowest threshold \(\threshold\) passing both checks, the agent sets its new $\estr$ to $\threshold^{64}$.

Otherwise, at the end of the interaction, the agent samples a geometric random variable \(\RG\), with \(\Pr{\RG\geq k}=2^{-k}\) for every integer \(k\geq0\) (the number of tails before the first heads in a sequence of fair coin flips). It rounds the sample up to the nearest power of two \(2^k\), and if \(2^{2^k}\) exceeds \(\estr\), it sets \(\estr\) to \(2^{2^k}\). By \cref{lem:estr-grows}, WHP, within \(O(\log n)\) time some agent generates a sample that is at least \(\log n\), which gives \(\estr\geq n\). This procedure is the only way for the largest value of \(\estr\) in the population to increase, and by \cref{lem:estr-holds-below}, WHP it does not increase \(\estr\) beyond \(n^{64}\).%

\renewcommand{\thealgorithm}{1.5}
\begin{algorithm}[H]
    \caption{$\AdjustEstR(\aw)$}
    \label{protocol:propagate-estr}
    \begin{algorithmic}[100]
        \LeftComment{Described in \cref{sec:layer-estr}.}
        \LeftComment{Correct the estimate downward if some threshold's match counter has
        saturated on a large enough ID, and upward otherwise.}

        \LeftComment{Collect the thresholds whose match counter has saturated on an ID at least the lower end of the range that $\AttemptGenerateID$ uses for the lagged estimate $\aw.\estr$, i.e., an ID generated by an agent whose lagged estimate was at least $\aw.\estr$.}
        \State{$S \gets \emptyset$}
        \For{$\threshold \in \{2^{64},2^{128},\dots,\aw.\estr^{1/64}\}$}
        \State{$\idlow \gets 2^{25}\cdot2^{62\log\threshold}\cdot2^{\log\aw.\estr/\log\threshold}\cdot243\log\aw.\estr$}
        \If{$\aw.\matches = 15\log\threshold$ \textbf{and} $\aw.\id\geq\idlow$}
        \State{$S \gets S\cup\{\threshold\}$}
        \EndIf
        \EndFor
        \If{$S\neq\emptyset$}
        \State{$\aw.\estr \gets \min\{\threshold^{64} \mid \threshold\in S\}$}
        \Else
        \State{$g \gets$ a sample of $\RG$, with $\Pr{\RG\geq k}=2^{-k}$ for $k\geq0$}
        \State{$k = \min \{i \mid 2^i \ge g\}$}
        \State{$\aw.\estr \gets \max\{\aw.\estr, 2^{2^k} \}$}
        \EndIf
        \LeftComment{Entries are kept only for thresholds up to $\aw.\estr^{2}$. An entry that is created
        again later starts at its default values (\cref{protocol:update-estr}). Recorded estimates
        are kept only as long as the longest window at these thresholds
        (\cref{protocol:lagged-estimate}).}
        \State{Delete $\aw$'s entries at thresholds above $\aw.\estr^{2}$}
        \State{Delete every pair $(f,a)$ of $\aw.\esthist$ with $a\geq H_{\aw.\estr^{2}}$}
    \end{algorithmic}
\end{algorithm}

Just before \(\AdjustEstR\), \(\UpdateHistory\) records the estimate the agent used in the
interaction and deletes the recorded estimates that are at most a later one
(\cref{protocol:lagged-estimate}); at its end, \(\AdjustEstR\) deletes the recorded
estimates that are older than every window the agent uses. The lagged estimate at a
threshold \(\threshold\) is the largest of the agent's current estimate and the recorded
estimates from its last \(H_\threshold\) interactions. A deleted estimate is either at most a
later one, which stays in every window at least as long, or older than every window that
the agent uses. So \(\LaggedEstimate\) returns the largest estimate the agent has now or
had during its last \(H_\threshold\) interactions.

\renewcommand{\thealgorithm}{1.6}
\begin{algorithm}[H]
    \caption{$\UpdateHistory(\aw)$ and $\LaggedEstimate(\aw,\threshold)$}
    \label{protocol:lagged-estimate}
    \begin{algorithmic}[100]
        \LeftComment{Described under \hyperref[par:controlling-id-generation]{Controlling ID generation} in \cref{sec:layer-estr}.}
        \LeftComment{$\aw.\esthist$ is a list of pairs $(f,a)$, oldest first: an estimate $f$ that $\aw$ used in an earlier interaction (its $\estr$ after the max step), and the number $a$ of interactions that $\aw$ has completed since the last one in which it used $f$. It keeps only the estimates that are larger than every estimate $\aw$ has used since, so its values decrease from oldest to newest. It is empty in the initial state.}
        \LeftComment{$\UpdateHistory$ is called in each interaction of $\aw$ just before $\AdjustEstR$, so $\aw.\estr$ is still the estimate that $\aw$ used in the interaction. It records this estimate and deletes the estimates that can no longer be the largest in a window. ($\AdjustEstR$ deletes those older than the longest window that $\aw$ uses.) Usually the recorded estimate replaces the one from the agent's previous interaction.}
        \Function{\UpdateHistory}{$\aw$}
        \State{add $1$ to $a$ in every pair $(f,a)$ of $\aw.\esthist$}
        \State{append $(\aw.\estr,0)$ to $\aw.\esthist$}
        \State{delete every pair $(f,a)$ with $f\leq f'$ for a later pair $(f',a')$}
        \EndFunction
        \Statex
        \LeftComment{The lagged estimate $\aw.\estlag$ at threshold $\threshold$: the largest estimate that $\aw$ has now or had in its last $H_\threshold:=3500\log\threshold+736$ interactions.}
        \Function{\LaggedEstimate}{$\aw,\threshold$}
        \State{\Return $\max\bigl(\{\aw.\estr\}\cup\{f : (f,a)\in\aw.\esthist\text{ and }a<H_\threshold\}\bigr)$}
        \EndFunction
    \end{algorithmic}
\end{algorithm}

\subsection{Main lemmas}
\label{sec:estr-main}
The rest of the paper uses the following lemmas about \(\estr\). They say that \(\estr\) is corrected upward (\cref{lem:estr-grows}),
that \(\estr\) never rises above its initial maximum or \(n^{64}\)
(\cref{lem:estr-holds-below}), that an estimate of at least \(n\) never falls below \(n\)
(\cref{lem:estr-floor}), and that \(\estr\) is corrected downward
(\cref{lem:estr-shrinks}); \cref{lem:estr-bounds} combines them.
Their proofs use lemmas from \cref{app:support-estr}, which also contains the bulk of
the downward correction, as well as many of the deeper technical mechanics used in these proofs. Let \(\threshold_0\) be the threshold with
\(n\leq\threshold_0<n^{2}\).\\

The upward correction is the simpler direction: over \(3\log n\)
parallel time, so many geometric random variables get sampled across the
population that, WHP, at least one comes out \(\geq\log n\), pushing that
one agent's \(\estr\) up to at least \(n\). Since nothing is decreasing \(\estr\)
during this argument, that value can only get copied around, never lost,
so it spreads to the whole population by ordinary epidemic in another
\(O(\log n)\) time.

\begin{observation}\label{lem:estr-grows}
Suppose that during the interval considered, no agent decreases its value
of \(\log\estr\). Then, within \(8\log n\) parallel time, all agents have
\(\estr\geq n\) with probability at least \(1-2/n^3\).
\end{observation}

\begin{proof}
During the first \(3\log n\) parallel time, there are \(3n\log n\)
interactions, hence \(3n\log n\) generated values of \(\RG\). In each
interaction, \(\Pr{\RG\geq\log n}=2^{-\log n}=1/n\), so the probability that
no generated \(\RG\) is at least \(\log n\) is at most
\((1-1/n)^{3n\log n}\leq e^{-3\log n}=n^{-3/\ln2}<1/n^3\). Thus, with
probability at least \(1-1/n^3\), some agent obtains
\(\log\estr\geq2^{\lceil\log\RG\rceil}\geq\RG\geq\log n\).

By assumption, no agent decreases its \(\log\estr\) value, so the maximum
\(\log\estr\) value spreads by epidemic. By the epidemic max-propagation bound
of~\cite[Corollary~2.8]{burman2021timeoptimal} (the same non-decaying,
pure-maximum spreading rule used
in~\cref{lem:estr-shrinks}), within an
additional \(5\log n\) parallel time, all agents have this value with
probability at least \(1-1/n^3\).

By a union bound, with probability at least \(1-2/n^3\), all agents have
\(\estr\geq n\) within \(3\log n+5\log n=8\log n\) parallel time.
\end{proof}

This next lemma shows the upward-correction mechanism cannot make \(\estr\)
run away to unboundedly large values: WHP, no geometric
sample drawn anywhere in the population over the next \(n^{10}\) parallel
time ever exceeds \(32\log n\), so no single upward correction can push an
agent's \(\estr\) above \(n^{64}\). Since \(\estr\) otherwise only changes by
copying a neighbor's value or by a downward correction, the population-wide
maximum of \(\estr\) can therefore never rise above whichever is bigger, its
starting value \(M\) or \(n^{64}\) --- an agent can only adopt a bigger
value from a fresh sample (capped below \(n^{64}\)) or from another agent
who, by the same reasoning, was already within this bound.

\begin{lemma}\label{lem:estr-holds-below}
Let \(M\) be the largest value of \(\estr\). Then, with
probability at least \(1-1/n^3\), every agent has
\(\estr\leq\max(M,n^{64})\) for the next \(n^{10}\) time.
\end{lemma}

\begin{proof}
During \(n^{10}\) parallel time, there are \(n^{11}\) interactions, and
since one \(\RG\) is generated for each of the two participants in an
interaction, there are \(2n^{11}\) generated values of \(\RG\).

We first show that, WHP, none of these generated values
is at least \(32\log n\). For a single generated value,
\(\Pr{\RG\geq32\log n}=2^{-32\log n}=1/n^{32}\), so by a union bound over
all \(2n^{11}\) generated values,
\[
    \Pr{\exists\RG\geq32\log n}\leq 2n^{11}\cdot\frac{1}{n^{32}}=\frac{2}{n^{21}}\leq\frac{1}{n^3}.
\]

On this event, no interaction creates a value of \(\estr\) above
\(\max(M,n^{64})\). The max step only copies a value that some agent already
has. A downward correction only lowers an agent's value, since it sets
\(\estr\gets\threshold^{64}\) for a tested threshold, which has
\(\threshold^{64}\leq\estr\). An upward correction sets \(\estr\) to at most the
larger of its old value and \(2^{\ceiltwo{\RG}}<n^{64}\), since \(\RG<32\log n\). Since no
agent initially has a value above \(\max(M,n^{64})\), and no such value is ever created, none
ever appears.

Hence, with probability at least \(1-1/n^3\), every agent has
\(\estr\leq\max(M,n^{64})\) for the next \(n^{10}\) parallel time.
\end{proof}

The next lemma shows that an estimate of at least \(n\), once reached, is never lost: a
downward correction to below \(n\) would need a saturated match counter on an \id*\
generated by an agent whose lagged estimate is at least \(n\), and
\cref{lem:matches-doesn't-increase}, applied at every threshold small enough for this,
shows that this does not happen. It also gives every agent an entry at
\(\threshold_0\), which the downward correction uses.

\begin{lemma}\label{lem:estr-floor}
With probability at least \(1-2/n^2\), from \(224\log n+48\) until \(2n^{10}\) parallel
time, every agent has \(\estr\geq n\) and an entry at \(\threshold_0\).
\end{lemma}

\begin{proof}
By \cref{lem:matches-doesn't-increase}, applied to each of the at most \(\log\log n\)
thresholds \(\threshold\) with \(\log\threshold\geq64\) and \(\threshold^{64}<n\), with
probability at least \(1-5\log\log n/n^3\), during \([216\log n+48,\,2n^{10}]\) no agent
has \(\matches[\threshold]\geq15\log\threshold\) at such a threshold while holding an \id*\
generated by an agent with \(\estlag\geq n\). Let \(v\) have
\(\estr\geq n\) at some time in the period. The max step and upward corrections
do not lower \(\estr\). A downward correction at a threshold \(\threshold\) needs
\(\matches[\threshold]=15\log\threshold\) and \(\id[\threshold]\geq\idlow(\threshold,\estr)\). By
\cref{lem:id-ranges}, the latter means an \id*\ generated by an agent with
\(\estlag[\threshold]\geq\estr\geq n\). (By \cref{lem:id-limited-generation-overlap}, as
applied in the proof of \cref{lem:id-limited-sharing}, every \id*\ held after
\(210\log n+48\) parallel time has the value of an \id*\ generated since the start, so
values left from before do not give another way through the check.) For
\(\threshold^{64}<n\) this is excluded, and otherwise the new estimate
is \(\threshold^{64}\geq n\). So \(v\) keeps
\(\estr\geq n\) for the rest of the period. By the argument of
\cref{lem:estr-grows}, with probability at least \(1-1/n^3\), some agent samples
\(\RG\geq\log n\) during \([216\log n+48,219\log n+48]\), and then has
\(\estr\geq n\). From then on, the set of agents with \(\estr\geq n\)
never shrinks, and an agent that interacts with one of them joins it. So, by the
epidemic bound used in \cref{lem:estr-grows}, with probability at least \(1-1/n^3\),
every agent has joined by \(224\log n+48\). Finally, an agent with \(\estr\geq n\) keeps
an entry at every \(\threshold\leq\estr^{2}\), and \(\threshold_0<n^{2}\). The failure
probability is at most \(5\log\log n/n^3+2/n^3\leq2/n^2\).
\end{proof}

The downward correction is the main difficulty of this layer. Its proof follows the
execution in five steps: the patience of a generation with the largest estimate blocks
every agent for a while, during which every old \id*\ fades; then the patience of a
second generation with the largest estimate blocks every agent. Then that \id*, or an \id* just after it -- whichever is largest -- spreads to the entire population. The agents' match counters saturate, causing the agents to shink their estimate.

\begin{lemma}\label{lem:estr-shrinks}
For all sufficiently large \(n\), with probability at least \(1-n^{-4/3}\), within
\(10^4\log n\) parallel time, every agent has
\(\estr<n^{128}\).
\end{lemma}

\begin{proof}
Let $M$ be the greatest value of $\estr$ in the population at any given time. Similarly, the
estimate of an \id*\ is the lagged estimate $\estlag$ of the agent that generated it,
roughly the largest $\estr$ that this agent had during its last few interactions; we
write $e_C$ for the estimate of an \id*\ $C$. A higher value of $e$ corresponds to a higher \id*.  If \(M<n^{128}\), this lemma's claim has been achieved. So until then we assume that \(M\geq n^{128}\). We show this lemma using five steps. Each step begins when the previous
one ends, or at a generation that the previous one finds, and we state only how long it
takes given what holds when it begins; at the end we add up these times. Each step also
uses lemmas that hold WHP, and at the end we add up their failure
probabilities.

First, by \cref{lem:estr-floor}, after \(224\log n+48\) parallel time, every agent has its
entry at \(\threshold_0\). So the hypotheses of \cref{lem:estr-lag} hold from then on,
and we apply it until \(10^4\log n\) parallel time. Also, \cref{lem:estr-cleanup,lem:estr-quiet} can
be applied from any later time, as long as the interval of \cref{lem:estr-quiet} lies in
the first \(10^4\log n\) parallel time; the total time below shows that it does.

\emph{Step 1: a period without generations.} Apply \cref{lem:estr-quiet} from the time at
which this step begins. Within \(2000\log\threshold_0+420\), \id*\ \(B\) is generated at time $t_B$, and no \id is generated during
\([t_B+5\log n,\,t_B+5\log n+250\log\threshold_0]\).

\emph{Step 2: old \id*{}s fade.} This step begins at time \(t_B+5\log n\). By
\cref{lem:estr-cleanup}, within \(228\log\threshold_0+14\log n+48\), every \id*\ held at
\(\threshold_0\) was generated at or after the time at which this step began. By Step~1,
no agent generates during the first \(250\log\threshold_0\) of this step, and
\(228\log\threshold_0+14\log n+48<250\log\threshold_0\), since
\(\threshold_0\geq n\) and \(\threshold_0\geq2^{64}\). So when this step ends, no agent
holds an \id*, and from then on, every \id*\ held was generated after this step ended.

\emph{Step 3: the patience of the generation with the largest estimate blocks every
agent.} Let \(s\) be the time at which Step~2 ends. Apply \cref{lem:estr-quiet} from
\(s\), which shows that some \id* \(C\), was generated at time \(t_C\) by an agent with estimate
\(e_C\); so \(C\) is the first generation during
\([s,\,s+2250\log\threshold_0+5\log n+420]\) with the largest corresponding $\estlag$ of the agent that generated it. Then
\(e_C\geq M(s)\), \(C\) is generated within \(2000\log\threshold_0+420\), and no agent
generates during \([t_C+5\log n,\,t_C+5\log n+250\log\threshold_0]\). Step~4 shows that
this is long enough for the largest \id*\ to spread and be tested. By the choice of \(C\),
no generation during \([s,\,s+2250\log\threshold_0+5\log n+420]\) has an estimate above
\(e_C\), and every generation during \([s,t_C)\) has an estimate below \(e_C\).

\emph{Step 4: the largest \id*\ spreads.} Let \(I\) be the largest \id*\ generated during
\([t_C,\,t_C+5\log n]\), at time \(t_I\), with estimate \(e_I\). Since the \id*\ of \(C\) is
one of them, \(e_I\geq e_C\) (\cref{lem:id-ranges}). Since \(t_I\leq t_C+5\log n\) and
\(5\log n+16\log\threshold_0\leq250\log\threshold_0\), no agent generates during
\((t_C+5\log n,\,t_C+10\log n+16\log\threshold_0]\), by Step~3; and since
\(t_C\leq s+2000\log\threshold_0+420\), we have
\(t_C+10\log n+16\log\threshold_0\leq s+2250\log\threshold_0+5\log n+420\). No agent holds
an \id*\ larger than \(I\) during \([t_I,\,t_C+10\log n+16\log\threshold_0]\). Indeed, by
Step~2, every \id*\ held then was generated after \(s\). Those generated before \(t_C\) have
estimates below \(e_C\leq e_I\), by Step~3, so they are smaller than
\(I\geq\idlow(\threshold_0,e_I)\) (\cref{lem:id-ranges}). Those generated during
\([t_C,\,t_C+5\log n]\) are at most \(I\), and none is generated later during this
interval. Also, no holder of \(I\) generates during this interval: by
\cref{lem:estr-holders}, a holder does not generate while its \(\estlag\leq e_I\), and by
Step~3, no agent with \(\estlag>e_C\) generates during this interval; since
\(e_C\leq e_I\), this covers every holder. So, by \cref{lem:id-spreads}, with
\(h=52\log\threshold_0\) and \(b=62\log\threshold_0+24\geq62\log n+24\), every agent holds
\(I\) with strength above \(52\log\threshold_0\) at time \(t_I+5\log n\).

\emph{Step 5: \(I\) stays, every match counter saturates, and every agent passes the
check.} Consider the \(16\log\threshold_0\) parallel time after \(t_I+5\log n\); it ends by
\(t_C+10\log n+16\log\threshold_0\), since \(t_I\leq t_C+5\log n\). During it, every agent
holds \(I\), and by Step~4 no agent loses \(I\) to a larger \id*\ or generates. By
\cref{lem:ids-stay}, every agent keeps \(I\) with positive strength, and by
\cref{lem:matches}, every agent has \(\matches=15\log\threshold_0\) when it ends. An
agent's counter and \id*\ at that moment are those it had after its last interaction
before it, and in that interaction \(\AdjustEstR\) runs after the counter is updated.
This interaction is at or after \(t_I\), since the agent holds \(I\), so its \(\estr\) then
is at most \(M(s)\leq e_C\leq e_I\), since \(M\) never increases (\cref{lem:estr-lag}).
So \(I\geq\idlow(\threshold_0,e_I)\geq\idlow(\threshold_0,\estr)\), the check in
\(\AdjustEstR\) passes, and the agent ends the interaction with
\(\estr\leq\threshold_0^{64}<n^{128}\). So the end of this interval, which is at most
\(t_C+10\log n+16\log\threshold_0\), is a reset.

\emph{The total time.} Steps~3--5 take at most
\(t_C-s+10\log n+16\log\threshold_0\leq2016\log\threshold_0+10\log n+420\), and
the interval of \cref{lem:estr-quiet} in Step~3 ends later, at
\(s+2250\log\threshold_0+5\log n+420\); the interval of \cref{lem:estr-quiet} in Step~1 ends
no later, since it has the same length and begins earlier. Before Step~3 come the first
\(224\log n+48\), Step~1 (\(2000\log\threshold_0+420\)), the gap of \(5\log n\), and Step~2
(\(228\log\threshold_0+14\log n+48\)). So, using \(\threshold_0<n^{2}\), the interval of
\cref{lem:estr-quiet} in Step~3 ends by
\[
4478\log\threshold_0+248\log n+936<9204\log n+936<10^4\log n
\]
for all sufficiently large \(n\), and in particular the reset comes before \(10^4\log n\).

\emph{The failure probability.} During the first \(10^4\log n\) parallel time, there are
\(10^4n\log n\) interactions, so at most \(2\cdot10^4n\log n\) generations. The steps
apply lemmas from times that depend on the execution, so we apply each of them from
every such time during the first \(10^4\log n\) parallel time:
\cref{lem:maxstrength-doesnt-fade,lem:id-spreads} from every generation, and
\cref{lem:estr-cleanup,lem:ids-stay,lem:matches} from \(5\log n\) after every generation.
\Cref{lem:estr-quiet} is applied after \(224\log n+48\) parallel time, when Step~1 begins, and from
the end of Step~2, which is \(228\log\threshold_0+19\log n+48\) after a generation. Its proof uses only
\cref{lem:estr-lag}, \cref{lem:estr-dominant} from its start, and
\cref{lem:maxstrength-doesnt-fade} at the generations during its interval, so for it we
apply \cref{lem:estr-dominant} after \(224\log n+48\) parallel time and from
\(228\log\threshold_0+19\log n+48\) after every generation. (The proofs of these lemmas bound the probability that their hypotheses
hold but their conclusions fail, so this is well defined.) The failure probabilities are
as follows:
\begin{itemize}
    \item \cref{lem:estr-floor,lem:estr-lag} fail with probability at most \(2/n^2+2/n^3\).
    \item \cref{lem:estr-dominant,lem:estr-cleanup} fail with probability at most
    \(4/n^3\) and \(2/n^{12}\) per time from which they are applied, so at most
    \(9\cdot10^4\log n/n^2\) in total.
    \item \cref{lem:maxstrength-doesnt-fade,lem:id-spreads} fail with probability at most
    \(2/n^{5/2}\) and \(1/n^{5/2}\) per generation, so at most \(6\cdot10^4\log n/n^{3/2}\)
    in total.
    \item \cref{lem:ids-stay,lem:matches} fail with probability at most \(2/n^3\) each per
    generation, so at most \(8\cdot10^4\log n/n^2\) in total.
\end{itemize}
In total, the failure probability is at most \(10^5\log n/n^{3/2}\leq n^{-4/3}\) for all
sufficiently large \(n\). Hence, with probability at least \(1-n^{-4/3}\), some time in
the first \(10^4\log n\) parallel time is a reset, at which every agent has \(\estr<n^{128}\).
\end{proof}

We now assemble the whole \(\log\estr\) layer's guarantee out of these lemmas. By
\cref{lem:estr-floor}, within \(O(\log n)\) time, every agent's \(\estr\) is at least \(n\),
and it stays so for the holding time. Then, by \cref{lem:estr-shrinks}, every agent's
\(\estr\) drops below \(n^{128}\), and by \cref{lem:estr-holds-below}, it stays below
\(n^{128}\) for the holding time.
\begin{lemma}\label{lem:estr-bounds}
For all sufficiently large \(n\), with probability at least \(1-2n^{-4/3}\), within
\(O(\log n)\) parallel time all agents have \(n\leq\estr<n^{128}\), and this
holds for the subsequent \(n^{10}\) parallel time.
\end{lemma}

\begin{proof}
By \cref{lem:estr-floor}, with probability at least \(1-2/n^2\), every agent has
\(\estr\geq n\) throughout \([224\log n+48,\,2n^{10}]\).

By \cref{lem:estr-shrinks}, applied after \(224\log n+48\) parallel time, with probability at least
\(1-n^{-4/3}\), there is a time \(t_0\leq224\log n+48+10^4\log n\) at which every agent has
\(\estr<n^{128}\).

By \cref{lem:estr-holds-below}, applied from time \(t_0\), at which \(M<n^{128}\), with
probability at least \(1-1/n^3\), every agent has \(\estr\leq\max(M,n^{64})<n^{128}\)
throughout \([t_0,\,t_0+n^{10}]\).

Since \([t_0,\,t_0+n^{10}]\subseteq[224\log n+48,\,2n^{10}]\), every agent has
\(n\leq\estr<n^{128}\) throughout \([t_0,\,t_0+n^{10}]\), and \(t_0=O(\log n)\). The total
failure probability is at most \(2/n^2+n^{-4/3}+1/n^3\leq2n^{-4/3}\) for all
sufficiently large \(n\).
\end{proof}

\section{Leader Election}
\label{sec:leader-election}

The exact-counting layer (\cref{sec:layer-exact,subsec:exact-analysis}) needs a
single leader. We elect one with \cref{protocol:leader-election}, described
informally in \cref{sec:layer-leader}, which keeps its own fields and shares no
variables with the other layers. Its only input is each agent's own raw
estimate \(\estr\) (\cref{sec:layer-estr,app:estr}).

The protocol of Sudo et al.~\cite{Sudo2021TimeoptimalLL} uses only
\(O(\log\log n)\) bits, but it assumes that every agent holds the same fixed
estimate of \(\log n\), and it guarantees convergence only in expectation, so it doesn't quite fit the constraints of our protocols. Our
agents already use \(\Theta(\log n)\) bits, so we can afford random IDs of
\(\Theta(\log n)\) bits. This gives a protocol that converges in \(O(\log n)\)
time WHP, and that tolerates agents whose estimates differ
and fluctuate within an interval. %

The leader election algorithm uses a structure similar to the \(\log\estr\) layer
(\cref{app:estr}): random IDs that spread as decaying signals (as in \(\UpdateIDs\),
\cref{protocol:update-ids}), and a $\leaderPatience$ signal that decides when new
IDs are generated (as in \(\UpdatePatience\), \cref{protocol:update-patience}).

\renewcommand{\thealgorithm}{2}
\begin{algorithm}[H]
    \caption{$\LeaderElection(\au,\av)$}
    \label{protocol:leader-election}
    \begin{algorithmic}[100]
        \LeftComment{Described in \cref{sec:leader-election}.}
        \State{$\call{update-leader-signals}{\UpdateLeaderSignals}(\au,\av)$}
        \For{$\aw \in \{\au,\av\}$}
        \State{$\call{promote-and-demote}{\PromoteAndDemote}(\aw)$}
        \State{$\call{generate-leader-id}{\AttemptGenerateLeaderID}(\aw)$}
        \EndFor
    \end{algorithmic}
\end{algorithm}

Every agent is either a \emph{leader} or a \emph{follower} (non-leader). The agents' $\leaderid$ values spread via a decaying epidemic (\cref{protocol:update-leader-signals}), similar to the IDs of \(\UpdateIDs\) (\cref{protocol:update-ids}). $\leaderPatience$ spreads similarly to the patience $\maxstrength*$ of \(\UpdatePatience\) (\cref{protocol:update-patience}, described under \hyperref[par:controlling-id-generation]{Controlling ID generation} in \cref{sec:layer-estr}), by taking the maximum and fading by one on every interaction, regardless of which agent has a higher $\leaderid$ value. Only leaders generate IDs and a leader that sees an ID other than its own steps down, as this implies the existence of another leader.

To correct for vestigial $\leaderStrength$ or $\leaderPatience$, caused from a previous overestimate in $\estr$ (alternatively, caused by the loosely-stabilizing adversary), agents discard a strength or patience value that is more than \(64\) times the value it would initialize them based on its current $\estr$, before using it. Once $\estr$ has converged, WHP, it never discards a genuine value: every agent then has \(n\leq\estr<n^{128}\) (\cref{lem:estr-bounds}), and \(\log\estr\) is a power of two, so the values of \(\log\estr\) at any two agents differ by a factor of at most \(64\). For the same reason, agents discard a $\leaderid$ above \(\estr^{320}\), the largest ID that an agent with estimate \(\estr^{64}\) could generate, and a leader discards its own $\myleaderid$ above this bound. Followers, which do not use $\myleaderid$, keep it at \(-1\) (\cref{par:discard}).
\renewcommand{\thealgorithm}{2.1}
\begin{algorithm}[H]
    \caption{$\UpdateLeaderSignals(\au,\av)$}
    \label{protocol:update-leader-signals}
    \begin{algorithmic}[100]
        \LeftComment{Described in \cref{sec:leader-election}.}
        \LeftComment{Before the values are used, discard values more than $64$ times what the
        agent's own estimate assigns, and IDs larger than an agent with estimate
        $\aw.\estr^{64}$ could generate (\cref{par:discard}).}
        \For{$\aw \in \{\au,\av\}$}
        \If{$\aw.\leaderStrength > 64\cdot300\log\aw.\estr$ \textbf{or} $\aw.\leaderid>\aw.\estr^{320}$}
        \State{$\aw.\leaderStrength \gets 0$}
        \State{$\aw.\leaderid \gets -1$}
        \EndIf
        \If{$\aw.\leaderPatience > 64\cdot200000\log\aw.\estr$}
        \State{$\aw.\leaderPatience \gets 0$}
        \EndIf
        \EndFor

        \LeftComment{Propagate the highest leader ID, as \(\UpdateIDs\) does but with no minimum
        strength.}
        \If{$\au.\leaderid < \av.\leaderid$}
        \State{$\au.\leaderid \gets \av.\leaderid$}
        \State{$\au.\leaderStrength \gets \av.\leaderStrength$}
        \ElsIf{$\av.\leaderid < \au.\leaderid$}
        \State{$\av.\leaderid \gets \au.\leaderid$}
        \State{$\av.\leaderStrength \gets \au.\leaderStrength$}
        \Else
        \State{$\au.\leaderStrength,\av.\leaderStrength \gets \max(\au.\leaderStrength,\av.\leaderStrength)$}
        \EndIf

        \LeftComment{Propagate the larger patience, regardless of which leader ID is higher.}
        \State{$\au.\leaderPatience,\av.\leaderPatience \gets \max(\au.\leaderPatience,\av.\leaderPatience)$}

        \LeftComment{Fade both signals.}
        \For{$\aw \in \{\au,\av\}$}
        \State{$\aw.\leaderStrength \gets \max\{0,\aw.\leaderStrength-1\}$}
        \State{$\aw.\leaderPatience \gets \max\{0,\aw.\leaderPatience-1\}$}
        \If{$\aw.\leaderStrength = 0$}
        \State{$\aw.\leaderid \gets -1$}
        \EndIf
        \EndFor
    \end{algorithmic}
\end{algorithm}

To correct a leaderless configuration, followers can be promoted if there is no evidence of a leader. Specifically, a follower counts, via \(\quietTimer\), how many interactions in a row it has had $\leaderPatience==0$. If $\quietTimer$ reaches its maximum, the follower concludes that there is no leader and becomes one. Because the newly-elected leader's $\leaderPatience$ is \(0\), it generates an ID immediately after (\cref{protocol:generate-leader-id} below).

\renewcommand{\thealgorithm}{2.2}
\begin{algorithm}[H]
    \caption{$\PromoteAndDemote(\aw)$}
    \label{protocol:promote-and-demote}
    \begin{algorithmic}[100]
        \LeftComment{Described in \cref{sec:leader-election}.}
        \LeftComment{Before using $\myleaderid$, discard an ID larger than an agent with estimate
        $\aw.\estr^{64}$ could generate (\cref{par:discard}).}
        \If{$\aw.\myleaderid>\aw.\estr^{320}$}
        \State{$\aw.\myleaderid \gets -1$}
        \EndIf

        \LeftComment{A follower that has gone $2000\log\aw.\estr$ interactions in a row without patience
        becomes a leader.}
        \If{$\aw.\leader = 0$ \textbf{and} $\aw.\leaderPatience = 0$}
        \State{$\aw.\quietTimer \gets \aw.\quietTimer+1$}
        \Else
        \State{$\aw.\quietTimer \gets 0$}
        \EndIf
        \If{$\aw.\leader = 0$ \textbf{and} $\aw.\quietTimer \geq 2000\log\aw.\estr$}
        \State{$\aw.\leader \gets 1$}
        \State{$\aw.\myleaderid \gets -1$}
        \State{$\aw.\quietTimer \gets 0$}
        \EndIf

        \LeftComment{A leader that holds an ID other than its own steps down.}
        \If{$\aw.\leader = 1$ \textbf{and} $\aw.\leaderid \neq -1$ \textbf{and} $\aw.\leaderid \neq \aw.\myleaderid$}
        \State{$\aw.\leader \gets 0$}
        \State{$\aw.\myleaderid \gets -1$}
        \EndIf

        \LeftComment{Only leaders use $\myleaderid$.}
        \If{$\aw.\leader = 0$}
        \State{$\aw.\myleaderid \gets -1$}
        \EndIf
    \end{algorithmic}
\end{algorithm}

A leader whose $\leaderPatience$ has dropped to 0 generates a new random ID. WHP, at this point, once the old signals have faded, all agents will have an empty $\leaderid$. When a leader generates such an ID, it stores the ID in both \(\myleaderid\) and \(\leaderid\), and gives the ID and its own $\leaderPatience$ their full strengths, corresponding to the agent's $\estr$.
\renewcommand{\thealgorithm}{2.3}
\begin{algorithm}[H]
    \caption{$\AttemptGenerateLeaderID(\aw)$}
    \label{protocol:generate-leader-id}
    \begin{algorithmic}[100]
        \LeftComment{Described in \cref{sec:leader-election}.}
        \LeftComment{Generate a new ID only if $\aw$ is a leader whose patience has run out.}
        \If{$\aw.\leader = 1$ \textbf{and} $\aw.\leaderPatience = 0$}
        \State{$\aw.\myleaderid \gets$ uniformly random integer in $\{1,\ldots,(\aw.\estr)^5\}$}
        \State{$\aw.\leaderid \gets \aw.\myleaderid$}
        \State{$\aw.\leaderStrength \gets 300\log\aw.\estr$}
        \State{$\aw.\leaderPatience \gets 200000\log\aw.\estr$}
        \EndIf
    \end{algorithmic}
\end{algorithm}

\begin{table}[H]
\centering
\caption{Leader-election variables.}
\label{tab:definitions-leader-election}
\begin{tabular}{p{0.22\linewidth} p{0.70\linewidth}}
\hline
\textbf{Variable / term} & \textbf{Meaning} \\
\hline
\(\leader\) &
Output: \(1\) if the agent is a leader. The exact-counting layer
(\cref{protocol:exact-counting}) reads only this bit. \\

\(\myleaderid\) &
The ID that the agent generated most recently, if it is a leader; otherwise
\(-1\). \\

\(\leaderid\) &
The largest leader ID the agent holds, or \(-1\). \\

\(\leaderStrength\) &
Remaining strength of \(\leaderid\); the ID is forgotten when this reaches
\(0\). \\

\(\leaderPatience\) &
Remaining patience. A leader generates a new ID when its patience is \(0\). \\

\(\quietTimer\) &
Number of consecutive interactions in which a follower has had no patience. \\
\hline
\end{tabular}
\end{table}

\subsection{Main lemmas}
\label{sec:le-main}
The two main lemmas say that once every estimate is in range, a single leader is
elected within \(O(\log n)\) parallel time (\cref{lem:le-elected}), and that it remains
the only leader for as long as the estimates stay in range (\cref{lem:le-holds});
\cref{lem:sufficient-leader-election} combines them. Their proofs use the lemmas of
\cref{app:support-le}. As there, we consider a period of at most \(2n^{10}\) parallel time
during which every agent has \(n\leq\estr<n^{128}\);
\cref{lem:le-elected,lem:le-holds} state the part of it that they need in their
hypotheses. In both, we assume that the conclusion of \cref{lem:le-cleanup} holds
throughout: every positive strength and patience comes from a generation during the
period.

To elect a leader, we wait for a generation after which every ID fades
(\cref{lem:le-generates,lem:le-clears}). The next generation then happens when no ID
is held, and the largest ID generated around that time reaches every agent
(\cref{lem:le-spreads}). Every other leader steps down when it receives this ID, since
the ID differs from its own (\cref{lem:le-distinct}).

\begin{lemma}\label{lem:le-elected}
If every agent has \(n\leq\estr<n^{128}\) during the next \(2.3\cdot10^8\log n\) parallel
time, then, with probability at least \(1-1/n^2\), within this time, some agent \(\aw\) is
the only leader, no agent holds an ID other than
\(\aw.\myleaderid\), and every agent has patience at least \(162500\log n\).
\end{lemma}

The last condition says that the patience from the leader's generation is still
large; in \cref{lem:le-holds}, it ensures that no ID is generated until every ID held
at that time has faded.

\begin{proof}
\emph{A clean start.} By \cref{lem:le-generates}, within \(1.1\cdot10^8\log n\) parallel
time, some agent generates an ID. By \cref{lem:le-clears}, within another
\(80000\log n\) parallel time, no agent holds an ID. By \cref{lem:le-generates}, applied
from then, within another \(1.1\cdot10^8\log n\) parallel time, some agent generates an
ID; since an ID appears only when it is generated, no agent holds an ID just before the
first such generation. We call this generation the clean start.

\emph{The largest ID spreads.} By \cref{lem:le-spreads}, applied from the clean start, the
largest ID \(x\) generated during the next \(20\log n\) parallel time is the largest ID held
during the next \(40\log n\), and every agent holds \(x\) \(20\log n\) parallel time after it is
generated. Let \(\aw\) be the agent that generates \(x\).

\emph{\(\aw\) is the only leader \(20\log n\) after generating \(x\).} By
\cref{lem:interaction-concentration-scaled}, \(\aw\) has fewer than \(80\log n\)
interactions during these \(20\log n\) parallel time. After generating \(x\), \(\aw\) has
patience at least \(200000\log n\), so it does not generate again during this time. The
strength of \(x\) at \(\aw\) starts at \(300\log\aw.\estr\geq300\log n\) and decreases by at
most one per interaction of \(\aw\), so it stays positive; since no larger ID is held,
\(\aw\) holds \(x\) throughout. So \(\aw\) does not step down, and at the end of this time
it is a leader with \(\myleaderid=x\). Every other leader at that moment also has
\(\myleaderid=x\): it holds \(x\), and in its last interaction, it does not generate an ID
(it would then hold the new ID, which differs from \(x\) by \cref{lem:le-distinct}), so it
already holds \(x\) in \(\PromoteAndDemote\), and it would step down if \(x\) were not its
\(\myleaderid\). An agent's \(\myleaderid\) is \(-1\), its value at the clean start, or an
ID that the agent generates, so, by \cref{lem:le-distinct}, only \(\aw\) has
\(\myleaderid=x\). Hence, at that moment, \(\aw\) is the only leader, and every agent holds
\(\aw.\myleaderid\).

\emph{Patience.} By \cref{lem:signal-spreads-strong}, applied from the clean start, every
agent has patience more than \(199000\log n\) after \(20\log n\) parallel time; and by
\cref{lem:interaction-concentration-scaled}, every agent has fewer than \(80\log n\)
interactions during the next \(20\log n\) parallel time, which contain the moment above.
So every agent has patience at least \(162500\log n\) at that moment. It comes within
\(1.1\cdot10^8\log n+80000\log n+1.1\cdot10^8\log n+40\log n\leq2.3\cdot10^8\log n\) parallel
time.

Since the time at which \(x\) is generated depends on the execution, we apply
\cref{lem:interaction-concentration-scaled} from the first generation of each agent during
the \(20\log n\) after the clean start; we apply \cref{lem:le-distinct} to the \(40\log n\)
after the clean start. The failure probabilities of \cref{lem:le-generates} (twice),
\cref{lem:le-clears}, \cref{lem:le-spreads}, \cref{lem:interaction-concentration-scaled},
\cref{lem:signal-spreads-strong}, and \cref{lem:le-distinct} add up to at most
\(10/n^{12}+4/n^{12}+1/(2n^2)+(2n+2)/n^{12}+1/n^{12}+9600\log^2n/n^3\leq1/n^2\).
\end{proof}

Once \(\aw\) is the only leader and no other ID is held, only \(\aw\) generates IDs.
Each of its IDs fades before it generates the next one: an ID fades within
\(80000\log n\) parallel time (\cref{lem:le-clears}), while \(\aw\) needs more
interactions than it has in this time to use up the patience of its generation. So \(\aw\) never holds an ID other than its own, and it
does not step down. Since \(\aw\) is always a leader, no follower becomes one
(\cref{lem:le-no-promotion}).

\begin{lemma}\label{lem:le-holds}
Suppose that every agent has \(n\leq\estr<n^{128}\) throughout an interval of at most
\(2n^{10}\) parallel time, and that initially some agent \(\aw\) is the only leader, no
agent holds an ID other than \(\aw.\myleaderid\), and every agent has patience at least
\(162500\log n\). Then, with probability at least \(1-1/n^2\), \(\aw\) remains the only
leader throughout the interval.
\end{lemma}

\begin{proof}
\emph{Events.} We use the conclusion of \cref{lem:le-no-promotion};
\cref{lem:interaction-concentration-scaled} with \(d=80000\) for the first
\(80000\log n\) parallel time; \cref{lem:signals-fade-out}, applied from the start to
strength, with \(b=c(n)=38400\log n\); and, for
each of the first \(n^{10}/(40000\log n)+1\) generations after the first
\(80000\log n\) parallel time, \cref{lem:le-clears} and
\cref{lem:interaction-concentration-scaled} with \(d=80000\) for the \(80000\log n\)
parallel time after it. These fail with probability at most
\(1/(2n^2)+3/n^{12}+6(n^{10}/(40000\log n)+1)/n^{12}\leq1/n^2\).

\emph{The first \(80000\log n\) parallel time.} Every agent has fewer than
\(162500\log n\) interactions during this time, so, by its patience, it neither
generates an ID nor becomes a leader. So \(\aw.\myleaderid\) is the only ID held,
\(\aw\) does not step down, and \(\aw\) remains the only leader. Since no ID is
generated, strength has no new instances, so, by \cref{lem:signals-fade-out}, no agent
holds an ID from \(76814\log n\) until \(80000\log n\) parallel time.

\emph{Afterward.} Let \(\tau\) be the first time at which \(\aw\) is not the only leader,
if there is one; so \(\tau\) comes after the first \(80000\log n\) parallel time. Before
\(\tau\), only \(\aw\) generates IDs. Let \(g_1<g_2<\cdots\) be the times after the first
\(80000\log n\) parallel time at which IDs are generated, and let \(x_k\) be the ID
generated at time \(g_k\). We show by induction that, for every \(k\) with \(g_k<\tau\),
no agent holds an ID just before time \(g_k\). For \(k=1\), this holds, since no agent
holds an ID after \(80000\log n\) parallel time, and no ID is generated before \(g_1\).
If it holds for \(k\), and \(g_{k+1}<\tau\), then \(\aw\) generates the IDs at times
\(g_k\) and \(g_{k+1}\). After generating \(x_k\), \(\aw\) has patience at least
\(200000\log n\) and fewer than \(162500\log n\) interactions during the next
\(80000\log n\) parallel time, so \(g_{k+1}>g_k+80000\log n\). By \cref{lem:le-clears},
\(x_k\) has faded by then: no agent holds an ID at time \(g_k+80000\log n\), so no agent
holds an ID just before time \(g_{k+1}\).

So, before \(\tau\), the only ID held during \([g_k,g_{k+1})\) is \(x_k\), which is
\(\aw.\myleaderid\), and no ID is held between the first \(80000\log n\) parallel time and
\(g_1\). Hence \(\aw\) never holds an ID other than its own before \(\tau\), nor in the
interaction at \(\tau\), since an ID generated in that interaction by the other agent
comes after \(\UpdateLeaderSignals\). So \(\aw\) does not step down at time \(\tau\), and
some follower becomes a leader at time \(\tau\). This follower has positive patience
initially, and \(\aw\) is a leader from the start until \(\tau\), which contradicts
\cref{lem:le-no-promotion}. So \(\tau\) does not exist, and \(\aw\) remains the only
leader throughout the interval.

Finally, since \(g_{k+1}>g_k+80000\log n\), there are at most \(n^{10}/(40000\log n)+1\)
generations in the interval after its first \(80000\log n\) parallel time, so the events
above cover all of them.
\end{proof}

\begin{theorem}\label{lem:sufficient-leader-election}
If every agent has \(n\leq\estr<n^{128}\) throughout an interval of at most \(2n^{10}\) parallel time, then, with probability at least \(1-3/n^2\),
some agent is the only leader from \(O(\log n)\) parallel time after the start of
the interval until its end.
\end{theorem}

\begin{proof}
If the interval is shorter than \(3.6\cdot10^9\log n\) parallel time, there is nothing to show.
By \cref{lem:le-cleanup}, its conclusion holds after \(3.3\cdot10^9\log n\) parallel
time. By \cref{lem:le-elected}, applied from then, within another
\(2.3\cdot10^8\log n\) parallel time, some agent \(\aw\) is the only leader, no agent holds
an ID other than \(\aw.\myleaderid\), and every agent has patience at least
\(162500\log n\). So, by \cref{lem:le-holds}, applied to the rest of the interval, \(\aw\) is
the only leader from then until the end of the interval. This happens within
\((3.3\cdot10^9+2.3\cdot10^8)\log n\leq3.6\cdot10^9\log n\) parallel time, and the
failure probability is at most \(2/n^{12}+1/n^2+1/n^2\leq3/n^2\).
\end{proof}

\section{Exact Counting}\label{subsec:exact-analysis}

We adapt the token-averaging technique of Alistarh, Gelashvili, and
Vojnovi\'c~\cite{alistarh2015majority}, as used in the exact size counting protocol
of Doty, Eftekhari, Michail, Spirakis, and Theofilatos~\cite{doty2018exact}, to our
loosely-stabilizing setting. Their
algorithm needs a leader and a rough estimate of the population size, the former of which comes from the leader election of \cref{sec:leader-election}, and the latter of which is the leader's own raw estimate \(\estr\). It works by having the
leader distribute a large, known total number of tokens \(M\) (chosen as a
function of \(\estr\)), which agents then repeatedly average
with their interaction partners; once every agent's token count is close to
\(M/n\), each agent recovers the exact population size \(n\) by rounding \(M\)
divided by its own token count. The leader coordinates this process by
alternating between two decaying signals, \(\calc\) and \(\setsig\), spaced apart in
time so that agents never mix instructions from two different rounds.

\begin{table}[ht]
\centering
\caption{Exact-counting variables and signals.}
\label{tab:definitions-exact}
\begin{tabular}{p{0.22\linewidth} p{0.70\linewidth}}
\hline
\textbf{Variable / term} & \textbf{Meaning} \\
\hline

\(M\) &
Total token mass used in averaging: \(M=3\cdot\estr^{9}\), computed from the
leader's estimate when it sends a \(\calc\) signal.
\\

\(\tokens\) &
Agent's token count. During averaging, token counts approach \(M/n\), allowing
agents to recover \(n\). \\

\(\phase\) &
\(\calc\) while the agent takes part in token averaging, and \(\setsig\)
otherwise. The leader's phase decides which signal it sends next. \\

\(\signal.\type\) &
Type of exact-counting signal: \(\none\), \(\calc\), or \(\setsig\). \\

\(\signal.M\) &
The value of \(M\) carried by an exact-counting signal. \\

\(\exactstrength\) &
Remaining strength of an exact-counting signal; signals die when this reaches
\(0\). \\

\(\leader\) &
Leader bit maintained by \(\LeaderElection\) (\cref{sec:leader-election}). Only an agent
with \(\leader=1\) runs \(\ExactCountingLeader\). \\

\(\exacttimer\) &
Clock used by the leader to control when signals are sent. Non-leaders keep
\(\exacttimer=1186\log\estr+429\), so a newly elected leader starts with a full
timer. \\

\(\exact\) &
The computed population size. The goal is for every agent to hold \(\exact=n\); the
agent's output \(\out\) equals \(\exact\) unless some other field is abnormally large
(\cref{sec:space-ours}). \\

\hline
\end{tabular}
\end{table}

\renewcommand{\thealgorithm}{3}
\begin{algorithm}[H]
    \caption{$\ExactCounting(\au,\av)$}
    \label{protocol:exact-counting}
    \begin{algorithmic}[100]
        \LeftComment{Described in \cref{sec:layer-exact}.}
        \LeftComment{$\aw.\leader$ is the leader bit maintained by $\call{leader-election}{\LeaderElection}$.}
        \For{$\aw\in\{\au,\av\}$}
        \If{$\aw.\leader=1$}
        \State{$\call{exact-counting-leader}{\ExactCountingLeader}(\aw)$}
        \Else
        \LeftComment{Non-leaders hold a full timer, so a newly elected leader first waits for leftover signals to fade.}
        \State{$\aw.\exacttimer\gets 1186\log \aw.\estr+429$}
        \EndIf
        \EndFor
        \State{$\call{spread-signals}{\SpreadSignals}(\au,\av)$}
        \State{$\call{manage-tokens}{\ManageTokens}(\au,\av)$}
    \end{algorithmic}
\end{algorithm}

By the leader election of \cref{sec:leader-election} (summarized in \cref{lem:sufficient-leader-election}), WHP the population soon contains a single stable leader, and at no point during the holding time are there two leaders at the same time.

When such a leader exists, it sends signals to the population, synchronizing the agents. Additionally, it generates the tokens that are used for the averaging protocol.

The leader alternates between two phases, \(\calc\) and \(\setsig\), and uses its
own \(\phase\) field to decide which signal to send next. When its \exacttimer\
reaches \(0\), a leader in the \(\calc\) phase sends a \(\setsig\) signal, and a leader
in the \(\setsig\) phase sends a \(\calc\) signal, together with \(M\) tokens for
itself. The leader applies its own signal in \(\ManageTokens\) during the same
interaction, like any other agent, so its phase switches with every signal it
sends. After a \(\calc\) signal, the leader waits \(3578\log\estr+9\) of its
interactions, long enough for the tokens to become evenly distributed; after a
\(\setsig\) signal, it waits \(1186\log\estr+429\) of its interactions, long enough for
the \(\setsig\) signal to reach everyone and fade out. Both values are computed
from the leader's own estimate at the moment it sends the signal. Every
non-leader keeps its \exacttimer\ at \(1186\log\estr+429\), so a newly elected
leader first waits for signals left over from before it took over to fade out.
As in the other layers (\cref{par:discard}), an agent discards, before using them, an
\(\exactstrength\) above \(64(242\log\estr+90)\) and a \(\tokens\), \(\M\), or
\(\signal.\sigM\) above \(3\cdot2^{576\log\estr}\), the largest token mass that a
leader with estimate \(\estr^{64}\) could send, and a leader discards an
\exacttimer\ above \(64(3578\log\estr+9)\). Once \(\estr\) has converged, no
agent discards a value assigned after that.

\renewcommand{\thealgorithm}{3.1}
\begin{algorithm}[H]
    \caption{$\ExactCountingLeader(\aw)$}
    \label{protocol:exact-counting-leader}
    \begin{algorithmic}[100]
        \LeftComment{Described under \hyperref[par:leader-behavior]{Leader behavior} in \cref{sec:layer-exact}.}
        \LeftComment{The leader counts down, then sends the signal that starts the other phase:
        a $\setsig$ signal if it is in the $\calc$ phase, and a $\calc$ signal otherwise.
        It applies its own signal in $\ManageTokens$, so its phase switches.
        A timer more than $64$ times what the leader's estimate assigns is discarded before it is
        used (\cref{par:discard}).}
        \If{$\aw.\exacttimer>64(3578\log\aw.\estr+9)$}
        \State{$\aw.\exacttimer\gets0$}
        \EndIf
        \State{$\aw.\exacttimer \gets \max\{0,\aw.\exacttimer-1\}$}
        \If{$\aw.\exacttimer=0$}
        \If{$\aw.\phase=\calc$}
        \State{$\call{send-sig}{\SendSig}(\aw,\setsig,-1,242\log \aw.\estr+90)$}
        \State{$\aw.\exacttimer\gets 1186\log \aw.\estr+429$}
        \Else
        \State{$M\gets 3\cdot 2^{9\log \aw.\estr}$}
        \State{$\call{send-sig}{\SendSig}(\aw,\calc,M,242\log \aw.\estr+90)$}
        \State{$\aw.\tokens\gets M$}
        \State{$\aw.\exacttimer\gets 3578\log \aw.\estr+9$}
        \EndIf
        \EndIf
    \end{algorithmic}
\end{algorithm}

There are two types of signals that agents spread, \(\calc\) and \(\setsig\). Unlike many other decaying epidemics, neither type takes precedence over the other; only the empty signal \(\none\) is overridden by both. If two agents have different non-empty signals, both agents immediately set their signal to \(\none\) and their strength to zero. WHP, this does not happen once there is a single stable leader and all old signals have faded out. If both agents have the same signal, both take on the maximum \(\exactstrength\) between them, and then decrement it by one, down to zero. If an agent's \(\exactstrength\) goes to zero, its signal is set to \(\none\).
Each signal carries a value \(\signal.\sigM\): the token total \(M\) for a \(\calc\)
signal, and \(-1\) for a \(\setsig\) signal (\cref{protocol:exact-counting-leader}), which
no agent reads. An agent that copies its partner's signal
copies both its type and this value, so every agent that receives a \(\calc\)
signal learns the total \(M\) that the leader generated.
\renewcommand{\thealgorithm}{3.2}
\begin{algorithm}[H]
    \caption{$\SpreadSignals(\au,\av)$}
    \label{protocol:spread-signals}
    \begin{algorithmic}[100]
        \LeftComment{Described under \hyperref[par:general-agent-behavior]{General agent behavior} in \cref{sec:layer-exact}.}
        \LeftComment{Before the signal is used, discard a strength more than $64$ times what the
        agent's own estimate assigns, and a token total larger than a leader with estimate
        $\aw.\estr^{64}$ could send (\cref{par:discard}).}
        \For{$\aw\in\{\au,\av\}$}
        \If{$\aw.\exactstrength>64(242\log\aw.\estr+90)$}
        \State{$\aw.\exactstrength\gets0$}
        \State{$\aw.\signal.\type\gets\none$}
        \EndIf
        \If{$\aw.\signal.\sigM>3\cdot2^{576\log\aw.\estr}$}
        \State{$\aw.\signal.\sigM\gets0$}
        \EndIf
        \EndFor

        \LeftComment{Cancel conflicting exact-counting signals.}
        \If{$\au.\signal.\type\neq\none$ \textbf{and} $\av.\signal.\type\neq\none$ \textbf{and} $\au.\signal.\type\neq\av.\signal.\type$}
        \State{$\au.\signal.\type,\av.\signal.\type\gets\none$}
        \State{$\au.\exactstrength,\av.\exactstrength\gets 0$}
        \EndIf

        \LeftComment{Propagate strongest exact-counting signal. A signal consists of its type and the token total $\signal.\sigM$ it carries ($M$ for $\calc$; $-1$, which is never used, for $\setsig$); both are copied.}
        \If{$\au.\exactstrength < \av.\exactstrength$}
        \State{$\au.\signal.\type \gets \av.\signal.\type$}
        \State{$\au.\signal.\sigM \gets \av.\signal.\sigM$}
        \State{$\au.\exactstrength \gets \av.\exactstrength$}
        \ElsIf{$\av.\exactstrength < \au.\exactstrength$}
        \State{$\av.\signal.\type \gets \au.\signal.\type$}
        \State{$\av.\signal.\sigM \gets \au.\signal.\sigM$}
        \State{$\av.\exactstrength \gets \au.\exactstrength$}
        \Else
        \State{$\au.\exactstrength,\av.\exactstrength\gets \max(\au.\exactstrength,\av.\exactstrength)$}
        \EndIf

        \LeftComment{Fade exact-counting signal.}
        \For{$\aw\in\{\au,\av\}$}
        \State{$\aw.\exactstrength\gets \max\{0,\aw.\exactstrength-1\}$}
        \If{$\aw.\exactstrength=0$}
        \State{$\aw.\signal.\type\gets\none$}
        \EndIf
        \EndFor
    \end{algorithmic}
\end{algorithm}

If an agent has the \(\calc\) signal, it enters the \(\calc\) phase and stores the
value of \(M\) carried by the signal. Whenever two agents in the \(\calc\) phase
with the same \(M\) interact, they evenly share their tokens. If an agent has the
\(\setsig\) signal, it determines \(\exact\) from \(M\) and its number of tokens,
sets its tokens to \(0\), and enters the \(\setsig\) phase, in which tokens are not
shared. By \cref{lem:averaging-works}, this gives \(\exact=n\) once the tokens are
evenly distributed. Since the \(\setsig\) signal leaves every token count at \(0\),
the next \(\calc\) signal starts the averaging with exactly the \(M\) tokens the
leader holds, so no separate signal is needed to clear the tokens.
\renewcommand{\thealgorithm}{3.3}
\begin{algorithm}[H]
    \caption{$\ManageTokens(\au,\av)$}
    \label{protocol:manage-tokens}
    \begin{algorithmic}[100]
        \LeftComment{Described under \hyperref[par:general-agent-behavior]{General agent behavior} in \cref{sec:layer-exact}.}
        \LeftComment{Before they are used, discard token masses larger than a leader with estimate
        $\aw.\estr^{64}$ could send (\cref{par:discard}). The signal's token total
        $\signal.\sigM$ was checked in $\SpreadSignals$, before it could be copied.}
        \For{$\aw\in\{\au,\av\}$}
        \If{$\aw.\tokens>3\cdot2^{576\log\aw.\estr}$}
        \State{$\aw.\tokens\gets0$}
        \EndIf
        \If{$\aw.\M>3\cdot2^{576\log\aw.\estr}$}
        \State{$\aw.\M\gets0$}
        \EndIf
        \EndFor
        \LeftComment{Apply exact-counting signal.}
        \For{$\aw\in\{\au,\av\}$}
        \If{$\aw.\signal.\type=\calc$}
        \State{$\aw.\phase\gets\calc$}
        \State{$\aw.\M\gets \aw.\signal.\sigM$}

        \ElsIf{$\aw.\signal.\type=\setsig$}
        \If{$\aw.\tokens>0$}
        \State{$\aw.\exact\gets \left\lfloor \dfrac{\aw.\M}{\aw.\tokens}+\dfrac12\right\rfloor$}
        \EndIf
        \State{$\aw.\tokens\gets 0$}
        \State{$\aw.\phase\gets\setsig$}
        \EndIf
        \EndFor

        \LeftComment{Balance tokens during calculation.}
        \If{$\au.\phase=\calc$ \textbf{and} $\av.\phase=\calc$ \textbf{and} $\au.\M=\av.\M$}
        \State{$s\gets \au.\tokens+\av.\tokens$}
        \State{$\au.\tokens\gets \lfloor s/2\rfloor$}
        \State{$\av.\tokens\gets \lceil s/2\rceil$}
        \EndIf
    \end{algorithmic}
\end{algorithm}

This protocol shows the precise manner in which the leader sends signals. As described by \cref{protocol:spread-signals}. These signals will generally spread via a decaying epidemic, and are used for the leader to give information and "commands" to all agents, keeping them in sync.
\renewcommand{\thealgorithm}{3.4}
\begin{algorithm}[H]
    \caption{$\SendSig(\aw,\type,M,B)$}
    \label{protocol:send-sig}
    \begin{algorithmic}[100]
        \LeftComment{Described in \cref{sec:layer-exact}.}
        \State{$\aw.\signal.\type\gets \type$}
        \State{$\aw.\signal.\sigM\gets M$}
        \State{$\aw.\exactstrength\gets B$}
    \end{algorithmic}
\end{algorithm}

\subsection{Main lemmas}
\label{sec:exact-main}
The proofs of \cref{lem:full-algorithm-converges,thm:full-algorithm-holds} use
the following two lemmas: once there is a single leader and every estimate is in
range, the layer computes \(n\) (\cref{lem:exact-size-counting}), and from then on
it keeps \(\exact=n\) (\cref{lem:exact-holds}). Their proofs use the lemmas of
\cref{app:support-exact}.

\begin{lemma}\label{lem:exact-size-counting}
Suppose that throughout the first \(n^{10}\) parallel time, a single agent is the
leader and every agent has \(n\leq\estr<n^{128}\). Then, with
probability at least \(1-2/n^2\), at some time within \(O(\log n)\) parallel
time, every agent has \(\exact=n\), \(\signal=\none\), \(\tokens=0\), and
\(\phase=\setsig\).
\end{lemma}

\begin{proof}
By \cref{lem:exact-old-signals}, with probability at least
\(1-2/n^3\), there is a time \(\tau\) at which no agent holds a signal, and the leader's
first signal \(s_1\) after \(\tau\) comes by time \(2.1\cdot10^7\log n\). By
\cref{lem:exact-well-spaced}, applied from \(\tau\) until the end of the first \(n^{10}\) parallel time, with
probability at least \(1-1/n^2\), the leader's signals \(s_1<s_2<\cdots\) alternate, and
every round that does not start at \(s_1\) is well-spaced. So if \(s_1\) is a
\(\setsig\) signal, then \(s_2\) and \(s_3\) form a well-spaced round, and if \(s_1\)
is a \(\calc\) signal, then \(s_3\) and \(s_4\) do. After each signal, the leader's timer is
at most \(3578\cdot128\log n+9\), since \(\log\estr<128\log n\). So, by item~1 of
\cref{lem:leader-timer}, applied with \(\ell=128\log n\), each of \(s_2\), \(s_3\), and
\(s_4\) comes within \(1950\cdot128\log n+5\) of the previous signal, except with probability
\(3/n^{12}\). By \cref{lem:exact-final-cycle}, applied to this round, with probability at
least \(1-5/n^{12}\), within \(498\cdot128\log n+180\) after its \(\setsig\) signal, which is at or
before \(s_4\), every agent has \(\exact=n\), \(\signal=\none\), \(\tokens=0\), and
\(\phase=\setsig\). This happens by time
\(2.1\cdot10^7\log n+3(1950\cdot128\log n+5)+498\cdot128\log n+180\leq2.2\cdot10^7\log n\). A union bound
gives failure probability at most \(2/n^3+1/n^2+8/n^{12}\leq2/n^2\) for all sufficiently
large \(n\).
\end{proof}

Once every agent agrees on \(\exact=n\), the only way this can ever change
is via a \(\setsig\) signal, so it suffices to show that every
\(\setsig\) signal recomputes the same, correct value \(n\). By
\cref{lem:exact-cycle}, this holds for each well-spaced round except
with tiny probability. Since each round takes \(\Omega(\log n)\)
time, fewer than \(n^{10}\) of them (a generous overcount) fit inside the
holding window, and even after a union bound over that many opportunities to
fail, the overall success probability is still high.
\begin{lemma}\label{lem:exact-holds}
Suppose that throughout the first \(n^{10}\) parallel time, a single agent is the
leader and every agent has \(n\leq\estr<n^{128}\), and that initially every agent has
\(\exact=n\), \(\signal=\none\), \(\tokens=0\), and \(\phase=\setsig\). Then, with
probability at least \(1-2/n^2\), every agent keeps
\(\exact=n\) throughout this time.
\end{lemma}

\begin{proof}
By \cref{lem:exact-well-spaced}, with probability at least \(1-1/n^2\), the
leader's signals during \([0,n^{10}]\) alternate between \(\calc\) and \(\setsig\),
and every round during this time is well-spaced, except that the first
condition may fail for a round that starts with the leader's first signal. That
condition holds here too: until the leader's first signal, no signal is
present, so no agent changes its phase, no agent is in the \(\calc\) phase to
balance tokens, and no tokens are added. So every round during
\([0,n^{10}]\) is well-spaced.

The field \(\exact\) changes only when an agent applies a \(\setsig\) signal. At
the start, no signal is present and the leader is in the \(\setsig\) phase;
nothing changes its phase before it sends its next signal, so its first signal
is a \(\calc\) signal. Since its signals alternate, every \(\setsig\) signal it
sends during \((0,n^{10}]\) directly follows a \(\calc\) signal sent during this
time, and the two form a round, which is well-spaced. Every \(\setsig\)
signal applied during \([0,n^{10}]\) is a copy of such a signal, since no signal
is present initially. By \cref{lem:exact-cycle}, for each such round, except
with probability at most \(2/n^{12}\), every agent that applies its \(\setsig\)
signal sets \(\exact\gets n\).

It remains to bound the number \(R\) of such rounds. In a well-spaced round,
\(s_s-s_c>1618\log n+4\), and each round's \(\calc\) signal is sent after the
previous round's \(\setsig\) signal. So consecutive \(\setsig\) signals are more
than \(1618\log n\) parallel time apart, and \(R\leq n^{10}/(1618\log n)+1\). By a
union bound over these rounds, the probability that some agent changes
\(\exact\) away from \(n\) is at most
\[
    \frac{2R}{n^{12}}
    \leq
    \frac{2}{1618\,n^2\log n}+\frac{2}{n^{12}}
    \leq
    \frac{1}{n^2}.
\]
Together with the failure probability of \cref{lem:exact-well-spaced}, with
probability at least \(1-2/n^2\), all agents keep \(\exact=n\) throughout
\([0,n^{10}]\).
\end{proof}

\section{Space complexity analysis}
\label{sec:space}
As in~\cite{doty2022dynamic,kaaser2024dynamic}, the adversary can inflate memory
usage by initializing agents with large values, so space bounds depend on the
initial configuration. \Cref{sec:space-definition} discusses our definition of space complexity and some subtle issues that arise when attempting to formulate such a definition.
\Cref{sec:space-ours} then bounds the space complexity of our protocol.

\subsection{Justification of our definition of space complexity}
\label{sec:space-definition}

Traditionally, space complexity in population protocols is defined as some function of the population size $n$.
However, this does not make sense with the dynamic size counting problem.
Immediately after the adversary removes agents to change the population size from $n_\mathrm{prev}$ to $n_\mathrm{next} \ll n_\mathrm{prev}$,
the agents may still hold values computed for $n_\mathrm{prev}$ (if their estimate was then correct), so
the memory usage could be arbitrarily large compared to $n_\mathrm{next}$.
Stated in terms of the loosely-stabilizing adversary, for any space bound $b(n)$ depending only on $n$, the adversary can always initialize the $n$ agents with more than $b(n)$ bits of memory initially.

To devise a fairer accounting of memory usage,
earlier work~\cite{doty2022dynamic,kaaser2024dynamic} measures space as a function of
\(\smax\), the largest integer stored in the initial configuration.
We point out two
shortcomings of this definition and propose an alternate definition;
our protocol is
optimal under both definitions
(\cref{thm:space-upper-bound}).

\paragraph*{Shortcomings of the previous definition}
As done in ~\cite{doty2022dynamic,kaaser2024dynamic}, suppose that we express memory usage as the sum of two components,
$h(\smax)$ that depends on $\smax$ and $g(n)$ that depends on the population size $n$.
A bound \(O(h(\smax)+g(n))\) lets a protocol keep using \(h(\smax)\) bits forever,
even after it has converged.
One cannot prevent requiring large memory \emph{initially} if the loosely-stabilizing adversary initialized agents with that much memory.
However, after a protocol has converged, it seems reasonable that its
memory usage at that point should depend only on \(n\). \\

Second, \(\smax\) depends on how fields are
encoded, and a more efficient encoding can asymptotically worsen the measured space complexity. %
Due to the loosely-stabilizing nature of the problem, the structure of the input is based on the algorithm. As such, it is possible for space complexity to reward a structure that artificially increases the input size rather than decreasing space needed.
For example, the protocol of Kaaser and Lohmann~\cite{kaaser2024dynamic} uses
\(O(\log\smax+\log\log n)\) bits, and the algorithm contains a function that resets a timer to
\(\tau_1\cdot\max\{\mathtt{max},\mathtt{grv}\}\) for a constant \(\tau_1\), where
\(\mathtt{max}\) estimates \(\log n\)~\cite[Algorithm~1]{kaaser2024dynamic}. If instead of storing
\(\mathtt{max}\) we instead stored the value \(\lceil\log\mathtt{max}\rceil\),
an adversary could set it to \(\smax\), and the timer would be reset to at least
\(\tau_1\cdot2^{\smax}\), so the bound would become \(O(\smax+\log\log n)\). Conversely,
the rest of our protocol never reads its output field \(\out\)
(\cref{sec:space-ours}), yet without it our bound in terms of \(\smax\) would fail: an
agent could start with an ID close to \(\smax\) at each of the \(\Theta(\log\log\smax)\)
thresholds with \(\threshold\leq\smax^{1/64}\), which takes
\(\Omega(\log\smax\log\log\smax)\) bits. Counting states instead
of bits does not help, since adding unreachable or duplicate states changes any
measure of how large a state is.

\paragraph*{Our definition of space complexity for loosely-stabilizing size counting}
For a state \(q\), let \(\hat n(q)\) be the population size that its output
claims: the output itself for exact counting, or an approximation for estimates. We assume that \(\hat n(q)\geq2\) for every state
\(q\), since every population has at least \(2\) agents.
For a configuration \(\vc\), let
\(\smaxout(\vc)\) be the largest \(\hat n\) over the agents' states. It
plays the role of \(\hat n\) in~\cite{kaaser2024dynamic} and
of \(2^{M}\) in~\cite{doty2022dynamic}, in terms of which their convergence times
are stated. A protocol has \emph{space complexity} \(S(\smaxout,n)\), for
a function \(S\) nondecreasing in both arguments, if from every initial
configuration \(\vc_0\) of size \(n\),
with probability at least 1/2, every agent uses at
most \(S(\smaxout(\vc_0),n)\) bits throughout the execution. Since
\(\smaxout\) depends only on the outputs, re-encoding less efficiently or adding fields can
only make a space bound worse.

This definition also forces initially large memory to shrink once a protocol converges. Consider a
protocol for size counting up to a polynomial factor $c \ge 1$
(\hyperref[par:approx-counting]{approximate counting}, \cref{sec:prelim}) in the sense that all agents' size estimate $\hat n$ converge to $n^{1/c} \le \hat n \le n^c$.
A correct configuration \(\vc\in C(n)\) is itself a
possible initial configuration with \(\smaxout(\vc)\leq n^{c}\), and
the space bound holds at time \(0\), so every agent of \(\vc\) uses at most
\(S(n^{c},n)\) bits.

\phantomsection
\paragraph*{A lower bound.}
\label{par:space-sout-lower}
The dependence of $S(\smaxout, n)$ on \(\smaxout\) can be no better than $S$'s dependence on
\(n\), since any state of a correct configuration of size \(\smaxout\) can be placed in a
population of any size.

As a corollary, this means that because any algorithm whose expected convergence time is independent of the original estimates has a bit complexity of $\Omega(\log(n))$ (per \cref{cor:space-constant-time}), such an algorithm must be $\Omega(\log(s_{out})+\log(n))$.

\paragraph*{Converting a protocol.}
An existing protocol \(P\) for size counting, approximating up to a polynomial factor $c$ (meaning that a correct output claims a size \(\hat n\) with \(n^{1/c}\leq\hat n\leq n^c\)), typically lets
the adversary give an agent many bits in fields other than its output, while
the agent claims a small size. To bound each initial state's length in terms of
\(\smaxout\), \(P\) can add an output field. For an increasing function
\(f\), let each agent set their official output to a new field called \(\out\). In every interaction, set $\out$ to \(\max\{\hat n(q),f(|q|)\}\), where \(q\) is the agent's state in
\(P\) and \(|q|\) is the number of bits of its fields other than \(\out\); the state set contains only states in which \(\out\) has this
value. If, while \(P\) is correct, every agent has \(f(|q|)\leq n^{c}\), then
\(\out\) is correct whenever \(P\)'s output is, and every initial state has
 \(|q|\leq f^{-1}(\smaxout(\vc_0))\).

\phantomsection
\paragraph*{Previous protocols under this definition.}
\label{par:space-previous}
As written, neither~\cite{doty2022dynamic} nor~\cite{kaaser2024dynamic} has a
space complexity bounded by a function of \(\smaxout\) and \(n\): in both, an
agent whose output claims a small population size may start with an arbitrarily
large value in another field (for example, a timer), so its initial state is
arbitrarily long. The conversion above fixes this for the protocol
of~\cite{kaaser2024dynamic}. Once that protocol has converged, each of its four
fields holds a value of \(O(\log n)\), so the agent uses \(O(\log\log n)\)
bits~\cite[Section~2.2]{kaaser2024dynamic}. So we can take
\(f(x)=2^{2^{\Theta(x)}}\), and then every initial state has
\(|q|=O(\log\log\smaxout)\), so \(\smax\leq2^{|q|}=(\log\smaxout)^{O(1)}\). Their
bound of \(O(\log\smax+\log\log n)\) bits then becomes
\(O(\log\log\smaxout+\log\log n)\), with \(\out\) stored as the exponent
\(\log\out\), which takes \(O(|q|)\) bits. Its dependence on \(\smaxout\) matches
its dependence on \(n\), which is the best possible by the lower bound above.
Its convergence time, however, still depends on \(\log\smaxout\). For the
protocol of~\cite{doty2022dynamic}, the conversion does not work as written: an
agent in the normal phase never updates its \(\mathtt{timer}\), so a correct
configuration can keep an arbitrarily large timer for the whole holding period,
and then \(\out\) never becomes correct. A minor change fixes this: reset the
timer in every interaction in the normal phase. This does not change the
protocol's behavior, since the timer is read only outside the normal phase, and
an agent sets it to \(1\) when it leaves the normal
phase~\cite[Protocols~5 and~6]{doty2022dynamic}. Then, once the protocol has
converged, each field holds a value of \(O(\log n)\) and the signal array has
\(O(\log\log n)\) entries~\cite[Lemma~5.19 and Section~5.7]{doty2022dynamic}.
Applying the conversion with \(|q|\) the number of bits of the largest field
(counting the length of the signal array as a field) and
\(f(x)=2^{2^{\Theta(x)}}\), every initial field has \(O(\log\log\smaxout)\)
bits, so \(\smax=(\log\smaxout)^{O(1)}\), and their bound of
\(O(\log^2\smax+(\log\log n)^2)\) bits becomes
\(O((\log\log\smaxout)^2+(\log\log n)^2)\).

\paragraph*{Whole states versus single fields.}
The conversion uses the length of the whole state, which differs from how $\smax$ is defined in some previous works. In ~\cite[Lemma~5.19]{doty2022dynamic}, $\smax$ is defined to be based on the maximum length of some fields specific to their algorithm. ~\cite{kaaser2024dynamic} generalizes this to look at the largest field across all fields of the agent. The difference is
not essential: a state whose fields take \(b\) bits in total has \(\smax<2^{b}\), and
merging its fields into one, with a marker bit before each data bit that is
\(1\) exactly at the start of a field, gives a single field whose value is in
\([2^{2b-1},2^{2b})\).

\subsection{Our protocol}
\label{sec:space-ours}

Every estimate has the form \(2^{2^{k}}\) (see the proof of
\cref{lem:id-ranges}). So every estimate that an agent stores (its \(\estr\), the
estimates in its history \(\esthist\), and the estimates at which it has a
positive patience value) can be stored as the integer \(\log\log\) of it. An agent's
arrays have entries only at thresholds with \(\log\threshold\in\{2^{6},2^{7},\ldots\}\) and
\(\threshold\leq\estr^{2}\) (\cref{par:discard}). For an estimate \(E\),
write \(\idlow(\threshold,E):=2^{25}\cdot2^{62\log\threshold}\cdot2^{\log E/\log\threshold}\cdot243\log E\)
for the lower end of the range from which \(\AttemptGenerateID\) draws an ID at
threshold \(\threshold\) when \(\estlag=E\). An ID at \(\threshold\) is generated only by an
agent with \(\threshold\leq\estlag^{1/64}\). We use the following bound: if every ID
that an agent holds at a threshold \(\threshold\) is below
\(2\idlow(\threshold,2^{A})\), with \(\log\threshold\leq A/64\), then
\begin{equation}
\label{eq:space-ids}
    \text{the agent's IDs take }O(A)\text{ bits in total.}
\end{equation}
Indeed, such an ID has at most \(62\log\threshold+A/\log\threshold+\log A+35\) bits,
and summing over \(\log\threshold=2^{i}\) for \(6\leq i\leq I\), where
\(2^{I}\leq A/64\), gives at most \(124A/64+A/32+\log A\,(\log A+35)=O(A)\).

\paragraph*{The output field.}
The analysis in the rest of the paper uses \(\exact\) as the protocol's output.
For space, we add an output field \(\out\) that the rest of the protocol never
reads. For a state \(q\), let \(F(q)\) be the least \(E\) of the form \(2^{2^{k}}\) such that
the \(\estr\) of \(q\), every estimate in its history, and every estimate at which \(q\) has
a positive patience value are at most \(E\), and every threshold
\(\threshold\) at which \(q\) holds an ID has \(\threshold\leq E^{1/64}\) and
\(\id<2\idlow(\threshold,E)\). That is, \(F(q)\) is the smallest estimate with
which the agent could have generated its IDs and patience: values
generated with lagged estimate \(\estlag\) satisfy these conditions with
\(E=\estlag\), and the conditions only get weaker as \(E\) grows. Its lagged estimates
are at most \(F(q)\), since each is its \(\estr\) or an estimate in its history. At the end of every interaction,
each agent sets
\[
    \out:=\max\bigl\{\exact,\ \lceil2^{|q|/c_1}\rceil,\ \lceil F(q)^{1/128}\rceil\bigr\},
\]
where \(c_1\) is the constant of \cref{lem:space-settles}, and the state set
contains only states in which \(\out\) has this value. The second term bounds the
length of each initial state. The third bounds the IDs and patience estimates
that an agent can collect from different agents, and its lagged estimates, which the
second term alone does not. Both are roots, so that they are at most \(n\) once the protocol has
converged:

\begin{lemma}
\label{lem:space-settles}
If every agent has \(n\leq\estr<n^{128}\) from time \(0\) until time
\(D\), then, with probability at least \(1-3/n^{3}\), from time \(8.2\cdot10^5\log n\)
until \(D\), every agent with \(\exact\leq n\) has \(|q|\leq c_1\log n\) and
\(F(q)<n^{128}\), where \(q\) is its state and \(c_1\) is a constant.
\end{lemma}

\begin{proof}
Let \(E^{*}\) be the largest number of the form \(2^{2^{k}}\) below \(n^{128}\),
and recall that every estimate has the
form \(2^{2^{k}}\) (see the proof of \cref{lem:id-ranges}), so \(\estr\leq E^{*}\)
until time \(D\). By \cref{lem:everyone-interacts-once}, with probability
at least \(1-1/n^{3}\), every agent interacts during the first \(2\log n\)
parallel time. We first bound the fields that the discard rules
(\cref{par:discard}) bound directly, and then the history, the IDs, and the
estimates at which patience is recorded.

\emph{Fields bounded by the discard rules.} After an agent's first interaction,
and after each later one before time \(D\), the following hold.
\begin{itemize}
    \item The arrays have entries only at thresholds with
    \(\threshold\leq\estr^{2}<n^{256}\). Since \(\log\threshold\) is a power of two
    and at least \(64\), there are at most \(\log\log n+3\) such thresholds. At
    each, \(\strength\leq114\log\threshold+24\), every patience value is at most
    \(700\log\threshold+160\), and \(\matches\leq15\log\threshold\), so each takes
    \(O(\log\log n)\) bits.
    \item Every pair in the history has age below \(H_{\estr^{2}}=7000\log\estr+736\),
    and its estimate is larger than every later one
    (\cref{protocol:lagged-estimate}).
    \item Each of \(\leaderStrength\), \(\leaderPatience\), \(\exactstrength\), and a
    leader's \(\exacttimer\) is at most \(64\) times the value that the estimate
    \(E^{*}\) assigns, since each was checked before it was used against the estimate
    of the agent that held it, which is at most \(E^{*}\); and a follower's \(\exacttimer\) is
    \(1186\log\estr+429\). Also \(\quietTimer<2000\log\estr\), since a follower
    whose \(\quietTimer\) reaches \(2000\log\estr\) becomes a leader and resets it,
    and a leader resets it to \(0\). Each of these takes \(O(\log\log n)\) bits.
    \item \(\estr<n^{128}\); \(\myleaderid,\leaderid\leq(E^{*})^{320}\); and
    \(\tokens,\M,\signal.\sigM\leq3\cdot2^{576\log E^{*}}\), for the same reason. Each of these takes
    \(O(\log n)\) bits.
    \item \(\leader\), \(\phase\), and \(\signal.\type\) take \(O(1)\) bits.
\end{itemize}

\emph{History and lagged estimates.} Until time \(D\), every value of \(\estr\) is at
most \(E^{*}\), so every estimate recorded in a history after time \(0\) is at most
\(E^{*}\). An estimate recorded before time \(0\) is deleted once its age reaches
\(7000\log\estr+736<896000\log n+736\), that is, within that many of the agent's
interactions. By \cref{lem:interaction-concentration-scaled}, with
probability at least \(1-1/n^{3}\), every agent takes part in that many interactions
within \(4.6\cdot10^5\log n\) parallel time. So from time \(4.6\cdot10^5\log n\) on, every estimate in a
history, and hence every \(\estlag\), is at most \(E^{*}\).

\emph{Stale IDs and estimates.} Call an ID at threshold \(\threshold\)
\emph{stale} if it is at least \(2\idlow(\threshold,E^{*})\), and call a positive patience
value \emph{stale} if it is recorded at an estimate above \(E^{*}\). From time
\(4.6\cdot10^5\log n\) until time \(D\), \(\AttemptGenerateID\) at threshold \(\threshold\) draws an ID below
\(2\idlow(\threshold,\estlag)\leq2\idlow(\threshold,E^{*})\) and records patience at
\(\estlag\leq E^{*}\), so no stale value is generated. Fix a threshold with
\(\threshold<n^{256}\), and consider the field that equals an agent's \(\strength\)
if its \(\id\) is stale, and \(0\) otherwise. From time \(4.6\cdot10^5\log n\) on, this field has no new
instances: an agent's \(\id\) and \(\strength\) change together, by copying both from
the other agent, by taking the larger of two strengths for equal IDs, by fading, by a
discard or a deletion (which leaves no ID), or by a generation (which gives an ID
that is not stale). By \cref{lem:signals-fade-out}, applied at time \(4.6\cdot10^5\log n\) with
\(b=c(n)=114\cdot256\log n+24\), with probability at least \(1-1/n^{12}\), this field
is \(0\) everywhere after another \(58382\log n+48\) parallel time, and it stays \(0\).
The same argument applies to the field that equals an agent's largest stale
patience value at this threshold (or \(0\) if it has none): each patience value
follows the max-minus-one rule separately, so their maximum over the stale estimates
does too, and from time \(4.6\cdot10^5\log n\) on it has no new instances. With
\(b=c(n)=700\cdot256\log n+160\), it is \(0\) after another \(358414\log n+320\)
parallel time. A union bound over the at most \(\log\log n+3\) thresholds and the two
fields bounds the failure probability by \(1/n^{10}\).

So, from time \(4.6\cdot10^5\log n+358414\log n+320\leq8.2\cdot10^5\log n\) on, every ID that an agent
holds at a threshold \(\threshold\) is below \(2\idlow(\threshold,E^{*})\), with
\(\threshold\leq(E^{*})^{1/64}\), every positive patience value is recorded at an
estimate at most \(E^{*}\), and every estimate in a history is at most \(E^{*}\).
Hence \(F(q)\leq E^{*}<n^{128}\). By \eqref{eq:space-ids} with \(A=\log E^{*}\), the IDs take
\(O(\log n)\) bits in total. At each threshold, the patience values are recorded at
fewer than \(\log\log E^{*}+1=O(\log\log n)\) estimates, so the patience values and their
estimates take \(O((\log\log n)^2)\) bits. So does the history: its estimates decrease,
so it has fewer than \(\log\log E^{*}+1\) pairs, each with an age of \(O(\log\log n)\) bits.
Finally, \(\exact\leq n\) takes at most \(\log n+1\) bits. Adding up the bounds,
\(|q|\leq c_1\log n\) for a suitable constant \(c_1\). The total failure
probability is at most \(2/n^{3}+1/n^{10}\leq3/n^{3}\).
\end{proof}

\begin{theorem}
\label{thm:space-upper-bound}
With \(\out\) as its output, with probability at least \(1-1/n\), our protocol uses
\(O(\log \smaxout+\log n)\) and \(O(\log\smax+\log n)\) bits per agent, and both bounds
are optimal.
\end{theorem}

\begin{proof}
Condition on the event of \cref{lem:estr-bounds}, which
fails with probability at most \(2n^{-4/3}\leq1/n\) for all sufficiently large \(n\), and let
\(A:=\max\{c_1,128\}\log \smaxout+128\log n\). Every initial state \(q\)
has \(|q|\leq c_1\log \smaxout\) and
\(F(q)\leq \smaxout^{128}\), since \(\out\leq \smaxout\). So every
estimate the protocol produces or inherits, in \(\estr\), in a history, or as an
estimate at which patience is recorded, is at most \(2^{A}\). Every ID at a threshold \(\threshold\)
is below \(2\idlow(\threshold,2^{A})\), with \(\log\threshold\leq A/64\): an ID
present initially by the definition of \(F\), a generated ID by
\(\AttemptGenerateID\), and a copied ID since it was one of these. So the IDs take
\(O(A)\) bits by \eqref{eq:space-ids}. The arrays have entries at \(O(\log A)\)
thresholds (those with \(\log\threshold\leq2A\)), each with patience values at
\(O(\log A)\) estimates, and after an agent's first interaction its history has
\(O(\log A)\) pairs, since their estimates decrease.
After an agent's first interaction, the discard rules (\cref{par:discard}) bound
every other field in terms of \(\threshold\) or of an estimate at most \(2^{A}\) (the
agent's own, or, for a value it copied, its partner's): the
counters, including the patience values and the ages in the history, by \(O(A)\); \(\myleaderid\) and \(\leaderid\) by \(2^{320A}\); and
\(\tokens\), \(\M\), and \(\signal.\sigM\) by \(3\cdot2^{576A}\); and \(\exact\),
which is either its initial value or computed from \(\M\), by
\(\max\{\smaxout,3\cdot2^{576A}+1\}\). Each takes \(O(A)\) bits, and so
does \(\out\). Before its
first interaction, an agent has \(|q|\leq c_1\log \smaxout\) bits
besides \(\out\leq \smaxout\). In total, every agent uses
\(O(A)=O(\log \smaxout+\log n)\) bits. Finally, \(\out\) is a field of
the initial configuration, so \(\smax\geq \smaxout\).

The bounds are optimal: the dependence on \(n\) by
\cref{cor:space-constant-time}, on \(\smaxout\) by
the lower bound in \cref{sec:space-definition} (\hyperref[par:space-sout-lower]{A lower bound}), and on \(\smax\) since an agent must be able to hold the
value the adversary gave it.
\end{proof}

\section{Reducing the randomness used in each interaction}
\label{sec:synthetic-coins}

As stated, the protocol uses an unbounded amount of randomness within a single
interaction: an agent samples a geometric random variable, or draws an ID uniformly
from a set whose size is exponential in \(\log\estlag\) (or, in the leader election, in
\(\log\estr\)), in one step. As in~\cite{doty2022dynamic,kaaser2024dynamic}, we make this
assumption only to keep the analysis readable. In this appendix, we assume instead only
that in each interaction, each agent can flip a constant number of fair coins. This is a
standard assumption: Alistarh et al.~\cite{alistarh2017time} show how a protocol can
produce such \emph{synthetic coins}, which are close to uniform, from the randomness of
the scheduler within a constant number of interactions. We describe how both uses of
randomness can be built from these coins, accumulated across interactions, and explain
why we expect this to change only constant factors in the convergence time, the holding
time, and the space. This is a discussion, not a proof: we do not carry the modification
through the analysis of the preceding appendices.

\paragraph*{Geometric random variables.}
Each agent stores a partial sample in a field \RG. At the start of every interaction,
each of the two participating agents flips one coin. An agent that flips heads
increments its own \RG, and the interaction ends without either agent executing the
rest of the protocol. Only when both agents flip tails does the interaction proceed as
before, and in that case each agent's run of heads has just ended, so each holds a
completed sample satisfying \(\Pr{\RG\geq k}=2^{-k}\), exactly the distribution the
protocol assumes. It uses this value in the upward correction (\cref{protocol:propagate-estr})
and then resets \RG\ to \(0\). (An agent whose partner flipped heads discards its own
completed sample and starts a new run, which costs only a constant factor.)

Both agents flip tails with probability \(1/4\), so the rest of the protocol still runs
in a constant fraction of all interactions. This is like running the original protocol
against a scheduler that is slower by a factor of \(4\), which does not change the
convergence time asymptotically. In the other direction, a sample reaches \(k\) only after
\(k\) consecutive heads, so \(O(\log n)\) parallel time is still enough for the population
to produce samples as large as \cref{lem:estr-grows} needs.

\paragraph*{A buffer of random bits for IDs.}
Instead of drawing an ID when it needs one, each agent keeps a string of random bits
\buffer, which it reads IDs from. From left to right, \buffer\ consists of one part for
each threshold \(\threshold\) at which the agent may generate an ID, from the smallest
threshold to the largest, followed by one part for the leader election. The part for
\(\threshold\) has as many bits as an ID at \(\threshold\) needs, about
\(\log\idlow(\threshold,\estlag)\), and the part for the leader election has
\(5\log\estr\) bits. When the agent generates an ID at \(\threshold\), it reads the ID off
the part for \(\threshold\), with the leftmost bit as the most significant one, instead of
sampling; the leader election does the same with its part.

In every interaction, at its start and whether or not the interaction goes on to run
the rest of the protocol, each agent flips a constant number \(c\) of coins and pushes the
results into \buffer\ from the left. Every bit moves to the right, and the bits that move past the
end of the last part are deleted (\cref{protocol:advance-buffer}). So the freshest bits
are always on the left, where they are the most significant bits of an ID, and bits
flow from the parts of smaller thresholds into those of larger ones. This order matches
how fast each part needs fresh bits: patience is \(700\log\threshold+160\), so an agent
waits less between two generations at a small threshold than at a large one. A bit that
an agent has used for an ID at one threshold may later appear in an ID at a larger
threshold, but IDs at different thresholds are never compared, so this seems harmless.

The total length of \buffer\ is about \(2\log\estlag\) bits for the parts of the
thresholds, since the thresholds' parts grow geometrically and the largest threshold has
\(\log\threshold\leq\log\estlag/64\), plus \(5\log\estr\) bits for the leader election. So
\buffer\ takes \(O(\log\estr)\) bits, and the space bound changes only by a constant
factor.

\paragraph*{Keeping the buffer long enough.}
The number of bits that \buffer\ needs grows when the agent's lagged estimate grows,
and a lagged estimate grows only when the agent's \(\estr\) grows. This happens in one of
two ways, and each comes with enough new bits.
\begin{itemize}
    \item \emph{The agent copies a larger estimate in the max step, and its lagged estimate
    grows.} Then it also takes
    a copy of its partner's \buffer\ (after the partner has pushed its bits for this
    interaction), which already has the right length for the larger estimate, and it
    flips the first bit of each part. The flipped bits make the copy differ from its
    partner's \buffer\ in every part, so that the two agents never read the same ID from
    the same bits.
    \item \emph{The agent's own upward correction.} While an agent is in the middle of a
    run of heads, it pushes its bits without deleting any. A run of \(k\) heads raises
    \(\log\estr\) to less than \(2k\), so \buffer\ then needs at most about \(14k\) bits in
    total, and the run has supplied \(c(k+1)\) new ones. We expect a small constant, such
    as \(c=16\), to be enough.
\end{itemize}
When \(\estr\) falls, the parts of the thresholds that the agent no longer uses are at the
right end, and they are simply deleted. So an agent never has to wait for its buffer to
fill before it generates an ID. This matters for the analysis, which assumes that an
agent that is not blocked by patience generates an ID right away (for example, in
\cref{lem:estr-dominant}).

\paragraph*{How random are the IDs?}
The analysis treats every generated ID as uniformly random and independent of the
others. With a buffer, this holds only approximately, for three reasons.
\begin{itemize}
    \item \emph{The adversary's bits.} The initial contents of \buffer\ are chosen by the
    adversary, and copying in the max step can spread them. But every bit moves at least
    \(c\) positions to the right per interaction of the agent that holds it, so once
    \(\estr\) is in range, every bit that the adversary set has left every \buffer\ within
    \(O(\log n)\) parallel time.
    \item \emph{Two IDs of the same agent.} Between two generations at the same threshold
    with the same estimate, an agent waits for its patience, \(700\log\threshold+160\)
    interactions, and in that time it pushes \(c(700\log\threshold+160)\) bits, which is
    usually more than the length of all parts up to \(\threshold\). The exception is again
    the smallest thresholds for an extremely large \(n\), where the \(\log\estlag/\log\threshold\)
    term of the ID length dominates. Then the second ID still contains some bits of the
    first one, but shifted to other positions.
    \item \emph{Copies.} Right after a new estimate spreads, many agents hold copies of one
    \buffer, which differ only in the flipped bits and in the bits that each agent has
    pushed since.
\end{itemize}
In all three cases, we expect two IDs to coincide with probability about \(2^{-\ell}\),
where \(\ell\) is the number of bits of an ID, just as for independent IDs. Two parts that
share bits either line up, and then differ in a flipped bit or a fresh bit, or are
shifted against each other, and then they agree only if the shared random bits happen to
repeat with this shift, which has probability about \(2^{-\ell}\). This suggests that the
requirement that a buffer turn over completely between two generations is stronger than
needed. However, \cref{lem:id-limited-sharing} bounds how often a single ID string is
generated using the independence of the generations (a Chernoff bound), and
\cref{lem:le-distinct} does the same for the leader election; with a buffer, these
arguments would have to be redone with the weaker property above.

\renewcommand{\thealgorithm}{4}
\begin{algorithm}[H]
    \caption{$\mathrm{PushBits}(\aw)$ and $\mathrm{CopyBuffer}(\aw,\au)$}
    \label{protocol:advance-buffer}
    \begin{algorithmic}[100]
        \LeftComment{Described in \cref{sec:synthetic-coins}. From left to right, $\aw.\buffer$ has one part for each threshold at which $\aw$ may generate an ID, smallest first, with about $\log\idlow(\threshold,\aw.\estlag)$ bits for threshold $\threshold$, and then a part of $5\log\aw.\estr$ bits for the leader election. Let $L(\aw)$ be the total length of these parts, and let $c$ be a constant.}
        \LeftComment{$\mathrm{PushBits}(\aw)$ runs at the start of every interaction of $\aw$, whether or not the interaction runs the rest of the protocol.}
        \Function{PushBits}{$\aw$}
        \For{$i\in\{1,\ldots,c\}$}
        \State{insert a uniformly random bit at the left end of $\aw.\buffer$}
        \EndFor
        \If{$\aw.\RG=0$}\Comment{$\aw$ is not in the middle of a run of heads}
        \State{delete the bits of $\aw.\buffer$ after the first $L(\aw)$}
        \EndIf
        \EndFunction
        \Statex
        \LeftComment{$\mathrm{CopyBuffer}(\aw,\au)$ runs in the max step of \cref{protocol:update-estr} when $\aw$ copies the larger estimate of $\au$ and its lagged estimate grows.}
        \Function{CopyBuffer}{$\aw,\au$}
        \State{$\aw.\buffer\gets\au.\buffer$}
        \State{flip the first bit of each part of $\aw.\buffer$}
        \EndFunction
    \end{algorithmic}
\end{algorithm}

\section{Supporting lemmas and proofs}
\label{app:support}
\renewcommand{\thesubsection}{\thesection.\Alph{subsection}}
\NumberWithinSubsection

This appendix contains the lemmas that the proofs in
\cref{app:estr,sec:leader-election,subsec:exact-analysis} use:
\cref{app:support-estr,app:support-le,app:support-exact} support
\cref{app:estr,sec:leader-election,subsec:exact-analysis}, respectively.

\subsection{EstR calculation}
\label{app:support-estr}

The lemmas in this part make each step of the overview at the start of
\cref{app:estr} precise: how quickly agents interact
(\cref{lem:interaction-concentration-scaled,lem:everyone-interacts-once}),
how a shared ID is detected and how long it persists
(\cref{lem:matches,lem:ids-stay}), and how far a strong-enough decaying
signal spreads (\cref{lem:signal-spreads} and its strengthening,
\cref{lem:signal-spreads-strong}). The leader election and the exact counting
layer reuse several of them.

Every agent discards a strength at a threshold \(\threshold\) above
\(114\log\threshold+24\), together with its \id*, and a patience value above
\(700\log\threshold+160\), before using them (\cref{par:discard}), and the protocol never
assigns larger values. So a larger value never affects the execution, and throughout
this part we assume that every strength at \(\threshold\) is at most
\(114\log\threshold+24\) and every patience value at \(\threshold\) is at most
\(700\log\threshold+160\) at all times.

The following observation is a standard Chernoff concentration bound on the number of
interactions a fixed agent participates in over a given number of rounds,
adapted from Lemma 5.1 of Doty and Eftekhari's dynamic size counting
paper~\cite{doty2022dynamic} to give a polynomially small (rather than
constant) failure probability, at the cost of a worse constant in the
number of interactions. Everything else in this subsection reduces to
showing that some counter (\matches, \strength, \maxstrength, etc.) does or
does not reach a threshold within some number of interactions, which is why
this concentration bound is the basic tool reused throughout the rest of the
subsection. We give a self-contained proof since we need slightly different constants than in~\cite{doty2022dynamic}, but the proof is essentially the same as in~\cite{doty2022dynamic}.

\begin{observation}[\cite{doty2022dynamic}]
\label{lem:interaction-concentration-scaled}
Fix constants \(d\geq3\) and \(1\leq c\leq2d/3\), and
let \(\alpha\geq1\). During \(\alpha dn\log n\) interactions, every agent
participates in at least \(2\alpha(d-\sqrt{dc})\log n\) and at most
\(2\alpha(d+\sqrt{3dc/2})\log n\) interactions, with probability at least
\(1-2n^{1-\alpha c}\). In particular, this probability is at least
\(1-2n^{1-c}\). Moreover, for any single agent, each of these two bounds fails
with probability at most \(n^{-\alpha c}\).
\end{observation}

\begin{proof}
Fix an agent \(v\), and let \(\mathbf{X}_v\) be the number of interactions
involving \(v\) during the interval of \(\alpha dn\log n\) interactions. In
each interaction \(v\) participates with probability \(2/n\), so
\(\mathbf{X}_v\sim\operatorname{Bin}(\alpha dn\log n,2/n)\) and
\(\mu:=\mathbb{E}[\mathbf{X}_v]=2\alpha d\log n\).

For the lower bound, let \(\delta=\sqrt{c/d}\); since \(c\leq2d/3\), we have
\(0<\delta<1\). By the Chernoff lower-tail bound,
\[
    \Pr{\mathbf{X}_v<(1-\delta)\mu}
    \leq
    \exp{-\frac{\delta^2\mu}{2}}.
\]
Substituting \(\delta^2=c/d\) and \(\mu=2\alpha d\log n\), this is
\(\exp{-\alpha c\log n}=n^{-\alpha c/\ln2}\leq n^{-\alpha c}\), where
\[
    (1-\delta)\mu=\left(1-\sqrt{c/d}\right)2\alpha d\log n=2\alpha(d-\sqrt{dc})\log n.
\]

For the upper bound, let \(\delta'=\sqrt{3c/(2d)}\); again
\(0<\delta'\leq1\). By the Chernoff upper-tail bound,
\[
    \Pr{\mathbf{X}_v>(1+\delta')\mu}
    \leq
    \exp{-\frac{(\delta')^2\mu}{3}}.
\]
Substituting \((\delta')^2=3c/(2d)\) and \(\mu=2\alpha d\log n\), this is at
most \(\exp{-\alpha c\log n}\leq n^{-\alpha c}\), where
\[
    (1+\delta')\mu=\left(1+\sqrt{3c/(2d)}\right)2\alpha d\log n=2\alpha\left(d+\sqrt{3dc/2}\right)\log n.
\]

Thus, for a fixed agent \(v\), each bound fails with probability at most
\(n^{-\alpha c}\), so either fails with probability at most
\(2n^{-\alpha c}\). A union bound over all \(n\) agents gives total failure
probability at most \(2n^{1-\alpha c}\).
\end{proof}

The following observation is a direct consequence of every agent interacting at rate roughly
\(1/n\) per round: waiting \(O(\log n)\) parallel time is enough for every
agent to be reached at least once, WHP.
\begin{observation}\label{lem:everyone-interacts-once}
With probability at least \(1-1/n^3\), every agent takes part in an interaction
within \(2\log n\) parallel time.
\end{observation}

\begin{proof}
Fix an agent \(v\). An interval of \(2\log n\) parallel time consists of
\(2n\log n\) interactions, and in each, \(v\) participates with probability
\(2/n\). Thus the probability that \(v\) does not participate during this
interval is \((1-2/n)^{2n\log n}\), which by \(1-x\leq e^{-x}\) is at most
\(e^{-4\log n}\). Since \(\log=\log_2\), this is \(n^{-4/\ln2}<1/n^4\). By a
union bound over all \(n\) agents, the probability that some agent does not
interact is at most \(n\cdot(1/n^4)=1/n^3\).
\end{proof}

Next, we show that if one \id*\ value has held on, unchanged, across everyone for
long enough (\(16\log\threshold\) parallel time), then, since every agent gets enough
interactions in that time (\cref{lem:interaction-concentration-scaled}), each
agent's match counter is guaranteed to reach its cap of \(15\log\threshold\). This
is the trigger condition the protocol uses to conclude the current scale
\(\log\threshold\) is large enough (\(n\leq\threshold\)): a match count stuck below its cap
means the ID could not have gone unchallenged this long, which, combined
with \cref{lem:ids-stay,lem:signal-spreads-strong} below, only happens when
\(\log\threshold\) is too small.
\begin{observation}\label{lem:matches}
Suppose all agents have the same $\id$ throughout
an interval of \(16\log\threshold\) parallel time, with \(\id\neq-1\), for an integer
\(\threshold\geq n\). Then, with probability at
least \(1-2/n^3\), every agent has \(\matches=15\log\threshold\) by the end of the
interval.
\end{observation}

\begin{proof}
The protocol increments \(\matches\) at an interaction exactly when the two
participants agree on \(\id\) and their common \(\id\) is
not the "null value" of \(-1\). All three conditions hold throughout the interval by
hypothesis, so whenever an agent
participates in an interaction its \(\matches\) value increases by one, unless it
is already capped at \(15\log\threshold\). Therefore, once an agent participates in at least
\(15\log\threshold\) interactions, it has \(\matches=15\log\threshold\).

Apply \cref{lem:interaction-concentration-scaled} with \(d=16\), \(c=4\), and
\(\alpha=\log\threshold/\log n\). Since \(\threshold\geq n\), we have \(\alpha\geq1\), so by the
\emph{in particular} bound of \cref{lem:interaction-concentration-scaled},
the conclusion below holds with probability at least
\(1-2n^{1-c}=1-2/n^3\). The interval's \(16\log\threshold\) parallel time equals
\(\alpha d\log n\) interactions, so with this probability every agent
participates in at least
\[
    2\alpha(16-\sqrt{16\cdot4})\log n=2\alpha(16-8)\log n=16\log\threshold>15\log\threshold
\]
interactions. Thus, every agent has \(\matches=15\log\threshold\) by the end of the interval.
\end{proof}

Similarly we show, the mirror image of \cref{lem:matches}: if a shared ID starts out
with enough strength (\(52\log\threshold\)), then, since (by
\cref{lem:interaction-concentration-scaled}) no agent gets too many
interactions in \(16\log\threshold\) parallel time, that strength cannot be fully spent
down to \(0\) during the interval, and the ID survives everywhere.

\begin{observation}\label{lem:ids-stay}
Suppose \(\threshold\geq n\), and that at the beginning of an interval of \(16\log\threshold\)
parallel time, all agents have the same values of \(\id\), and
every agent has
\(\strength\geq52\log\threshold\). Assume no new \(\ids\) are generated during this
interval. Then, with probability at least \(1-2/n^3\), throughout the
interval every agent has the same value of \(\id\) and has \(\strength>0\).
\end{observation}

\begin{proof}
Since no new \(\ids\) are generated and all agents initially have the same
\(\id\), no agent can switch to a different \(\id\) during the interval. Thus all
agents keep this same \(\id\).

It remains to show that no agent's strength reaches \(0\). In one interaction,
an agent's strength decreases by at most \(1\). Therefore, an agent with initial
strength at least \(52\log\threshold\) can reach \(0\) only if it participates in at least
\(52\log\threshold\) interactions.

Apply \cref{lem:interaction-concentration-scaled} with \(d=16\), \(c=4\), and
\(\alpha=\log\threshold/\log n\). Since \(\threshold\geq n\), we have \(\alpha\geq1\), so by the
\emph{in particular} bound of \cref{lem:interaction-concentration-scaled},
with probability at least \(1-2n^{1-c}=1-2/n^3\), every agent participates in
at most
\[
    2\alpha\left(16+\sqrt{3\cdot16\cdot4/2}\right)\log n=2\alpha(16+\sqrt{96})\log n<52\log\threshold
\]
interactions. Thus no agent's strength reaches \(0\) during the interval,
and the lemma follows.
\end{proof}

The next observation is an epidemic-spreading bound adapted from Lemma~6
of~\cite{sudo2020}: a decaying signal (one that only ever loses strength as
it spreads, and is never regenerated) that starts out strong enough at even
a single agent reaches the whole population in \(O(\log n)\) time, losing
only \(O(\log n)\) of its strength along the way. \Cref{lem:signal-spreads-strong}
below is the same fact, strengthened to hold with all but polynomially small
probability rather than only constant probability, which is what the rest of
this paper actually needs; \cref{lem:signal-spreads} is stated here mainly to
introduce the technique in its simplest form.

\begin{observation}\label{lem:signal-spreads}
Suppose a field \(\sig\) propagates so that whenever \(u\) and \(v\)
interact, afterward both have \(\sig\geq\max(u.\sig,v.\sig)-1\), where the maximum is over
their values before the interaction, and suppose some agent initially has \(\sig\geq b\). Then, after \(5\log n\) parallel
time, with probability at least \(1-1/n^{5/2}\), every agent has
\(\sig>b-(62\log n+24)\).
\end{observation} %

\begin{proof}
It suffices to consider a field that follows the rule
\(u.\sig,v.\sig\gets\max(u.\sig,v.\sig)-1\) exactly: by induction over interactions, a field
as in the statement is at least such a field with the same initial values at all times,
since the rule is monotone in both values. For this rule, we apply the second
inequality of Lemma~6 of~\cite{sudo2020} with
\(t=\frac52n\log n\) and \(d=d'=4\); since Lemma~6 gives a conclusion at time
\(2t\), this corresponds to \(2t=5n\log n\) interactions, i.e., \(5\log n\)
parallel time.

The loss in the propagated value is at most \(4d\lceil\log n\rceil+2d'H_n+16t/n\).
Substituting \(d=d'=4\) and \(t=\frac52n\log n\),
\[
\begin{aligned}
    4d\lceil \log n\rceil + 2d'H_n + \frac{16t}{n}
    &=
    16\lceil \log n\rceil + 8H_n + 40\log n \\
    &\leq
    16(1+\log n) + 8(1+\ln n) + 40\log n \\
    &\leq
    16(1+\log n) + 8(1+(\ln 2)\log n) + 40\log n \\
    &\leq
    62\log n + 24,
\end{aligned}
\]
using \(\log=\log_2\), \(H_n\leq1+\ln n\), and \(\ln n=(\ln2)\log n\).

Therefore, Lemma~6 implies that, with probability at least
\(1-n(n^{-4}+n^{-4}+e^{-8t/(3n)}+e^{-t/n})\), every agent \(v\) satisfies
\(v.\sig>b-(62\log n+24)\).

It remains to bound the failure probability. Since \(t=\frac52n\log n\), we
have \(e^{-8t/(3n)}=e^{-(20/3)\log n}=n^{-20/(3\ln2)}\) and
\(e^{-t/n}=e^{-(5/2)\log n}=n^{-5/(2\ln2)}\), so the failure probability is
\[
    n\left(2n^{-4}+n^{-20/(3\ln2)}+n^{-5/(2\ln2)}\right)
    =
    2n^{-3}+n^{1-20/(3\ln2)}+n^{1-5/(2\ln2)}.
\]
Since \(1-20/(3\ln2)<-8\) and \(1-5/(2\ln2)<-2.6\), this is at most \(1/n^{5/2}\)
for all sufficiently large \(n\).

Hence, with probability at least \(1-1/n^{5/2}\), every agent has
\(\sig>b-(62\log n+24)\) after \(5\log n\) parallel time.
\end{proof}

We can apply the same statement as \cref{lem:signal-spreads}, with the failure
probability pushed down from a constant to \(1/n^{12}\) by re-running the
identical argument with much larger parameters (\(d=d'=15\) instead of
\(4\), over a longer window). This costs a bigger constant in the amount of
strength lost (\(242\log n+90\) instead of \(62\log n+24\)), but it is the
version actually used everywhere else in the paper: a per-use failure
probability of \(1/n^2\) would not survive the many union bounds needed
across the protocol's various epidemics.
\begin{observation}\label{lem:signal-spreads-strong}
Let \(\sig\) be a field such that whenever agents \(\au\) and \(\av\) interact,
afterward both have \(\sig\geq\max(\au.\sig,\av.\sig)-1\), where the maximum is
over their values before the interaction; for example, \(\sig\) may follow the
rule \(\au.\sig,\av.\sig\gets\max(\au.\sig,\av.\sig)-1\). If some agent
initially has \(\sig\geq b\), then after
\(20\log n\) parallel time, with probability at least \(1-1/n^{12}\), every
agent has \(\sig>b-(242\log n+90)\). In particular, if \(b\geq242\log n+90\),
then every agent has \(\sig>0\).
\end{observation}

\begin{proof}
It suffices to prove the claim for the rule
\(\au.\sig,\av.\sig\gets\max(\au.\sig,\av.\sig)-1\). Indeed, for a general field
\(\sig\), run on the same sequence of interactions a field \(\tilde\sig\) that
starts equal to \(\sig\) and follows this rule. By induction over
interactions, \(\sig\geq\tilde\sig\) at every agent: if this holds before an
interaction of \(\au\) and \(\av\), then afterward both have
\(\sig\geq\max(\au.\sig,\av.\sig)-1\geq\max(\au.\tilde\sig,\av.\tilde\sig)-1=\tilde\sig\),
and the other agents are unchanged. So the bound for \(\tilde\sig\) also holds
for \(\sig\).

For the rule itself, we apply the second inequality of Lemma~6 of~\cite{sudo2020} with
\(t=10n\log n\) and \(d=d'=15\); since Lemma~6 gives a conclusion at time
\(2t\), this corresponds to \(2t=20n\log n\) interactions, i.e., \(20\log n\)
parallel time.

The loss in the propagated value is at most \(4d\lceil\log n\rceil+2d'H_n+16t/n\).
Substituting \(d=d'=15\) and \(t=10n\log n\),
\[
\begin{aligned}
    4d\lceil \log n\rceil + 2d'H_n + \frac{16t}{n}
    &=
    60\lceil \log n\rceil + 30H_n + 160\log n \\
    &\leq
    60(1+\log n) + 30(1+\ln n) + 160\log n \\
    &\leq
    60(1+\log n) + 30(1+(\ln 2)\log n) + 160\log n \\
    &\leq
    242\log n+90,
\end{aligned}
\]
using \(\log=\log_2\), \(H_n\leq1+\ln n\), and \(\ln n=(\ln2)\log n\).

Therefore, Lemma~6 implies that, with probability at least
\(1-n(n^{-15}+n^{-15}+e^{-8t/(3n)}+e^{-t/n})\), every agent \(v\) satisfies
\(v.\sig>b-(242\log n+90)\).

It remains to bound the failure probability. Since \(t=10n\log n\), we have
\(e^{-8t/(3n)}=e^{-(80/3)\log n}=n^{-80/(3\ln2)}\) and
\(e^{-t/n}=e^{-10\log n}=n^{-10/\ln2}\), so the failure probability is
\[
    n\left(2n^{-15}+n^{-80/(3\ln2)}+n^{-10/\ln2}\right)
    =
    2n^{-14}+n^{1-80/(3\ln2)}+n^{1-10/\ln2}.
\]
Since \(1-80/(3\ln2)<-12\) and \(1-10/\ln2<-12\), this is at most
\(1/n^{12}\) for all sufficiently large \(n\).

Hence, with probability at least \(1-1/n^{12}\), every agent has
\(\sig>b-(242\log n+90)\) after \(20\log n\) parallel time.
\end{proof}

This next lemma shows the id-spreading mechanics that allow the protocol to actually detect "\(\log\threshold\)
is big enough." Fix an \id*\ value \(I\) such that, for a while, no larger \id*\
appears and no agent holding \(I\) generates a new \id*. Then \(I\) can never
lose a head-to-head comparison, so its strength
can be tracked with a single auxiliary field \(\var_I\) (how far an agent's
own strength exceeds \(52\log\threshold\), the strength \(\UpdateIDs\) requires to pass
an \id*\ on, when the agent holds \(I\), and \(0\) otherwise) that behaves exactly
like the decaying signal in \cref{lem:signal-spreads}. If \(I\) started out
strong enough, it therefore conquers the whole population within \(O(\log
n)\) time, with enough strength left over (more than \(52\log\threshold\)) to survive there for
a while afterward, which is what \cref{lem:ids-stay} needs.

\begin{lemmarep}\label{lem:id-spreads}
Let \(h\geq0\), and suppose that IDs and their strengths propagate as in
\(\UpdateIDs\), except that the cutoff \(52\log\threshold\) is replaced by \(h\): an
agent passes its ID on only if its strength exceeds \(h\). Suppose some agent
has an ID \(I\) with strength at least \(h+b\). Assume that during the next
\(5\log n\) parallel time, no agent holds an ID larger than \(I\), and no agent
holding \(I\) generates a new ID or changes its strength other than by this
rule. If \(b\geq62\log n+24\), then, with probability at least
\(1-1/n^{5/2}\), by the end of this interval every agent holds \(I\) with
strength more than \(h+b-(62\log n+24)\). Similarly, if the assumptions hold
for \(20\log n\) parallel time and \(b\geq242\log n+90\), then, with probability at
least \(1-1/n^{12}\), after \(20\log n\) parallel time every agent holds \(I\) with
strength more than \(h+b-(242\log n+90)\).
\end{lemmarep}

\begin{proof}
Define the auxiliary field
\[
    v.\var_I =
    \begin{cases}
        \max\{v.\strength-h,\,0\}, & \text{if }v.\id=I,\\
        0, & \text{otherwise,}
    \end{cases}
\]
so that initially some agent has \(\var_I\geq b\). Under the assumptions,
an agent holding \(I\) keeps it until its strength fades to \(0\), and an agent
not holding \(I\) can only obtain it from a partner holding it. We claim that
\(\var_I\) propagates as in \cref{lem:signal-spreads}: whenever two agents interact,
both end with the larger of their two previous values minus one (or \(0\)).
If one of the two agents holds \(I\) with \(\strength>h\), then the rule
leaves both agents holding \(I\) with the larger of the two agents' strengths
for \(I\) --- either by copying \(I\) and its strength to the other agent, or, if
both hold \(I\), by raising both strengths to the larger one --- and both
strengths then fade by one. Otherwise, both values are \(0\) before the
interaction and remain \(0\) after it, since neither agent passes \(I\) on and
strengths only decrease.

By \cref{lem:signal-spreads}, after \(5\log n\) parallel time, with
probability at least \(1-1/n^{5/2}\), every agent has
\(\var_I>b-(62\log n+24)\geq0\), so every agent carries \(I\) with strength
more than \(h+b-(62\log n+24)\). The second statement follows in the same way
from \cref{lem:signal-spreads-strong}.
\end{proof}

Dual to the spreading lemmas above: if a decaying signal (any
kind, not just \strength*\ --- \maxstrength*, \leaderStrength, etc.\ all
qualify) is capped at some value \(b\) everywhere and nothing regenerates
it, it must eventually decay away everywhere, and the time this takes grows
only linearly in how far it has to fall, not in \(n\). The proof, adapted
from Lemma~1 of Alistarh, Dudek, Kosowski, Soloveichik, and Uznański's
leak-detection paper~\cite{alistarh17detection}, tracks a potential function
that triples whenever the signal drops a level and shows it shrinks by a
constant fraction on average with each interaction, so it is exponentially
unlikely for the signal to still be alive once enough time has passed. This
is the general-purpose tool used throughout the paper to argue that a stale
signal gets out of the way once nothing is refreshing it.
\begin{observation}\label{lem:signals-fade-out}
Suppose that, at the beginning of an interval, no agent has \(\sig>b\), and
assume no new instances of this signal are generated during the interval.
Let \(c(n)\geq1\) be an integer. Then after \(2c(n)+14\log n\) parallel time,
with probability at least \(1-1/n^{12}\), no agent has \(\sig>b-c(n)\).
\end{observation}

\begin{proof}
For each integer \(i\geq1\), let \(S_i\) denote the set of agents with
\(\sig=b+1-i\); thus \(S_1\) corresponds to signal strength \(b\), \(S_2\) to
\(b-1\), and so on. Assign potential \(\Phi(S_i)=3^{-i}\) to an agent in
state \(S_i\), and potential \(0\) to agents with \(\sig\leq b-c(n)\). Let
\(\Phi_t\) be the total potential after \(t\) interactions. Since initially
no agent has \(\sig>b\), we have \(\Phi_0\leq n\).

Consider an interaction between agents in states \(S_i\) and \(S_j\). Since
no new signal is generated, the resulting signal strengths are at most one
less than the larger previous strength, so both agents move to level at
least \(\min(i,j)+1\). Hence their total new potential is at most
\[
    2\cdot3^{-(\min(i,j)+1)}=\frac23\cdot3^{-\min(i,j)}\leq\frac23\bigl(3^{-i}+3^{-j}\bigr),
\]
so the potential of the two interacting agents decreases by at least a
\(1/3\) fraction.

Each agent participates in the next interaction with probability \(2/n\).
Therefore,
\[
    \mathbb{E}[\Phi_t-\Phi_{t+1}\mid\Phi_t]\geq\sum_v\frac2n\cdot\frac13\Phi_t(v)=\frac{2}{3n}\Phi_t,
\]
equivalently \(\mathbb{E}[\Phi_{t+1}\mid\Phi_t]\leq(1-2/(3n))\Phi_t\). After
\(T\) interactions, \(\mathbb{E}[\Phi_T]\leq e^{-2T/(3n)}n\).

Set \(T=n(2c(n)+14\log n)\). If some agent has \(\sig>b-c(n)\), then
\(\Phi_T\geq3^{-c(n)}\), so by Markov's inequality,
\[
    \Pr{\exists v:v.\sig>b-c(n)}
    \leq
    3^{c(n)}\mathbb{E}[\Phi_T]
    \leq
    3^{c(n)}e^{-\frac23(2c(n)+14\log n)}n
    =
    e^{c(n)\ln3-\frac43c(n)}n^{1-\frac{28}{3\ln2}}.
\]
Since \(\ln3<4/3\) and \(1-28/(3\ln2)<-12\), this probability is at most
\(1/n^{12}\) for all sufficiently large \(n\).

Moreover, the same argument goes through with the constant \(14\) above
replaced by any larger constant \(K\): setting \(T=n(2c(n)+K\log n)\) gives,
by the identical computation,
\[
    \Pr{\exists v:v.\sig>b-c(n)}\leq e^{c(n)(\ln3-\frac43)}n^{1-\frac{2K}{3\ln2}},
\]
which is at most \(n^{-k}\) for any desired constant \(k\) by taking \(K\)
large enough. For instance, \(K=18\) gives failure probability at most
\(1/n^{16}\) for all sufficiently large \(n\), since \(1-2\cdot18/(3\ln2)<-16\).
\end{proof}

We can use the same idea as \cref{lem:ids-stay}, one level up. Patience values
recorded at different estimates do not interact, so we can follow the patience value at
a single estimate \(e\). When an agent with lagged estimate \(e\) generates an \id*\ at
threshold \(\threshold\), it sets \(\maxstrength[\threshold][e]\) to \(700\log\threshold+160\), the
largest value this field can have. In every interaction that processes \(\threshold\), the
field becomes, at both agents, the larger of their two values minus one (down to \(0\)),
and a later generation only raises it. So, once the new value has had time to spread
(\cref{lem:signal-spreads}), it is large everywhere, and ordinary decay cannot exhaust it
for a while. During that time it blocks every agent whose lagged estimate is at most \(e\).
\begin{observation}\label{lem:maxstrength-doesnt-fade}
Suppose that an agent with lagged estimate \(e\) generates an \(\id*\) at a threshold
\(\threshold\geq n\), and that every agent keeps its entry at \(\threshold\). Then, with
probability at least \(1-2/n^{5/2}\), from \(5\log n\) until \(5\log n+250\log\threshold\)
parallel time after the generation, every agent has \(\maxstrength[\threshold][e]>0\).
\end{observation}

\begin{proof}
After an interaction that processes \(\threshold\), both agents have
\(\maxstrength[\threshold][e]\) at least the larger of their two previous values minus one:
both take the larger value and decrease it by one, no value is discarded, and a
generation only raises the value. So, by \cref{lem:signal-spreads}, with probability at
least \(1-1/n^{5/2}\), every agent has
\(\maxstrength[\threshold][e]>(700\log\threshold+160)-(62\log n+24)\geq638\log\threshold+136\) after
\(5\log n\) parallel time, using \(n\leq\threshold\). An agent's value decreases by at most
\(1\) per interaction. By \cref{lem:interaction-concentration-scaled}, with \(d=750\),
\(c=12\), and \(\alpha=\log\threshold/\log n\geq1\), with probability at least \(1-2/n^{11}\),
every agent takes part in at most
\(2\alpha\bigl(250+\sqrt{3\cdot250\cdot12/2}\bigr)\log n<635\log\threshold\) interactions
during the following \(250\log\threshold\) parallel time. So the value stays positive
throughout. The failure probabilities add up to at most
\(1/n^{5/2}+2/n^{11}\leq2/n^{5/2}\).
\end{proof}

Next, we prove a different kind of bound than the spreading lemmas above: instead
of bounding how long a signal takes to reach everyone (or fade away), this
bounds how \emph{many} agents a single generation event could possibly have
reached by any given time, using only its strength. Each time the signal
hops to a new agent it loses at least one unit of strength, and a short
potential-function argument (doubling the potential every time strength
drops by one relative to the transmission threshold \(h\)) shows the
infected population can therefore at most double for every unit of strength
above \(h\) the signal started with. This is the tool used later
(\cref{lem:id-limited-sharing}) to argue that, even though a few \id*{}s might
collide or get generated unusually often, no single one can ever have
spread to too large a fraction of the population.

\begin{observation}\label{lem:signal-size-bound} %
Suppose a signal \(I\) is generated at a single agent with strength
\(k\geq h\), and suppose this signal is never refreshed or regenerated.
Suppose further that the signal can only be transmitted by agents with
strength strictly greater than \(h\): when an agent with strength \(s>h\)
transmits the signal, both agents receive strength at most \(s-1\), while
agents with strength at most \(h\) do not transmit the signal.

Then, at every time, at most \(2^{k-h}\) agents can have signal \(I\) as
descendants of this generation event.
\end{observation}

\begin{proof}
Define the potential \(\Phi_t=\sum_{v:\,v\text{ carries }I}2^{\max(v.\strength-h,0)}\).
Initially, only one agent carries \(I\), with strength \(k\), so
\(\Phi_0=2^{k-h}\).

We show that \(\Phi_t\) never increases. Consider an interaction involving
agents with signal strengths \(u\) and \(v\) (agents not carrying \(I\) are
treated as having strength \(0\)). If neither agent has strength greater
than \(h\), no transmission of \(I\) occurs, and the potential clearly does
not increase. Otherwise, let \(z=\max(u,v)>h\); after the interaction, both
agents receive strength at most \(z-1\), so their total new contribution to
the potential is at most \(2\cdot2^{(z-1)-h}=2^{z-h}\) --- exactly what the
agent with strength \(z\) alone contributed before the interaction. Hence
the total potential does not increase.

Therefore, for all times \(t\), \(\Phi_t\leq\Phi_0=2^{k-h}\). Since every
agent carrying \(I\) contributes at least \(1\) to \(\Phi_t\) (as
\(2^{\max(v.\strength-h,0)}\geq1\)), the number of agents carrying \(I\) is
at most \(2^{k-h}\).
\end{proof}

From this observation, we can show that any \id*\ string still alive at time \(T\) must have been
generated recently: since generated copies start with bounded strength
(\(114\log\threshold+24\)) and no one refreshes an \id*\ once it's out there,
\cref{lem:signals-fade-out} (in its strengthened form) guarantees that any
copy old enough --- more than \(210\log n+48\) parallel time old --- has
already decayed to strength \(0\) and is no longer held. So the only \id*{}s
that can possibly be seen at time \(T\) are ones generated within the last
\(210\log n+48\) parallel time, which is what lets \cref{lem:id-limited-sharing} below
restrict its attention to a bounded window when counting how many times any
one \id*\ string could have been generated.

\begin{lemmarep}\label{lem:id-limited-generation-overlap}
Suppose that \(\threshold^{64}<n\). If an agent holds an \id*\ string at \(\threshold\) after
\(210\log n+48\) parallel time, then, with probability at least \(1-1/n^{16}\), some agent
generated this string within this time.
\end{lemmarep}

\begin{proof}
Consider an ID string \(I\) that no agent generates during the first \(210\log n+48\)
parallel time. Then every copy of \(I\) during this time descends from copies present at
the start, and the \(\strength\) field for such copies only evolves by the decaying
epidemic rule. Generated copies have initial strength \(114\log\threshold+24\), and larger
strengths are discarded before they are used (see the start of this part), so initially
no copy has a larger strength.

Apply the strengthened form of \cref{lem:signals-fade-out} noted at the end
of its proof, with \(b=c(n)=114\log\threshold+24\) and \(K=18\), which gives failure
probability at most \(1/n^{16}\): after \(2(114\log\threshold+24)+18\log n\) parallel
time, no copy of \(I\) has positive strength, except with this probability.
Since \(\threshold^{64}<n\),
\(2(114\log\threshold+24)+18\log n\leq210\log n+48\). Thus, since an agent whose strength
is \(0\) holds no \id*, no agent holds \(I\) after \(210\log n+48\) parallel time, except
with probability at most \(1/n^{16}\).
\end{proof}

The ranges that \(\AttemptGenerateID\) draws \id*{}s from are arranged so that
an \id*\ records the estimate of the agent that generated it: \id*{}s
generated with a larger lagged estimate \(\estlag\) are always larger. This is what lets
\(\UpdateIDs\) give precedence to \id*{}s drawn from larger ranges, and what lets
\(\AdjustEstR\) check how large a range an \id*\ was drawn from, using only the
\id*\ itself.

\begin{observation}\label{lem:id-ranges}
Fix a threshold \(\threshold\). For an estimate \(e\) with \(\threshold\leq e^{1/64}\), let
\[
    \idlow(\threshold,e)=2^{25}\cdot2^{62\log\threshold}\cdot2^{\log e/\log\threshold}\cdot243\log e,
\]
so that an agent with \(\estlag=e\) draws its \(\id\) from
\([\idlow(\threshold,e),2\idlow(\threshold,e))\). These ranges are disjoint and
increase with \(e\). Hence an \id*\ generated at threshold \(\threshold\) is at least
\(\idlow(\threshold,e)\) if and only if the agent that generated it has
\(\estlag\geq e\) at that moment.
\end{observation}

\begin{proof}
Every estimate has the form \(2^{2^k}\). Let \(e<e'\) be consecutive estimates,
so that \(\log e'=2\log e\). Then
\[
    \frac{\idlow(\threshold,e')}{\idlow(\threshold,e)}
    =
    2^{(\log e'-\log e)/\log\threshold}\cdot\frac{\log e'}{\log e}
    =
    2^{\log e/\log\threshold}\cdot2
    \geq
    2,
\]
so every \id*\ in the range for \(e\) is smaller than every \id*\ in the range for
\(e'\). By induction, the ranges are disjoint and ordered by \(e\). Hence an \id*\
drawn for an estimate \(e''\geq e\) is at least \(\idlow(\threshold,e'')\geq\idlow(\threshold,e)\), and
one drawn for an estimate \(e''<e\) is less than \(2\idlow(\threshold,e'')\leq\idlow(\threshold,e)\).
\end{proof}

The protocol relies on a repeatedly generated \id*\ string
uniquely identifying its generation event, so this next lemma bounds the damage
if two unrelated agents ever happen to generate the very same string by
coincidence --- restricting attention to \id*{}s generated by agents with
\(\estlag\geq n\), since the check in \(\AdjustEstR\) (which requires
\(\id\) to be at least the lower end of the agent's own range,
see \cref{lem:id-ranges}) means only those \id*{}s can ever matter once
an agent's own \(\log\estr\)\ has reached \(\log n\). By
\cref{lem:id-limited-generation-overlap}, only \id*{}s generated in the last
\(210\log n+48\) parallel time can still be held, and this window contains only
polynomially many (\(\leq n^2\)) generation attempts; since the space of
possible \id*\ strings such a generation event draws from is
chosen large enough (using only that event's own generating agent's
\(\estlag\), which the \id*\ itself records --- never any other
agent's, at any other time), a Chernoff bound shows that, WHP, no single string is generated this way more than \(K\) times
in that window purely by chance. Combined with \cref{lem:signal-size-bound},
which caps how many agents any one generation event can reach, this means
no \id*\ string generated by an agent with \(\estlag\geq n\) --- even one produced by an
unlikely coincidence --- can ever be shared by more than \(n^{1-1/\log\threshold}\)
agents, a vanishing fraction of the population (since \(\log\threshold\geq64\) makes
\(n^{1-1/\log\threshold}/n=n^{-1/\log\threshold}\to0\)), far too few to be mistaken for a signal that
has genuinely spread everywhere.

\begin{lemmarep}\label{lem:id-limited-sharing}
Suppose \(\log\threshold\geq64\) and \(\threshold^{64}<n\). Then, with probability at least
\(1-1/n^3\), from \(210\log n+48\) until \(n^{11}\) parallel time, at most
\(n^{1-1/\log\threshold}\) agents carry the same \(\id*\) string generated by an agent with
\(\estlag\geq n\).
\end{lemmarep}

\begin{proof}
Fix a time \(T\in[210\log n+48,n^{11}]\). By
\cref{lem:id-limited-generation-overlap}, applied from time \(T-210\log n-48\geq0\), with
probability at least \(1-1/n^{16}\), every \(\id*\) held at time \(T\) is generated
during the window \((T-210\log n-48,\,T]\). Thus it suffices to bound how many times any
fixed \(\id*\) string can be generated by agents with \(\estlag\geq n\) during this window.

The window contains \(n(210\log n+48)\) interactions. Any generation event whose
generating agent had \(\estlag\geq n\) at that moment drew its \(\id*\) string from a space
of size at least
\begin{align*}
    \idlow(\threshold,\estlag)
    &=2^{62\log\threshold}\cdot2^{\log\estlag*/\log\threshold}\cdot2^{25}\cdot243\log\estlag*\\
    &\geq
    2^{62\log\threshold}\cdot n^{1/\log\threshold}\cdot2^{25}\cdot243\log n,
\end{align*}
since this expression is increasing in \(\log\estlag\); this bound depends only on that
event's own generating agent's \(\log\estlag\) at that moment, not on any other agent's
estimate at any other time.

For a fixed \(\id*\) string \(I\), let \(\mathbf{X}_I\) be the number of times \(I\) is
generated by an agent with \(\estlag\geq n\) during the window. Since each such event
draws independently from a space of at least this size, \(\mathbf{X}_I\) is
stochastically dominated by a binomial random variable with \(n(210\log n+48)\) trials,
each of which succeeds with probability at most one over this size. Hence, since
\(243\log n\geq210\log n+48\),
\[
    \mu_I:=\mathbb{E}[\mathbf{X}_I]\leq\frac{n(210\log n+48)}{2^{62\log\threshold}\cdot n^{1/\log\threshold}\cdot2^{25}\cdot243\log n}\leq\frac{n^{1-1/\log\threshold}}{2^{62\log\threshold+25}}.
\]

Define \(K=n^{1-1/\log\threshold}/2^{62\log\threshold+24}\), so that \(\mu_I\leq K/2\). Setting
\(\delta=K/\mu_I-1\geq1\), the Chernoff upper-tail bound gives
\[
    \Pr{\mathbf{X}_I\geq K}
    =
    \Pr{\mathbf{X}_I\geq(1+\delta)\mu_I}
    \leq
    \exp{-\delta\mu_I/3}
    =
    \exp{-(K-\mu_I)/3}
    \leq
    \exp{-K/6},
\]
using \(\mu_I\leq K/2\) in the last step.

We now lower-bound \(K\). Since \(\threshold^{64}<n\), we have
\(2^{62\log\threshold}<2^{(62/64)\log n}=n^{62/64}\); since \(\log\threshold\geq64\), we also have
\(n^{1/\log\threshold}\leq n^{1/64}\); and for sufficiently large \(n\), \(2^{24}\leq
n^{1/128}\). Therefore,
\[
    K=\frac{n}{2^{62\log\threshold}\cdot n^{1/\log\threshold}\cdot2^{24}}\geq n^{1-62/64-1/64-1/128}=n^{1/128}.
\]
Thus \(\Pr{\mathbf{X}_I\geq K}\leq e^{-n^{1/128}/6}\), which, since it is
superpolynomially small, is smaller than \(1/n^{18}\) for all sufficiently
large \(n\).

Now union-bound over the \(\id*\) strings that are actually generated in the
window. There are at most \(n(210\log n+48)\leq n^2\) such strings for sufficiently
large \(n\). Hence, with probability at least \(1-n^2\cdot(1/n^{18})=1-1/n^{16}\),
no \(\id*\) string is generated by agents with \(\estlag\geq n\) more than \(K\)
times during the window.

By \cref{lem:id-limited-generation-overlap}, all \(\ids\) held at time
\(T\) come from generation events in this window, and by \cref{lem:id-ranges},
all generation events of the same \(\id*\) string are by agents with the same
\(\estlag\). Therefore, at time \(T\),
each held \(\id*\) string \(I\) generated by an agent with \(\estlag\geq n\) is
associated with at most \(K\) generation events. By
\cref{lem:signal-size-bound}, applied with \(k=114\log\threshold+24\) (the initial
strength set by \(\AttemptGenerateID\)) and \(h=52\log\threshold\) (the strength threshold
\(\UpdateIDs\) requires to force propagation), each such event can infect at
most \(2^{k-h}=2^{62\log\threshold+24}\) agents. Therefore, the number of agents carrying
\(\id=I\) at time \(T\) is at most
\(K\cdot2^{62\log\threshold+24}=n^{1-1/\log\threshold}\).

Finally, take a union bound over the interaction times in \([210\log n+48,n^{11}]\);
this interval has length less than \(n^{11}\) parallel time, so it contains
fewer than \(n^{12}\) interactions. The per-time failure probability is at
most \(1/n^{16}+1/n^{16}=2/n^{16}\), so the total failure probability over
these \(n^{12}\) times is at most \(n^{12}\cdot(2/n^{16})=2/n^4\leq1/n^3\)
for \(n\geq2\).

Hence, with probability at least \(1-1/n^3\), at every time in \([210\log n+48,n^{11}]\),
at most \(n^{1-1/\log\threshold}\) agents carry the same \(\id*\) string generated by an
agent with \(\estlag\geq n\).
\end{proof}

The following lemma is the false-positive counterpart to \cref{lem:matches}: at a scale
\(\log\threshold\) too small to be the real order of \(\log n\), no \id*\ can genuinely
conquer the population, so \cref{lem:id-limited-sharing} guarantees every
\id*\ value generated by an agent with \(\estlag\geq n\) is held by only a tiny
(\(n^{1-1/\log\threshold}\)) fraction of agents at any time --- and, thanks to the
check in \(\AdjustEstR\) (which only accepts a saturated match counter whose \id*\
was generated by an agent with an estimate at least as large as the agent's own,
see \cref{lem:id-ranges}), those are the only \id*{}s that could ever cause a
spurious drop once \(\log\estr\) has reached \(\log n\). A random interaction
partner is therefore exceedingly unlikely (probability roughly
\(n^{-1/\log\threshold}\)) to happen to carry the same such \id*\ by pure coincidence, so
getting \(15\log\threshold\) matches in a row on one is astronomically unlikely, even
after accounting for every possible starting point over polynomially long
stretches of time. This is what justifies treating a saturated match
counter (paired with a large enough \id*) as reliable evidence that
\(\log\threshold\) is genuinely large enough, with no real risk of a false alarm.

\begin{lemmarep}\label{lem:matches-doesn't-increase}
Fix an integer \(\log\threshold\) with \(64\leq\log\threshold\) and \(\threshold^{64}<n\).
Then, with probability at least \(1-5/n^3\), from \(216\log n+48\) until \(2n^{10}\)
parallel time, no agent has \(\matches\geq15\log\threshold\) while holding an \id*\
generated by an agent with \(\estlag\geq n\).
\end{lemmarep}

\begin{proof}
By \cref{lem:id-limited-sharing}, with probability at least \(1-1/n^3\), at
every time in \([210\log n+48,n^{11}]\), at most \(n^{1-1/\log\threshold}\) agents
carry the same \id*\ string generated by an agent with \(\estlag\geq n\) at
threshold \(\threshold\). By \cref{lem:interaction-concentration-scaled}, with
\(d=6\), \(c=4\), and \(\alpha=1\), with probability at least \(1-2/n^3\), every
agent takes part in at least \(2(6-\sqrt{24})\log n>2\log n>15\log\threshold\)
interactions during \([210\log n+48,216\log n+48]\). Condition on both events.

Suppose that at some time \(t\) in the period, some agent has
\(\matches\geq15\log\threshold\) while holding such an \id*\ \(I\). Since
\(t\geq216\log n+48\), the agent's last \(15\log\threshold\) interactions before \(t\)
all happen after time \(210\log n+48\). By the protocol rules, each interaction
either raises \(\matches\) by at most one or sets it to \(0\): it is set to \(0\) on
a mismatch, when the agent generates a new \id*\ (at the end of the threshold's
step in \cref{protocol:update-estr}), and when the agent's entry at this
threshold is deleted. So if \(\matches\) was set to \(0\) in one of these
\(15\log\threshold\) interactions, the agent would have \(\matches<15\log\threshold\) at
time \(t\). Hence, in each of these interactions, the agent's \id*\ equaled its
partner's, and the agent did not generate. An interaction in which the two
\id*{}s match changes neither of them, so the agent held \(I\) in all of these
interactions, and so did each of its partners. (This argument does not need
\(\matches=0\) at any earlier time.)

In any single interaction, since at most \(n^{1-1/\log\threshold}\) agents (out of \(n\))
carry any fixed \(\id*\) value generated by an agent with \(\estlag\geq n\), the probability
that a uniformly random partner also carries that exact value is at most
\(n^{1-1/\log\threshold}/n=n^{-1/\log\threshold}\). Hence, starting from any fixed interaction, the
probability of \(15\log\threshold\) consecutive such matches is at most
\((n^{-1/\log\threshold})^{15\log\threshold}=n^{-15}\).

The interval \([210\log n+48,\,2n^{10}]\) has length at most \(2n^{10}\),
so it contains at most \(2n^{11}\) interactions, and a fixed agent has fewer than
\(2n^{11}\) windows of \(15\log\threshold\) consecutive interactions in it. By a union
bound over these windows, the probability that this agent ever has
\(\matches\geq15\log\threshold\) while holding such an \id*\ during the period is at
most \(2n^{11}\cdot n^{-15}=2n^{-4}\). Taking a further union bound over all \(n\)
agents, the probability that any agent ever does is at most \(2/n^3\).

Combining this with the failure probabilities of the two events above by a
union bound, the total failure probability is at most
\(1/n^3+2/n^3+2/n^3=5/n^3\).
\end{proof}

We now show the downward correction: within \(O(\log n)\) parallel time, every agent
has \(\estr<n^{128}\). We work at the threshold \(\threshold_0\) with
\(n\leq\threshold_0<n^{2}\). The proof of \cref{lem:estr-shrinks} follows the execution in
five steps.
\label{sec:estr-steps}
\begin{enumerate}
    \item \emph{A period without generations} (\cref{lem:estr-quiet}): some agent
    generates an \id*\ with a lagged estimate at least every agent's estimate
    (\cref{lem:estr-dominant}). The patience of the first generation with the largest
    estimate around this time blocks every agent for a while: its estimate is at least
    every agent's estimate, so from some time on it is also at least every agent's
    lagged estimate.
    \item \emph{Old \id*{}s fade} during this period (\cref{lem:estr-cleanup}), so
    afterward no agent holds an \id*.
    \item \emph{The patience of the generation with the largest estimate blocks every
    agent} again: we apply \cref{lem:estr-quiet} a second time.
    \item \emph{The largest \id*\ generated just after it spreads} to every agent.
    \item \emph{It stays, every match counter at \(\threshold_0\) saturates, and every
    agent passes the check} and drops to \(\estr\leq\threshold_0^{64}<n^{128}\).
\end{enumerate}
This part contains what the steps use, including \cref{lem:estr-cleanup} (old values
fade, used in Step~2 and in \cref{lem:estr-dominant}), \cref{lem:estr-dominant} (used in
\cref{lem:estr-quiet}), and \cref{lem:estr-quiet} (used in Steps~1 and~3); the steps
themselves are in the proof of \cref{lem:estr-shrinks}.
Each of these lemmas starts at an arbitrary time; the proof of \cref{lem:estr-shrinks} applies it
when the step begins. Two difficulties shape the steps: values set before the steps
begin can interfere (Steps~1 and~2), and the largest estimate can decrease during the
argument, for example when a threshold above \(\threshold_0\) saturates first
(\cref{lem:estr-dominant} and Step~3). The patience array, the lagged estimate, and the
order of the steps in \cref{protocol:update-estr} are designed for both. In particular,
a lagged estimate stays high for longer than any patience lasts, so patience that blocks
an agent whose estimate was the largest was created by a generation whose estimate is at
least that largest estimate (\cref{lem:estr-dominant}). Before the steps, we state some
basic properties of the lagged estimate and of patience.

\paragraph*{Notation for the rest of this part.} Unless
noted otherwise, \id, \strength, \matches, patience values, and lagged estimates are
those at \(\threshold_0\). Let \(M(t)\) be the largest \(\estr\) at time \(t\). A \emph{generation} is an execution of
\(\AttemptGenerateID\) at \(\threshold_0\) that generates an \id*. Its \emph{estimate} is the
generator's \(\estlag\) at that moment. So its \id*\ lies in
\([\idlow(\threshold_0,e),2\idlow(\threshold_0,e))\) (\cref{lem:id-ranges}), and its patience
is recorded at \(e\). An agent \emph{holds} an \id*\ \(I\) if its
\id\ at \(\threshold_0\) equals \(I\). A \emph{reset} is a time at which every agent has
\(\estr<n^{128}\). By \cref{lem:estr-holds-below}, applied from that time, this
then persists. A new \id*\ at \(\threshold_0\) has strength \(114\log\threshold_0+24\), and
its generator sets its patience at its estimate to \(700\log\threshold_0+160\).

By \cref{lem:estr-floor}, an estimate of at least \(n\) never drops below \(n\) again after
time \(224\log n+48\). Together with the entries kept up to \(\estr^{2}\), this means every agent keeps
its entry at \(\threshold_0\leq n^{2}\), so no layer state at \(\threshold_0\) is lost.

\paragraph*{Basic properties.} The next observations state the basic properties of the
lagged estimate and of patience.

\begin{observation}\label{lem:estr-lag}
Suppose that every agent has an entry at \(\threshold_0\), and that \(M\geq n^{128}\)
throughout an interval of length at most
\(n^{10}\). Then, with probability at least \(1-2/n^3\), throughout the interval:
\begin{enumerate}
    \item \(M\) never increases;
    \item For any $f$, an agent that has \(\estr\geq f\) keeps \(\estlag\geq f\) for the next
    \(1500\log\threshold_0+320\) parallel time;
    \item if \(f\) is at least every agent's \(\estr\) at some moment, then from
    \(2000\log\threshold_0+420\) parallel time after that moment on, every agent has
    \(\estlag\leq f\).
\end{enumerate}
\end{observation}

\begin{proof}
We work on the event, from the proof of \cref{lem:estr-holds-below}, that no sample
of \(\RG\) is at least \(32\log n\); it fails with probability at most \(1/n^3\). Then an
upward correction sets \(\estr<n^{64}\).
By \cref{protocol:lagged-estimate}, an agent's \(\estlag[\threshold_0]\) is the largest
estimate that it has now or had during its last \(H_{\threshold_0}=3500\log\threshold_0+736\) interactions: a recorded estimate is
deleted only if a later estimate is at least as large, or if it is older than
\(H_{\estr^{2}}\geq H_{\threshold_0}\), since the agent has an entry at \(\threshold_0\leq\estr^{2}\).
By \cref{lem:interaction-concentration-scaled} with \(c=16\), and a union bound over the at
most \(n^{11}+1\) windows that start at an interaction of the interval, with probability at
least \(1-6/n^4\), every agent takes part in fewer than \(H_{\threshold_0}\) interactions within every
window of \(1500\log\threshold_0+320\) parallel time, and in at least \(H_{\threshold_0}\)
interactions within every window of \(2000\log\threshold_0+420\) parallel time. For the
first, take \(d=(1500\log\threshold_0+320)/\log n\geq1500\):
\(2(1+\sqrt{24/1500})(1500\log\threshold_0+320)<2.3(1500\log\threshold_0+320)\leq H_{\threshold_0}\).
For the second, take \(d=(2000\log\threshold_0+420)/\log n\geq2000\):
\(2(1-\sqrt{16/2000})(2000\log\threshold_0+420)\geq1.82(2000\log\threshold_0+420)\geq H_{\threshold_0}\).
(1) The max step and downward corrections never raise \(M\), and an upward
correction stays below \(n^{64}<M\).
(2) Let \(v\) have \(\estr\geq f\) at time \(t\). Until its next interaction, this estimate
is its current one. In that interaction, its estimate after the max step is at least \(f\),
and it stays in the window until \(H_{\threshold_0}\) more of the agent's interactions have passed. So
\(v.\estlag\geq f\) at every moment of \([t,\,t+1500\log\threshold_0+320)\).
(3) By~(1), from \(t_1\) on, every estimate that an agent has is at most \(M(t_1)\leq f\).
So, once an agent has taken part in \(H_{\threshold_0}\) interactions after \(t_1\), its \(\estlag\) is at
most \(f\), and it stays so.
\end{proof}

\begin{observation}\label{lem:estr-holders}
Every agent holding an \id*\ \(I\) with estimate \(e_I\) has
\(\maxstrength[\threshold_0][e_I]\geq\strength+586\log\threshold_0+136>0\). So it does not generate at
\(\threshold_0\) while its \(\estlag\leq e_I\).
\end{observation}

\begin{proof}
By induction over interactions; patience values at other estimates do not interfere.
The bound holds at generation, where the two values are \(700\log\threshold_0+160\) and
\(114\log\threshold_0+24\). When an agent
copies \(I\) in \(\UpdateIDs\), it copies the sender's strength. In \(\UpdatePatience\),
in the same interaction, its \(\maxstrength[\threshold_0][e_I]\) becomes at least the sender's
value. Both values then lose \(1\). When two holders meet, both take the larger strength
and the larger \(\maxstrength[\threshold_0][e_I]\), and
\(\max(p_1,p_2)-\max(s_1,s_2)\geq\min(p_1-s_1,p_2-s_2)\). In any other interaction, a
holder's strength drops by exactly \(1\), and its \(\maxstrength[\threshold_0][e_I]\) by at
most \(1\). A holder has \(\strength\geq1\).
\end{proof}

\paragraph*{Old values fade.}

\begin{lemma}\label{lem:estr-cleanup}
Suppose that every agent keeps its entry at \(\threshold_0\). Then, with probability at least
\(1-2/n^{12}\): (a) after \(228\log\threshold_0+14\log n+48\) parallel time, and from then on,
every \id*\ held at \(\threshold_0\) is the \id*\ of a generation since the start; (b) after
\(1400\log\threshold_0+14\log n+320\) parallel time, and from then on, every positive patience
value at \(\threshold_0\) is recorded at an estimate at which some agent has generated an \id*\
since the start.
\end{lemma}

\begin{proof}
(a) Let a field equal an agent's strength at \(\threshold_0\) if no agent has generated its
\id*\ value since the start, and \(0\) otherwise. It is initially at most
\(114\log\threshold_0+24\), and it follows the rule of \cref{lem:signals-fade-out} with no new
instances. So, by \cref{lem:signals-fade-out} with \(b=c(n)=114\log\threshold_0+24\), it is
\(0\) after \(2(114\log\threshold_0+24)+14\log n=228\log\threshold_0+14\log n+48\) parallel time.
(b) Let a field equal an agent's largest patience value at \(\threshold_0\) among the
estimates at which no agent has generated an \id*\ since the start, and \(0\) if there is
none. It is initially at most \(700\log\threshold_0+160\). In an interaction, at each of these
estimates, both agents take the larger of their two values minus one, so the field becomes
at most the larger of their two values minus one; a discard or a deleted entry only lowers
it, and so does a generation, which removes its estimate from the set. So the field has no
new instances, and, by \cref{lem:signals-fade-out} with \(b=c(n)=700\log\threshold_0+160\), it is
\(0\) after \(2(700\log\threshold_0+160)+14\log n=1400\log\threshold_0+14\log n+320\) parallel time.

In both cases, the field stays \(0\) from then on, since it has no new instances.
\end{proof}

\paragraph*{A generation with a large estimate.} The agent with the largest estimate
keeps a lagged estimate at least every agent's estimate for longer than any patience
lasts. So, once the patience left from before has faded, this agent either generates an
\id*\ with such a lagged estimate itself or is blocked by the patience of such a
generation.

\begin{lemma}\label{lem:estr-dominant}
Suppose that every agent keeps its entry at \(\threshold_0\), and that \(M\geq n^{128}\) during
the next \(1400\log\threshold_0+16\log n+320\) parallel time. Then, with probability at least
\(1-4/n^3\), some generation during this time has an estimate at least every agent's
initial \(\estr\).
\end{lemma}

\begin{proof}
We use \cref{lem:estr-lag} on the interval of the lemma; \cref{lem:estr-cleanup}(b);
\cref{lem:everyone-interacts-once}, applied after \(1400\log\threshold_0+14\log n+320\)
parallel time. Their failure probabilities add up to at most
\(2/n^3+2/n^{12}+1/n^3\leq4/n^3\).

Let \(v\) be an agent whose initial \(\estr\) is the largest. By \cref{lem:estr-lag}, \(v\)
keeps \(\estlag\) at least this value for \(1500\log\threshold_0+320\) parallel time, longer
than the interval of the lemma, since \(100\log\threshold_0>16\log n\). So any generation by
\(v\) during the interval of the lemma has an estimate at least every agent's initial
\(\estr\). By \cref{lem:everyone-interacts-once}, \(v\) interacts at some time \(t\) during
the last \(2\log n\) of the interval, which is at least
\(1400\log\threshold_0+14\log n+320\) after the start. Since
\(\threshold_0^{64}<n^{128}\leq v.\estlag\), in that interaction \(v\) generates, unless
after \(\UpdatePatience\) it has a positive patience value at an estimate
\(f\geq v.\estlag\). In that case, by \cref{lem:estr-cleanup}(b), some agent has generated an
\id*\ at the estimate \(f\) since the start, and before \(t\). The estimate
\(f\geq v.\estlag\) of this generation is at least every agent's initial \(\estr\). Either way,
some generation during the interval of the lemma has such an estimate.
\end{proof}

\paragraph*{A period without generations.} Consider the first generation with the
largest estimate during a long enough interval. By \cref{lem:estr-dominant}, its estimate
is at least every agent's estimate at the start, so it comes early in the interval. Its
patience then blocks every agent whose lagged estimate is at most its estimate, and an
agent with a larger lagged estimate does not generate either, since that would
contradict the choice of the generation.

\begin{lemma}\label{lem:estr-quiet}
Suppose that every agent keeps its entry at \(\threshold_0\), and that \(M\geq n^{128}\) during
the next \(2250\log\threshold_0+5\log n+420\) parallel time. Then, with probability at least
\(1-2\cdot10^4\log n/n^{3/2}\), some generation occurs during this time, and the first
generation \(X\) during it with the largest estimate \(e_X\) satisfies: \(e_X\) is at least
every agent's initial \(\estr\); \(X\) occurs within \(2000\log\threshold_0+420\) parallel time;
and no agent generates from \(5\log n\) until \(5\log n+250\log\threshold_0\) parallel time after
\(X\).
\end{lemma}

\begin{proof}
We use \cref{lem:estr-lag} on the interval of the lemma; \cref{lem:estr-dominant}; and
\cref{lem:maxstrength-doesnt-fade}, applied to each of the at most
\(2n(2250\log\threshold_0+5\log n+420)\) generations during this interval. Using \(\threshold_0<n^{2}\), their failure
probabilities add up to at most
\(2/n^3+4/n^3+4(4505\log n+420)/n^{3/2}\leq2\cdot10^4\log n/n^{3/2}\).

By \cref{lem:estr-dominant}, some generation \(G\) during the first
\(1400\log\threshold_0+16\log n+320\) parallel time has an estimate \(e'\) that is at least
every agent's initial \(\estr\). So \(X\) exists, and \(e_X\geq e'\). By
\cref{lem:estr-lag}, every agent has \(\estlag\leq e'\) after
\(2000\log\threshold_0+420\) parallel time, so no generation from then on has an estimate
above \(e'\). If \(e_X>e'\), it follows that \(X\) occurs within
\(2000\log\threshold_0+420\) parallel time. If \(e_X=e'\), then \(G\) also has the largest
estimate, so \(X\) occurs no later than \(G\), within
\(1400\log\threshold_0+16\log n+320<2000\log\threshold_0+420\) parallel time, since
\(\threshold_0\geq n\).

When \(X\) is generated, its generator sets patience \(700\log\threshold_0+160\) at
\(e_X\). By
\cref{lem:maxstrength-doesnt-fade}, every agent has a positive patience value at \(e_X\) from
\(5\log n\) until \(5\log n+250\log\threshold_0\) parallel time after \(X\), which lies in the
interval of the lemma since \(X\) occurs within \(2000\log\threshold_0+420\) parallel time. An agent with \(\estlag\leq e_X\)
and positive patience at \(e_X\) does not generate. An agent with \(\estlag>e_X\) does not
generate either: its generation would occur during the interval of the lemma and have
an estimate above \(e_X\), contradicting the choice of \(X\).
\end{proof}

\subsection{Leader election}
\label{app:support-le}

Throughout, we consider a period of at most \(2n^{10}\) parallel time during
which every agent has \(n\leq\estr<n^{128}\); by \cref{lem:estr-bounds},
this holds after \(O(\log n)\) parallel time, for the next \(n^{10}\) parallel
time. Each lemma below starts at an arbitrary time in the period, and we use a lemma
only for times in the period. All statements are for
sufficiently large \(n\); for example, we use \(242\log n+90\leq250\log n\). We
did not try to optimize the constants.

We do not keep track of the estimates with which values were assigned. Instead,
we use worst-case bounds. Every estimate has the form \(2^{2^k}\) (see the proof
of \cref{lem:id-ranges}), so \(\log\estr\) is a power of two in
\([\log n,128\log n)\), and the values of \(\log\estr\) at any two agents, at any
two times in the period, differ by a factor of at most \(64\). Hence:
\begin{itemize}
    \item A generation assigns strength \(300\log\estr<38400\log n\) and patience
    \(200000\log\estr\), which is at least \(200000\log n\) and less than
    \(25600000\log n\).
    \item No agent discards a strength or patience that \emph{comes from a
    generation during the period}, that is, a value that a generation during the
    period assigned and that has since only been copied and decreased. Such a
    value is at most \(64\) times what the agent's own estimate assigns.
    Likewise, no agent discards an ID that a generation during the period
    assigned, since it is at most \((\estr')^{5}\leq\estr^{320}\), where
    \(\estr'\) is the generating agent's estimate.
    \item A leader's \(\myleaderid\) that was not generated during the period may
    be discarded. This only matters through the check in
    \cref{protocol:promote-and-demote}, where \(\myleaderid=-1\) acts like an ID
    that no agent holds, and the lemmas below rely on a leader's
    \(\myleaderid\) only when that leader generated it during the period.
\end{itemize}

We say that an agent \emph{holds} an ID if its \(\leaderid\) equals it. We reuse
the following tools from the analysis of \(\log\estr\) (\cref{app:support-estr}):
\cref{lem:interaction-concentration-scaled} (how many interactions an agent
has), \cref{lem:everyone-interacts-once}, \cref{lem:signal-spreads-strong} (a
decaying signal spreads), \cref{lem:id-spreads} (the largest ID spreads; we use
it with cutoff \(h=0\)), and \cref{lem:signals-fade-out} (a signal that nobody
refreshes fades). We always apply \cref{lem:interaction-concentration-scaled}
with \(c=13\), so each use fails with probability at most \(2/n^{12}\); for
example, during any \(20\log n\) parallel time, every agent has fewer than
\(2(20+\sqrt{390})\log n<80\log n\) interactions. We apply \cref{lem:signals-fade-out}
to patience or to strength only over a time during which no agent generates an ID, so
that the field has no new instances. We often apply these tools from a time that
depends on the execution, such as the first generation after a given time. This is
allowed, since the scheduler's choices after such a time are independent of
everything before it.

\subsubsection*{Distinct IDs}

A new ID is drawn from at least \(n^5\) values, so it almost never repeats an ID
that is already around.

\begin{observation}\label{lem:le-distinct}
During an interval of \(t\geq1\) parallel time, with probability at least
\(1-6t^2/n^3\), every ID generated during the interval differs from every ID
generated earlier in the interval and from every agent's \(\myleaderid\) at the
start of the interval.
\end{observation}

\begin{proof}
At most two IDs are generated per interaction, so at most \(2tn\) during the
interval. So each new ID must avoid at most \(n+2tn\leq3tn\) values. It is
uniformly random among \((\estr)^5\geq n^5\) values, independently of the past, so
it equals one of them with probability at most \(3tn/n^5\). A union bound over the
at most \(2tn\) generations gives failure probability at most
\(6t^2n^2/n^5=6t^2/n^3\).
\end{proof}

\subsubsection*{Removing values left by the adversary}

The adversary may start the protocol with arbitrary values in the
leader-election fields. Old strengths and patiences disappear in two steps. First,
every agent discards values above \(64\) times its own full values before using them
(\cref{par:discard}). Such a value never affects the execution, so we assume that
initially every strength is at most \(64\cdot300\log\estr<2457600\log n\) and every
patience is at most \(64\cdot200000\log\estr<1638400000\log n\); here \(\estr\) is the
agent's estimate when it checks the value, which is in the period. The remaining old
values are never created again, so they fade
(\cref{lem:signals-fade-out}), as in the \(\log\estr\) layer (\cref{lem:id-limited-generation-overlap}). We do not need to remove old IDs here:
\cref{lem:le-clears} below shows that after any generation, every ID fades,
however strong it was. Nor do we need to bound \(\quietTimer\): a large
\(\quietTimer\) only makes a follower become a leader early.

\begin{lemma}\label{lem:le-cleanup}
With probability at least \(1-2/n^{12}\), within \(3.3\cdot10^9\log n\) parallel
time, every positive strength and patience comes from a generation during the
period. This keeps holding until the end of the period.
\end{lemma}

\begin{proof}
As noted above, initially every strength is less than \(2457600\log n\) and every
patience is less than \(1638400000\log n\).

Consider the field equal to an agent's patience if this patience does not come
from a generation during the period, and \(0\) otherwise. (If two agents with
equal patiences interact, we say that the result comes from a generation if one
of the two patiences does.) This field has no new instances: after an
interaction, both agents have the larger of their two previous patiences minus
one, which comes from wherever that larger patience comes from; a generation
gives the agent a patience that comes from a generation; and a discard sets the
patience to \(0\). By \cref{lem:signals-fade-out}, applied from the start
with \(b=c(n)=1638400000\log n\), with probability at least \(1-1/n^{12}\), this
field is \(0\) everywhere after another \(3276800014\log n\) parallel time. The
same argument, with \(b=c(n)=2457600\log n\), applies to strength: an agent that
copies an ID also copies its strength. In total, this takes at most
\(3276800014\log n<3.3\cdot10^9\log n\) parallel time, and the failure
probability is at most \(2/n^{12}\).

Afterward, the conclusion keeps holding, since every new value is assigned by a
generation or copied from an existing value.
\end{proof}

In
\cref{lem:le-leader-appears,lem:le-generates,lem:le-clears,lem:le-spreads,lem:le-no-promotion},
and in the main lemmas \cref{lem:le-elected,lem:le-holds}, we assume that the
conclusion of \cref{lem:le-cleanup} holds throughout.
Then, as noted above, no strength, patience, or held ID is discarded (an ID held
with a strength that comes from a generation is that generation's ID), every
strength is less than
\(38400\log n\), and every patience is less than \(25600000\log n\). The
following facts also hold.
\begin{itemize}
    \item Patience satisfies the hypothesis of \cref{lem:signal-spreads-strong}:
    after an interaction, both agents have at least the larger of their two
    previous patiences minus one, and a generation only increases patience, since
    a leader generates an ID only when its patience is \(0\).
    \item An agent with strength \(0\) holds no ID, since
    \cref{protocol:update-leader-signals} sets \(\leaderid\gets-1\) when the
    strength reaches \(0\).
    \item An agent generates an ID or becomes a leader only in an interaction in
    which its patience is \(0\) after \(\UpdateLeaderSignals\). This step decreases
    patience by at most one, and nothing else decreases it. So an agent with
    patience \(p\) at some time neither generates an ID nor becomes a leader
    during its next \(p-1\) interactions.
    \item Every leader has positive patience. Indeed, an agent that is a leader at
    the end of an interaction is a leader when \(\AttemptGenerateLeaderID\) runs,
    at the end of the interaction; if its patience is \(0\) at that point, it
    generates an ID, which gives it positive patience.
\end{itemize}

\subsubsection*{Generating IDs}

If there is no leader, then no agent generates an ID, so every patience and
every strength fades. Then every follower counts its interactions in
\(\quietTimer\), and soon one of them becomes a leader. In other words, the
population is never without a leader for long.

\begin{lemma}\label{lem:le-leader-appears}
With probability at least \(1-4/n^{12}\), within \(5.2\cdot10^{7}\log n\) parallel time,
some agent is a leader.
\end{lemma}

\begin{proof}
Suppose that no agent is a leader during the first \(5.2\cdot10^{7}\log n\) parallel
time. Then no agent generates an ID, since an agent that generates an ID is a
leader at the end of that interaction. So patience and strength have no new
instances, and, by \cref{lem:signals-fade-out}, applied to both, with
\(b=c(n)=25600000\log n\) and \(b=c(n)=38400\log n\), with probability at least
\(1-2/n^{12}\), after \(5.13\cdot10^7\log n\) parallel time, every agent has patience \(0\)
and strength \(0\), and so holds no ID. From then on, every interaction of an agent
increases its \(\quietTimer\) by one. By
\cref{lem:interaction-concentration-scaled} with \(d=130000\), with probability
at least \(1-2/n^{12}\), every agent has more than
\(2(130000-1300)\log n>256000\log n\) interactions during the next
\(130000\log n\) parallel time. Since \(2000\log\estr<256000\log n\), some
follower's \(\quietTimer\) reaches \(2000\log\estr\) during this time, and it
becomes a leader. Since it holds no ID, it does not step down, so it is a leader
at the end of this interaction. This contradicts our assumption, since
\(5.13\cdot10^7\log n+130000\log n<5.2\cdot10^{7}\log n\).
\end{proof}

Conversely, if no agent generates an ID, then patience fades everywhere, so
there is no leader, since every leader has positive patience. By
\cref{lem:le-leader-appears}, this cannot last long.

\begin{lemma}\label{lem:le-generates}
With probability at least \(1-5/n^{12}\), within \(1.1\cdot10^8\log n\) parallel
time, some agent generates an ID.
\end{lemma}

\begin{proof}
Suppose that no agent generates an ID during the first \(1.1\cdot10^8\log n\)
parallel time. Then patience has no new instances, so, by
\cref{lem:signals-fade-out}, with \(b=c(n)=25600000\log n\), with probability at
least \(1-1/n^{12}\), every agent has patience \(0\) after \(5.13\cdot10^7\log n\) parallel
time. So from then until
\(1.1\cdot10^8\log n\) parallel time have passed, every agent has patience \(0\), and since
every leader has positive patience, no agent is a leader. But by
\cref{lem:le-leader-appears}, applied from then, with probability at least
\(1-4/n^{12}\), some agent is a leader within another \(5.2\cdot10^{7}\log n\) parallel
time, and \(5.13\cdot10^7\log n+5.2\cdot10^{7}\log n<1.1\cdot10^8\log n\), a contradiction.
\end{proof}

As in the \(\log\estr\) layer (\cref{lem:maxstrength-doesnt-fade}), the patience
given to a new ID soon reaches every agent, and it is large enough that no agent
uses it up for a long time. Until then, no agent generates an ID or becomes a
leader. Since no ID is generated in the meantime, every ID fades, however strong
it was.

\begin{lemma}\label{lem:le-clears}
If some agent generates an ID, then, with probability at least
\(1-4/n^{12}\), after \(80000\log n\) parallel time, no agent holds an ID.
\end{lemma}

\begin{proof}
The agent that generates the ID gets patience
\(200000\log\estr\geq200000\log n\). By \cref{lem:signal-spreads-strong}, with
probability at least \(1-1/n^{12}\), after \(20\log n\) parallel time, every agent has
patience more than \(200000\log n-250\log n>199000\log n\). By
\cref{lem:interaction-concentration-scaled} with \(d=80000\), with probability at
least \(1-2/n^{12}\), every agent has fewer than
\(2(80000+\sqrt{1560000})\log n<162500\log n\) interactions during the next
\(80000\log n\) parallel time. So no agent generates an ID from then until
\(80000\log n\) parallel time after the generation.

Every strength is less than \(38400\log n\). Since no ID is generated from
\(20\log n\) until \(80000\log n\) parallel time after the generation, strength has no new
instances during this time. So, by \cref{lem:signals-fade-out}, applied after
\(20\log n\) parallel time with \(b=c(n)=38400\log n\), with probability at least
\(1-1/n^{12}\), every agent has strength \(0\) after another \(76814\log n\) parallel time,
and \(20\log n+76814\log n<80000\log n\). So after \(80000\log n\) parallel time, every agent
has strength \(0\) and holds no ID. The failure probabilities add up to at most \(4/n^{12}\).
\end{proof}

\subsubsection*{Spreading an ID}

Suppose that no ID is held when some agent generates one. Its patience soon reaches
every agent, so no agent generates an ID for a while after the first
\(20\log n\) parallel time. As in the \(\log\estr\) layer, the IDs generated during
these \(20\log n\) compete, and the largest of them reaches every agent
(\cref{lem:id-spreads}). This largest ID is either the first one or one generated
shortly after it.

\begin{lemma}\label{lem:le-spreads}
Suppose that some agent generates an ID while no agent holds one. Then, with
probability at least \(1-1/(2n^2)\), the largest ID generated during the next
\(20\log n\) parallel time, this one included, is the largest ID held during the next
\(40\log n\) parallel time, and every agent holds it \(20\log n\) parallel time after it
is generated.
\end{lemma}

\begin{proof}
\emph{Events.} We use \cref{lem:signal-spreads-strong} from the first generation;
\cref{lem:interaction-concentration-scaled} for the \(20\log n\) parallel time that
follows the first \(20\log n\); and \cref{lem:le-distinct} for the first \(20\log n\).
For each agent \(u\) that generates an ID during the first \(20\log n\) parallel time,
let \(t_u\) be the time of its first such generation; we use
\cref{lem:interaction-concentration-scaled} for \([t_u,t_u+20\log n]\) and
\cref{lem:id-spreads} from time \(t_u\). These fail with probability at most
\(3/n^{12}+2400\log^2n/n^3+3n/n^{12}\leq1/(2n^2)\).

\emph{Which IDs are held.} The first generation gives its generator patience at least
\(200000\log n\). So, after \(20\log n\) parallel time, every agent has patience more
than \(199000\log n\), and during the next \(20\log n\) parallel time, it has fewer than
\(80\log n\) interactions; so no agent generates an ID during this time. Each agent
\(u\) generates at most one ID during the first \(20\log n\) parallel time, since after
time \(t_u\), it has patience at least \(200000\log n\) and fewer than \(80\log n\)
interactions during \([t_u,t_u+20\log n]\). Since no agent holds an ID just before the
first generation, every ID held during the first \(40\log n\) parallel time is one of
those generated during the first \(20\log n\). By \cref{lem:le-distinct}, these IDs are
distinct, and none of them is an agent's \(\myleaderid\) when the first one is
generated. Let \(x\) be the largest of them, and let \(\aw\) be the agent that generates
it. So \(x\) is the largest ID held
during the first \(40\log n\) parallel time.

\emph{The ID \(x\) reaches every agent.} We apply \cref{lem:id-spreads} with \(h=0\)
from time \(t_\aw\); the interval \([t_\aw,t_\aw+20\log n]\) lies in the first \(40\log n\) parallel
time. During it, no agent holds an ID larger than \(x\), and no value is discarded.
Moreover, no agent that holds \(x\) generates a new ID: \(\aw\) does not, as shown
above; a different leader that holds \(x\) steps down before it could, since \(x\) is
not its \(\myleaderid\) (which is \(-1\), its value when the first ID is generated, or an
ID it generates) and \(\PromoteAndDemote\) runs before \(\AttemptGenerateLeaderID\); and
a follower that holds \(x\) and becomes a leader steps down in the same interaction.
Since \(\aw\) gives \(x\) strength \(300\log\aw.\estr\geq242\log n+90\), every agent holds
\(x\) at time \(t_\aw+20\log n\).
\end{proof}

\subsubsection*{Holding}

A follower becomes a leader only after \(2000\log\estr\geq2000\log n\)
interactions in a row without patience, which take more than \(600\log n\)
parallel time. While some agent is a leader, this cannot happen, since the
leader's generations keep resetting the followers' \(\quietTimer\). More
precisely, if an agent has no patience, then shortly before, no agent had much
(\cref{lem:signal-spreads-strong}). Unless some agent generates an ID, which
gives patience back to every agent, patience then fades everywhere
(\cref{lem:signals-fade-out}), and then there is no leader, since every leader
has positive patience.

\begin{lemma}\label{lem:le-no-promotion}
With probability at least \(1-1/(2n^2)\), the following holds until the end of the
period. If an agent has positive patience at some time \(t_1\) and becomes a
leader at a later time \(t_2\), then at some time in \([t_1,t_2]\), no agent is a
leader.
\end{lemma}

In other words, as long as some agent is a leader, no agent that has patience
becomes a leader.

\begin{proof}
Consider the times in the period that are multiples of \(20\log n\); there are at
most \(n^{10}/(10\log n)+1\) of them. For each such time \(s\), we use the following
events. (We use (b) and (c) only when the times they refer to are in the period.)
\begin{enumerate}
    \item[(a)] By \cref{lem:interaction-concentration-scaled} with \(d=600\), every
    agent has fewer than \(2(600+\sqrt{11700})\log n<1500\log n\) interactions
    during \([s,s+600\log n]\).
    \item[(b)] By \cref{lem:signal-spreads-strong}, if some agent has patience at
    least \(250\log n\) at time \(s\), then every agent has positive patience at
    time \(s+20\log n\).
    \item[(c)] By \cref{lem:signals-fade-out}, applied at time \(s\) to patience, with
    \(b=c(n)=250\log n\): if every agent has patience less than \(250\log n\) at time
    \(s\), and no agent generates an ID during \([s,s+514\log n]\), then every agent has
    patience \(0\) at time \(s+514\log n\).
\end{enumerate}
For each \(s\), these fail with probability at most \(4/n^{12}\), so all of them
hold except with probability at most
\(4(n^{10}/(10\log n)+1)/n^{12}\leq1/(2n^2)\).

Suppose that an agent \(f\) has positive patience at time \(t_1\) and becomes a
leader at time \(t_2>t_1\). To become a leader, \(f\) needs
\(2000\log f.\estr\geq2000\log n\) interactions in a row in which it is a follower
with patience \(0\), so it has patience \(0\) from the first of these interactions
until time \(t_2\). Since \(f\) has positive patience at time \(t_1\), its last
interaction before \(t_1\) reset its \(\quietTimer\) to \(0\), so all of these
interactions are after \(t_1\). Let \(a\) be the time of the first of them, and let
\(s\) be the last of our times at or before \(a\), so \(a<s+20\log n\). By (a),
these interactions do not all happen during \([s,s+600\log n]\), so
\(t_2>s+600\log n\), and \(f\) has patience \(0\) throughout
\([s+20\log n,s+600\log n]\). By (b), every agent has patience less than
\(250\log n\) at time \(s\).

Suppose first that some agent \(u\) generates an ID at a time
\(g\in[s,s+514\log n]\), and let \(s'\) be the first of our times at or after
\(g\), so \(s'\leq s+534\log n\). After generating, \(u\) has patience at least
\(200000\log n\), and by (a), it has fewer than \(1500\log n\) interactions during
\([g,s']\), so it has patience at least \(250\log n\) at time \(s'\). By (b),
every agent has positive patience at time \(s'+20\log n\leq s+554\log n\). This
contradicts the fact that \(f\) has patience \(0\) at this time.

So no agent generates an ID during \([s,s+514\log n]\). Then, by (c), every agent has
patience \(0\) at time \(s+514\log n\). Since every leader has positive patience, no agent is a leader at time
\(s+514\log n\), which lies in \((a,t_2)\subseteq[t_1,t_2]\).
\end{proof}

\subsection{Exact counting}
\label{app:support-exact}

Now that we have a leader, we analyze the layer. As in \cref{app:support-le},
each lemma below starts at an arbitrary time. We often apply a lemma from a time that
depends on the execution, such as the time at which the leader sends a signal;
this is allowed, since the scheduler's choices after such a time are independent
of everything before it.

We begin with the underlying averaging algorithm, borrowed from Lemma~3.10 (and
Lemma~3.8, for recovering \(n\) from the averaged value) of~\cite{doty2018exact},
cited as a black box: once the token total \(M\) is large enough relative to \(n\)
(here, polynomially large, since \(\log\estr=\Theta(\log n)\)), ordinary
pairwise averaging concentrates every agent's value tightly enough around
\(M/n\) that rounding \(M\) divided by that value recovers \(n\) exactly.

\begin{observation}\label{lem:averaging-works}
Suppose that the agents' \(\tokens\) values sum to \(M=3\cdot2^{9\ell}\), where
\(\log n\leq\ell<128\log n\). Then, after \(1598\log n+4\) parallel time of the
averaging protocol, with probability at least \(1-1/n^{13}\), every agent has
\(\tokens\in[M/n-n^7,M/n+n^7]\), and every \(x\) in this range satisfies
\(\lfloor M/x+1/2\rfloor=n\).
\end{observation}

\begin{proof}
Since \(\log n\leq\ell<128\log n\), we have
\[
    3n^9=3\cdot2^{9\log n}\leq M=3\cdot2^{9\ell}<3\cdot2^{1152\log n}=3n^{1152}.
\]

By Lemma~3.10 of Doty et al.~\cite{doty2018exact}, with parameter \(c=7\),
after time at least \(\ln(4M^2)\), with probability at least \(1-1/n^{13}\),
every agent's averaged value \(x\) satisfies \(x\in[M/n-n^7,M/n+n^7]\).
Furthermore, using \(\log=\log_2\),
\[
    \ln(4M^2)
    \leq
    \ln\left(4(3n^{1152})^2\right)
    =
    \ln(36n^{2304})
    =
    \ln36+2304\ln n
    \leq
    1598\log n+4.
\]

Finally, since \(M\geq3n^9=3n^{7+2}\), Lemma~3.8 of Doty et
al.~\cite{doty2018exact} implies that every \(x\in[M/n-n^7,M/n+n^7]\) satisfies
\(\lfloor M/x+1/2\rfloor=n\).
\end{proof}

In the following observation, we apply \cref{lem:signals-fade-out} to
\exactstrength: a signal that nothing refreshes fades out within time
proportional to its strength. This is the tool we use to argue that a new
round's signals never get confused with an earlier round's. We say that
an agent \emph{holds} a signal if its \(\signal\neq\none\). To handle signals left
over from earlier leaders or estimates, we follow each signal through the
interactions: when an agent copies its partner's signal in \(\SpreadSignals\), its
new signal is a \emph{copy} of its partner's, and a signal that is cancelled, or
replaced by one the leader sends, is gone. This lets us bound how long a
particular set of signals survives, even while the leader keeps sending new
ones. We state the bound for a general value \(\ell\) in place of \(\log\estr\),
since the leader's value of \(\log\estr\) need not be the same for every signal
it sends.

\begin{observation}\label{lem:exact-signals-fade}
Let \(\ell\geq\log n\), and consider some of the exact-counting signals that agents hold,
each with \(\exactstrength\leq242\ell+90\). Then, with probability at least
\(1-1/n^{12}\), after \(498\ell+180\) parallel time, no agent holds one of these signals or
a copy made from one of them.
\end{observation}

\begin{proof}
Let \(\sig\) be the field that equals an agent's \(\exactstrength\) if it holds
one of the chosen signals or a copy made from one, and \(0\) otherwise. In
every interaction, each of the two agents either ends with \(\sig=0\), or ends
with a copy of a signal that one of the two agents held before the
interaction, with strength one less than that signal had. So afterward, both
agents have \(\sig\) at most the larger of their previous values minus one (or
\(0\)); that is, no new instances of \(\sig\) are generated. Applying
\cref{lem:signals-fade-out} to \(\sig\) with \(b=c(n)=242\ell+90\), with
probability at least \(1-1/n^{12}\), every agent has \(\sig=0\) after
\(2c(n)+14\log n=484\ell+180+14\log n\) parallel time, which is at most
\(498\ell+180\) since \(\ell\geq\log n\).
\end{proof}

\exacttimer\ only decreases when the leader itself participates in an
interaction, so \cref{lem:interaction-concentration-scaled} bounds how long
the leader takes to count its timer down to \(0\) and send the next signal.
The upper bound is what makes a round finish in \(O(\log n)\) time. The
lower bounds are what keep consecutive signals apart: each timer value is chosen
so that the leader cannot count it down before the signal it just sent has faded
out (\cref{lem:exact-signals-fade}), and, after a \(\calc\) signal, before the
token averaging has had time to finish. The bounds depend only on the value the
timer was set to.

\begin{observation}\label{lem:leader-timer}
Suppose that a single agent is the leader throughout the time considered, and
let \(\ell\geq\log n\). Each of the following holds with probability at least
\(1-1/n^{12}\).
\begin{enumerate}
    \item If the leader has \(\exacttimer\leq3578\ell+9\), then it sends a signal within
    \(1950\ell+5\) parallel time.
    \item If the leader sends a \(\setsig\) signal while \(\log\estr=\ell\), then it sends
    no other signal during the next \(498\ell+180\) parallel time. If it sends a \(\calc\)
    signal instead, then it sends no other signal during the next \(1618\ell+4\)
    parallel time.
\end{enumerate}
\end{observation}

\begin{proof}
The leader decrements \exacttimer\ by one (down to \(0\)) in each interaction
it takes part in, and sends a signal in the interaction in which the timer is
\(0\); when it sends a \(\setsig\) signal, it sets \(\exacttimer\gets1186\log\estr+429\),
and when it sends a \(\calc\) signal, \(\exacttimer\gets3578\log\estr+9\)
(\cref{protocol:exact-counting-leader}). So it sends a signal within \(X\) parallel time
as soon as it takes part in at least as many interactions during this time as its initial
timer value; and, after sending a signal, it sends no other signal during the next \(X\)
parallel time as long as it takes part in fewer interactions during this time than the
value it then sets.
We count these interactions with the single-agent bound of
\cref{lem:interaction-concentration-scaled}, with \(c=12\). For an interval of
length \(X\) and a constant \(d\), let \(\alpha=X/(d\log n)\), so that the interval
consists of \(\alpha dn\log n\) interactions. In each case below,
\(\alpha\geq\ell/\log n\geq1\) and \(c\leq2d/3\), so each bound fails with
probability at most \(n^{-\alpha c}\leq n^{-12}\).

\emph{Item 1.} With \(X=1950\ell+5\) and \(d=1950\), the leader takes part in at
least
\[
    2\alpha\bigl(d-\sqrt{dc}\bigr)\log n
    =
    \frac{2(1950-\sqrt{23400})}{1950}\,(1950\ell+5)
    \geq
    1.843\,(1950\ell+5)
    >
    3578\ell+9
\]
interactions during \((0,X]\).

\emph{Item 2.} With \(X=498\ell+180\) and \(d=498\), the leader takes
part in at most
\[
    2\alpha\Bigl(d+\sqrt{3dc/2}\Bigr)\log n
    =
    \frac{2(498+\sqrt{8964})}{498}\,(498\ell+180)
    \leq
    2.381\,(498\ell+180)
    <
    1186\ell+429
\]
interactions during \((0,X]\). With \(X=1618\ell+4\) and \(d=1618\), it
takes part in at most
\[
    \frac{2(1618+\sqrt{29124})}{1618}\,(1618\ell+4)
    \leq
    2.211\,(1618\ell+4)
    <
    3578\ell+9
\]
interactions.
\end{proof}

We now formally define the property that these timers are working toward. A
\emph{round} consists of two consecutive signals of the leader: a
\(\calc\) signal, followed by a \(\setsig\) signal. For a round to compute \(n\),
every token count should be \(0\) when its \(\calc\) signal is sent, which is what
the previous \(\setsig\) signal ensures; each of its signals should be sent only
after all earlier signals have faded out, so that signals never collide; and
the leader should wait long enough for the \(\calc\) signal to reach everyone,
which takes \(20\log n\) parallel time, and for the token averaging to finish,
which takes another \(1598\log n+4\) (\cref{lem:averaging-works}).

\begin{definition}[Well-spaced round]
A round whose \(\calc\) and \(\setsig\) signals are sent at times
\(s_c<s_s\) is \emph{well-spaced} if
\begin{enumerate}
    \item immediately before time \(s_c\), every agent has \(\signal=\none\),
    \(\tokens=0\), and \(\phase=\setsig\);
    \item immediately before time \(s_s\), every agent has \(\signal=\none\); and
    \item \(s_s-s_c>1618\log n+4\).
\end{enumerate}
\end{definition}

The next lemma shows that, once there is a single leader and no old signals
are left, every round it runs is well-spaced. The argument is an
induction over the leader's signals. Immediately after the leader sends a
signal, no agent holds any other signal, so by \cref{lem:exact-signals-fade}
all signals fade out within \(498\ell+180\) parallel time; by the lower bounds of
\cref{lem:leader-timer}, the leader sends nothing during that time, so every
signal is gone by the time it sends the next one. Meanwhile, each signal
reaches every agent; in particular, a \(\setsig\) signal leaves every token count
at \(0\) for the next round. Since the leader's phase switches with each of its
own signals and nothing else changes it, its signals alternate between
\(\calc\) and \(\setsig\).

\begin{lemmarep}\label{lem:exact-well-spaced}
Suppose that throughout a period of at most \(n^{10}\) parallel time, a single agent is the
leader and every agent has \(n\leq\estr<n^{128}\), and that initially no agent holds an
exact-counting signal. Then, with probability at least \(1-1/n^2\), the leader's
signals during the period alternate between \(\calc\) and \(\setsig\), and every
round during the period is well-spaced, except that the first condition
may fail for a round that starts with the leader's first signal.
\end{lemmarep}

\begin{proof}
Let \(s_1<s_2<\cdots\) be the times during the period at which the leader sends
an exact-counting signal, and let \(\ell_i\) be the leader's value of
\(\log\estr\) at time \(s_i\). We first show that if no agent holds a signal
immediately before time \(s_i\), then, with probability at least \(1-3/n^{12}\),
the following hold (as far as they concern times in the period):
\begin{enumerate}
    \item the leader sends no signal during \((s_i,s_i+498\ell_i+180]\), nor,
    if \(s_i\) is a \(\calc\) signal, during \((s_i,s_i+1618\ell_i+4]\);
    \item no agent holds a signal from time \(s_i+498\ell_i+180\) until the
    leader sends its next signal; and
    \item every agent applies the signal sent at time \(s_i\) by time
    \(s_i+20\log n\); the leader's next signal is of the other type; and if
    \(s_i\) is a \(\setsig\) signal, every agent has \(\tokens=0\) and
    \(\phase=\setsig\) from time \(s_i+20\log n\) until the leader's next signal.
\end{enumerate}
No agent holds a signal immediately before time \(s_1\), since none does
initially and only the leader creates signals; and by property~2 for \(s_i\),
none does immediately before time \(s_{i+1}\).

So suppose that no agent holds a signal immediately before time \(s_i\). Then
the leader's partner in the interaction at time \(s_i\) holds no signal, so
nothing cancels the leader's new signal, and the leader applies it in
\(\ManageTokens\). Immediately after time \(s_i\), every signal held is a copy of
the one just sent, with strength at most \(242\ell_i+90\).

At time \(s_i\), the leader sets its \exacttimer\ from \(\ell_i\). Hence, by
item~2 of \cref{lem:leader-timer}, property~1 holds with probability at least
\(1-1/n^{12}\). In particular, since \(1618\ell_i+4\geq498\ell_i+180\), no
exact-counting signal is sent during \((s_i,s_i+498\ell_i+180]\), so every
signal held during this time is a copy made from the one sent at time \(s_i\).
So, by \cref{lem:exact-signals-fade}, applied at time \(s_i\) with
\(\ell=\ell_i\), with probability at least \(1-1/n^{12}\), no agent holds a signal
at time \(s_i+498\ell_i+180\). Since only the leader sends exact-counting
signals, this remains true until the leader sends its next signal, which is
property~2.

For property~3, on the event of property~1, the copies of the signal sent at
time \(s_i\) are the only signals present during \((s_i,s_i+20\log n]\), since
\(20\log n<498\ell_i+180\). So no signal is cancelled, and in each interaction
both agents end with at least the larger of their two values of \exactstrength\
minus one. The leader sends the signal with strength
\(242\ell_i+90\geq242\log n+90\), so by \cref{lem:signal-spreads-strong}, with
probability at least \(1-1/n^{12}\), every agent holds a copy of it at time
\(s_i+20\log n\).\footnote{Formally, as in the proof of
\cref{lem:signal-spreads-strong}, we compare \exactstrength\ with a field that
starts equal to it when the leader sends the signal and follows the rule
\(\au.\sig,\av.\sig\gets\max(\au.\sig,\av.\sig)-1\); on the event of property~1,
\exactstrength\ is at least this field throughout the window.} An agent that
holds a copy at the end of an interaction applies it in \(\ManageTokens\)
during that interaction. After applying its own signal, the leader is in the
\(\calc\) phase if the signal was \(\calc\), and in the \(\setsig\) phase if it was
\(\setsig\); no other signal reaches it before its next signal, so its next
signal is of the other type. If the signal is a \(\setsig\) signal, every agent
that has applied it has \(\tokens=0\) and \(\phase=\setsig\). From then until the
leader's next signal, no agent is in the \(\calc\) phase, so no tokens are
balanced, and only the leader adds tokens, when it sends a \(\calc\) signal.

Let \(k=\lceil n^{10}/(498\log n)\rceil\). By a union bound, with probability at
least \(1-3k/n^{12}\geq1-1/n^2\), properties~1--3 hold for every \(i\leq k\) such
that \(s_i\) exists. On this event, since \(\ell_i\geq\log n\), property~1 gives
\(s_{i+1}-s_i>498\log n\) for all \(i\leq k\); so if \(s_{k+1}\) existed, it would
satisfy \(s_{k+1}-s_1>k\cdot498\log n\geq n^{10}\), which is impossible. Hence
properties~1--3 hold for every signal sent during the period, and by
property~3, these signals alternate between \(\calc\) and \(\setsig\).

Now consider a round formed by \(s_c\) and \(s_{c+1}\), with \(c\geq2\). By
property~3 for \(s_{c-1}\), its next signal \(s_c\) is of the other type, so
\(s_{c-1}\) is a \(\setsig\) signal. By property~1 for \(s_{c-1}\),
\(s_c>s_{c-1}+498\ell_{c-1}+180\), so by properties~2 and~3 for \(s_{c-1}\), every
agent has \(\signal=\none\), \(\tokens=0\), and \(\phase=\setsig\) immediately
before time \(s_c\). By properties~1 and~2 for \(s_c\), every agent has
\(\signal=\none\) immediately before time \(s_{c+1}\), and
\(s_{c+1}-s_c>1618\ell_c+4\geq1618\log n+4\). So the round is well-spaced. For
\(c=1\), the second and third conditions follow from properties~1 and~2 for
\(s_1\) in the same way.
\end{proof}

Now that we have a leader whose rounds are well-spaced, we show that
each such round computes \(n\). This is where the underlying averaging
algorithm (\cref{lem:averaging-works}) comes in: every token count is \(0\)
when the \(\calc\) signal starts the averaging with exactly \(M\) tokens in total,
and by the time the \(\setsig\) signal is sent, every agent's token count is close
enough to \(M/n\) to recover \(n\).

\begin{lemmarep}\label{lem:exact-cycle}
Suppose that a single agent is the leader and every agent has
\(n\leq\estr<n^{128}\) throughout a well-spaced round. Then,
with probability at least \(1-2/n^{12}\), every agent that applies the round's
\(\setsig\) signal sets \(\exact\gets n\).
\end{lemmarep}

\begin{proof}
Let \(s_c<s_s\) be the times at which the round's \(\calc\) and \(\setsig\) signals
are sent, let \(\ell_c\) be the leader's value of \(\log\estr\) at time \(s_c\), and
let \(M=3\cdot2^{9\ell_c}\) be the token total that the leader generates at time
\(s_c\). Immediately before time \(s_c\), every agent has \(\tokens=0\), so after
the leader sets its own \(\tokens\) to \(M\), the total number of tokens is \(M\).
This total stays \(M\) until time \(s_s\): balancing preserves it, and no
\(\setsig\) signal is present before time \(s_s\), since no signal is present
immediately before \(s_c\) and the leader sends nothing in between.

During \((s_c,s_s)\), the copies of the \(\calc\) signal are the only signals
present, so, as in the proof of \cref{lem:exact-well-spaced}, with probability
at least \(1-1/n^{12}\), every agent holds a copy at time \(s_c+20\log n\), and is
therefore in the \(\calc\) phase with the same value \(M\). (No agent was in the
\(\calc\) phase before time \(s_c\).) From then on, until it applies the
\(\setsig\) signal, each agent balances its tokens in every interaction, which is
exactly the averaging protocol of \cref{lem:averaging-works}. Since
\(\log n\leq\ell_c<128\log n\), \cref{lem:averaging-works} shows that, with
probability at least \(1-1/n^{13}\), every agent has
\(\tokens\in[M/n-n^7,M/n+n^7]\) at time \(s_c+1618\log n+4\), which is before
\(s_s\). This remains true until time \(s_s\), and afterward for every agent still
in the \(\calc\) phase, since balancing two integers in this interval produces
two integers in this interval.

Therefore, when an agent first applies the \(\setsig\) signal, it has
\(\tokens\in[M/n-n^7,M/n+n^7]\), which is positive since \(M\geq3n^9\), so by
\cref{lem:averaging-works} it sets \(\exact\gets\lfloor M/\tokens+1/2\rfloor=n\).
It then sets \(\tokens\gets0\) and leaves the \(\calc\) phase, so applying the same
signal again in later interactions does not change \(\exact\). A union bound
gives failure probability at most \(1/n^{12}+1/n^{13}\leq2/n^{12}\).
\end{proof}

The next two lemmas prepare the proof of \cref{lem:exact-size-counting}. Signals left
over from before the leader took over may be stronger than the leader's own, since
they may have been sent with a larger estimate, so they can outlast the
leader's waits and spoil its first rounds; the same holds for the leader's
timer. The discard rules (\cref{par:discard}) bound them by \(64\) times the
values that the current estimates assign, and signals are never refreshed,
so they fade out within \(O(\log n)\) parallel time (\cref{lem:exact-old-signals}).
After that, by \cref{lem:exact-well-spaced}, the leader's rounds are
well-spaced, and the first complete round computes \(n\) and leaves every agent in
the state from which \cref{lem:exact-holds} starts (\cref{lem:exact-final-cycle}).

\begin{lemma}\label{lem:exact-old-signals}
Suppose that throughout the first \(n^{10}\) parallel time, a single agent is the
leader and every agent has \(n\leq\estr<n^{128}\). Then, with
probability at least \(1-2/n^3\), at some moment no agent holds an exact-counting signal,
and the leader sends a signal after this moment and within \(2.1\cdot10^7\log n\) parallel
time.
\end{lemma}

\begin{proof}
Every value of \(\log\estr\) during the first
\(n^{10}\) parallel time is less than \(128\log n\), so every signal the leader
sends has strength at most \(242\cdot128\log n+90\), and every value it assigns to its
\exacttimer\ is at most \(3578\cdot128\log n+9\).

\emph{Initial values.} Signals and the leader's timer present initially, possibly set
with a larger estimate, can be larger than these values. But
an agent discards a strength above \(64(242\log\estr+90)\), and the leader a timer
above \(64(3578\log\estr+9)\), before using it (\cref{par:discard}), where \(\estr\) is
the estimate of the agent that checks the value. So we may assume that at every time,
every agent has
\(\exactstrength\leq64(242\cdot128\log n+90)\leq242\cdot8320\log n+90\), and the leader
has \(\exacttimer\leq64(3578\cdot128\log n+9)\leq3578\cdot8320\log n+9\); the
inequalities hold since \(8320=65\cdot128\), \(242\cdot128\log n\geq63\cdot90\), and
\(3578\cdot128\log n\geq63\cdot9\).

\emph{Old signals fade.} By \cref{lem:exact-signals-fade}, applied from the start with
\(\ell=8320\log n\) to all signals held initially, with probability at least
\(1-1/n^{12}\), no agent holds one of them, or a copy made from one, after
\(t_L:=498\cdot8320\log n+180\) parallel time. Similarly, if the leader sends a signal at time
\(s\), and \(\ell\) is its value of \(\log\estr\) then, \cref{lem:exact-signals-fade},
applied at time \(s\) to this signal, shows that with probability at least
\(1-1/n^{12}\), no copy of it remains after time \(s+498\ell+180\); and by item~2
of \cref{lem:leader-timer}, with probability at least \(1-1/n^{12}\), this is
before the leader's next signal. Item~2 also shows that consecutive signals are
more than \(498\log n+180\) apart, so the leader sends at most \(8321\) signals
during \([0,t_L]\), since \(8321\) such gaps add up to more than
\(t_L=8320\cdot498\log n+180\). Applying both bounds to each of these
signals, all of the above holds except with probability at most
\((1+2\cdot8321)/n^{12}=16643/n^{12}\).

\emph{The first clean signal.} Let \(s_1\) be the first signal the leader sends
after time \(t_L\). On the events above, no agent holds a signal immediately
before time \(s_1\): the signals held initially, and the copies made
from them, are gone by time \(t_L\); and the copies of each signal sent during
\([0,t_L]\) are gone before the leader's next signal, which is at or before
\(s_1\). So the first time \(\tau\geq t_L\) at which no agent holds a signal is
before \(s_1\). The leader's timer is at most \(3578\cdot8320\log n+9\) at time \(t_L\),
so by item~1 of \cref{lem:leader-timer}, applied with \(\ell=8320\log n\), with
probability at least \(1-1/n^{12}\), \(s_1\leq t_L+1950\cdot8320\log n+5\). Here
\(t_L+1950\cdot8320\log n+5=2448\cdot8320\log n+185\leq2.1\cdot10^7\log n\). A union bound gives
failure probability at most \((16643+1)/n^{12}\leq2/n^3\).
\end{proof}

\begin{lemma}\label{lem:exact-final-cycle}
Suppose that a single agent is the leader and every agent has
\(n\leq\estr<n^{128}\) throughout a well-spaced round and the
\(498\cdot128\log n+180\) parallel time after its \(\setsig\) signal. Then, with
probability at least \(1-5/n^{12}\), within this time after the \(\setsig\) signal,
every agent has \(\exact=n\), \(\signal=\none\), \(\tokens=0\), and \(\phase=\setsig\).
\end{lemma}

\begin{proof}
Let \(s^*\) be the time of the round's \(\setsig\) signal, and let \(\ell^*<128\log n\) be the
leader's value of \(\log\estr\) then. By \cref{lem:exact-cycle}, with probability at least \(1-2/n^{12}\), every
agent that applies this signal sets \(\exact\gets n\). By the second condition of
the definition of well-spaced, no agent holds a signal immediately before time
\(s^*\), so properties~1--3 in the proof of \cref{lem:exact-well-spaced} hold for
\(s^*\) with probability at least \(1-3/n^{12}\). Let \(T_0=s^*+498\ell^*+180\). By
property~3, every agent has applied the signal by time \(s^*+20\log n\), and has
\(\tokens=0\) and \(\phase=\setsig\) from then until the leader's next signal. By
properties~1 and~2, the leader sends no signal during \((s^*,T_0]\), and no agent
holds a signal at time \(T_0\). Since \(\exact\) changes only when an agent
applies a \(\setsig\) signal with positive \(\tokens\), every agent still has
\(\exact=n\) at time \(T_0\).
A union bound gives failure probability at most \(5/n^{12}\).
\end{proof}

\subsection{The formal loosely-stabilizing guarantee}
\label{app:support-formal}

\begin{corollary}\label{cor:loosely-stabilizing}
With \(\out\) as the output, from every configuration \(\vc\) of \(n\) agents,
\[
    \E{\hitT_P(\vc,L(n,n^{10}/4))}=O(\log n).
\]
That is, our protocol is \((O(\log n),n^{10}/4)\)-loosely-stabilizing.
\end{corollary}

\begin{proof}
By \cref{thm:full-algorithm-holds}, there is a constant \(A'\) such that, from any
configuration, every agent outputs \(n\) throughout \([A'\log n,\,A'\log n+n^{10}/2]\), except
with probability at most \(4/n\). Let \(\delta\) be the probability that the configuration at
time \(A'\log n\) is not in \(L(n,n^{10}/4)\). From a configuration that is not in
\(L(n,n^{10}/4)\), the execution leaves \(C(n)\) within \(n^{10}/2\) parallel time with
probability more than \(1/2\), since otherwise its expected holding time would be at least
\((n^{10}/2)(1/2)=n^{10}/4\). Since the execution after time \(A'\log n\) depends only on
the configuration at that time, the execution leaves \(C(n)\) during
\([A'\log n,\,A'\log n+n^{10}/2]\) with probability more than \(\delta/2\). So
\(\delta/2<4/n\), that is, \(\delta<8/n\leq1/2\). So, from any configuration, the execution
reaches \(L(n,n^{10}/4)\) within \(A'\log n\) parallel time with probability at least \(1/2\),
and, by the argument with repeated attempts in the proof of
\cref{lem:full-algorithm-converges}, \(\E{\hitT_P(\vc,L(n,n^{10}/4))}\leq2A'\log n=O(\log n)\).
\end{proof}

AI Disclosure: We used ChatGPT and Claude to assist with formalizing arguments and \LaTeX\ syntax. The authors verified the correctness and originality of all content including references.

\end{document}